\documentclass[aps,prd,reprint,amsmath,amssymb,nofootinbib,floatfix,nobibnotes]{revtex4-2}
\usepackage{graphicx,bm,xcolor}
\definecolor{navy}{RGB}{17,80,119}
\usepackage[colorlinks=true,linkcolor=navy,citecolor=navy,urlcolor=navy,pdfauthor={Sanghoon Kim},pdftitle={Probing confinement geometry in doubly heavy baryons with directional light-quark densities}]{hyperref}
\newcommand{\X}{\Xi_{cc}}
\newcommand{\Om}{\Omega_{cc}}
\newcommand{\pa}{\mathsf{P}_{A}}
\newcommand{\ga}{\mathsf{G}_{A}}
\newcommand{\RR}{\mathcal R}
\newcommand{\Rt}{\RR_{\mathrm{match}}}
\newcommand{\gev}{\mathrm{GeV}}
\newcommand{\fm}{\mathrm{fm}}

\newcommand{\ave}[1]{\left\langle #1\right\rangle}
\newcommand{\br}{\boldsymbol{\rho}}
\newcommand{\by}{\mathbf y}
\newcommand{\tf}{t_{5\%}}
\newcommand{\df}{d_{5\%}}
\begin{document}
\title{Probing confinement geometry in doubly heavy baryons\texorpdfstring{\\}{ }with directional light-quark densities}
\author{Sanghoon Kim}
\email{ksh94@gknu.ac.kr}
\affiliation{Department of Computer Education, Gyeongkuk National University, Andong 36729, South Korea}

\begin{abstract}
Two confinement models fit the same 44 hadron masses with rms errors near 6 MeV. We distinguish them by comparing the light-quark density along a fixed heavy-quark pair and across it. At 0.20 fm and $Q^2=0.50~\mathrm{GeV}^2$, the minimal string gives four times the asymmetry of the half perimeter. Most of the difference comes from the transverse density. At small separations the asymmetry grows linearly if the junction persists down to zero distance and quadratically if we suppress it there. We then tune two forces to give equal asymmetries at 0.20 and 0.40 fm at a fixed Euclidean time. At 0.10 fm we simply compare the magnitudes of the longitudinal and transverse coordinates. The predicted signals differ by over seven times the largest difference attainable at both longer distances combined. This comparison allows any angular weight of magnitude at most one that averages to zero over the three axes. On 32 quenched gauge fields at $a=0.05~\mathrm{fm}$, the uncertainty at 0.10 fm is about nine times the target for a three-standard-error test. Near the sources, a reflection inequality fixes the sign of the directional signal in scalar models. The measured sign depends on the static action and the lattice spacing.
\end{abstract}
\maketitle
\raggedbottom

\section{Introduction}
When do two heavy quarks look like one heavy antiquark to a light quark? At zero separation, two color transporters in the antisymmetric channel give exactly the transporter of an antiquark. Once the heavy quarks move apart, the light cloud can stretch along the line joining them. A mass alone cannot tell us how much it stretches. We measure this change in shape by comparing the light density along the pair and across it.

Heavy quark--diquark symmetry relates light degrees of freedom across heavy hadrons~\cite{Savage,Fleming,Hu}. Corrections involve the size, excitation energy and binding of the heavy subsystem~\cite{Cohen,Braaten,Mehen,Soto}. Mass relations involving doubly heavy baryons enter stability arguments for heavy tetraquarks~\cite{EichtenQuigg}, and quark models use related ideas to estimate doubly heavy masses and splittings~\cite{KarlinerRosner}. Lattice spectroscopy gives both ground and excited levels~\cite{PadmanathCC,MathurPadmanath}. For example, Ref.~\cite{BrownHeavy} compared lattice baryon hyperfine splittings with experimental meson splittings, obtaining ratios $0.58(6)$ for $\X$ and $0.76(17)$ for $\Xi_{bb}$, against a symmetry limit of $3/4$. Such comparisons motivate an independent spatial test.

Earlier work suggests how to look for this effect. Ref.~\cite{AnWise} matched the leading finite-size effect of a Coulombic $S$-wave pair to a local light-quark operator. Keeping the axis of the pair lets us measure angular terms that vanish in the $S$-wave average. Lattice calculations with two static quarks and a propagating quark measured energies as functions of the separation~\cite{YamamotoLat,Najjar}. Ref.~\cite{Najjar} also displayed Coulomb-gauge amplitudes. We measure a gauge-invariant three-point function with a light vector insertion. Finally, Ref.~\cite{Yamamoto} found longitudinal extension of the light cloud in a string model. We ask whether this elongation can distinguish forces that fit the same masses equally well.

We compare half the perimeter of the quark triangle with the shortest string joining all three quarks. Comparisons with three-static energies depend on the range of triangle shapes and distances~\cite{AlexandrouPotential,YTaka,YKoma}. The two lengths have a large common projection on the angle-independent component of a three-body wave function~\cite{YGeometry,YHyper}. A change of tension can absorb some of their difference~\cite{YHeavy}. Spectral tests include independent fits to bottomonium and fully heavy baryon excitations~\cite{YZhao}. Three-body, adiabatic and reduced descriptions offer other checks on energies~\cite{Albertus,Richard,Tourbez,Yang}.
A related ambiguity arises even if the meson spectrum is held fixed. Ref.~\cite{BaekIsospectral} showed that changes in pair interactions can reproduce low baryon levels while leaving a sizable three-quark interaction. We ask what a spatial measurement adds to the spectrum. In each fit we use one string tension for mesons and baryons and allow a common energy shift for baryons.

\begin{table}[tb]
\caption{Three probes of the point-source approximation. The first two measurements use externally fixed sources. The tolerance $\epsilon$ enters only the two threshold measurements.}
\label{tab:language}
\begin{ruledtabular}
\begin{tabular}{lll}
Quantity & Held fixed & Measured change\\ \hline
$A(d)$ & $d,Q^2$ & Probe direction\\
$d_\epsilon$ & $Q^2,\epsilon$ & Source separation\\
$t_\epsilon$ & Hadron pair, $\epsilon$ & Squared momentum
\end{tabular}
\end{ruledtabular}
\end{table}

Our main observable is the asymmetry $A(d)$ at a fixed momentum transfer (Table~\ref{tab:language}). It compares two directions directly. To quote a distance $d_\epsilon$ at which a point source fails, we must also choose an error tolerance $\epsilon$. In a moving baryon the quarks sample many separations. There we ask at what squared momentum $t_\epsilon$ a ratio of form factors crosses the chosen tolerance.

Our main results are as follows.
\begin{enumerate}
\item At $0.20~\fm$ the asymmetry grows by a factor of four across nine fits whose rms mass errors differ by less than $0.1$ MeV. Even when we tune two forces to agree at both 0.20 and 0.40 fm, their predictions differ at 0.10 fm.
\item For fixed sources, a term linear in the separation requires a nonanalytic angular interaction under the assumptions below. For moving heavy quarks the conditional response starts at quadratic order. The cubic term tests the angular force once we account for the Coulomb cusp.
\item Our quenched data cannot distinguish the two predictions at 0.10 fm. Close to the sources, the measured contribution can change sign with the lattice spacing and the choice of static action. Almost all of the predicted difference lies farther out.
\end{enumerate}
\section{Fixed and moving sources}\label{sec:def}
\begin{figure*}[t]
\centering
\includegraphics[width=.96\textwidth]{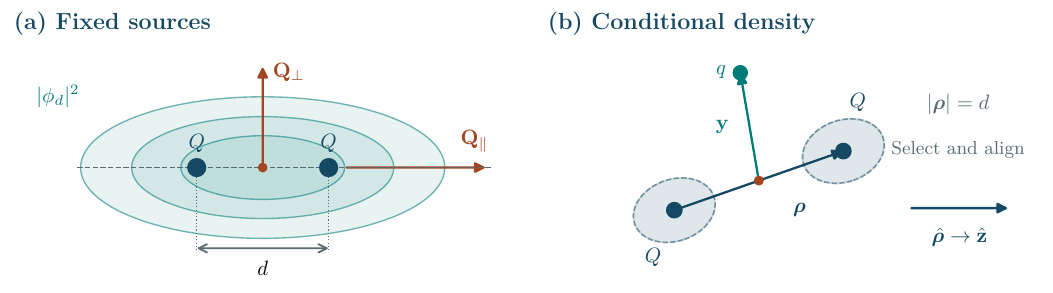}
\caption{Two ways to keep track of the heavy-pair axis. (a) Fix the sources at separation $d$ and rotate the probe at constant $|\mathbf Q|$. (b) For a bound state, select pairs with $|\br|=d$, align their axes and measure the light density from the pair midpoint. The contours are schematic. Averaging over the axis in the laboratory frame would erase the directional signal.}
\label{fig:probes}
\end{figure*}

The heavy-pair separation is $\br=\mathbf r_1-\mathbf r_2$, with $d=|\br|$. The light coordinate relative to the midpoint is $\by=\mathbf r_q-(\mathbf r_1+\mathbf r_2)/2$. We write $t=Q^2\geq0$ for spacelike momentum transfer. We use $\hbar=c=1$, with $\hbar c=0.1973269804~\gev\,\fm$ in conversions. In the isospin limit the light flavor $n=u,d$ carries one unit of probe charge. The heavy quarks carry none.

\subsection{Pinned sources}
For each $d$ fix $\br=d\hat{\mathbf z}$ and solve for the normalized ground state $\phi_d(\by)$ of the spin-independent light Hamiltonian. In the pair model it is
\begin{align}
 h_d&=\frac{\mathbf p_y^2}{2m}
 +\tfrac12\sum_\pm v(|\by\pm\br/2|),\nonumber\\
 v(r)&=-\kappa\frac{\operatorname{erf}(r/w)}{r}+\sigma r-C_0 .
 \label{eq:fixed}
\end{align}
Here $m$ is the light constituent mass and $w=0$ denotes the point Coulomb limit. Terms depending only on $d$ shift the energy without changing $\phi_d$. The two confining lengths used below are
\begin{equation}
 Y_\Delta=\tfrac12\sum_{i<j}r_{ij},\qquad
 Y=\min_{\mathbf b}\sum_{i=1}^3|\mathbf r_i-\mathbf b|.
 \label{eq:yfit}
\end{equation}
For the junction model we add $\sigma(Y-Y_\Delta)$ to $h_d$. If an angle is at least $120^\circ$, the junction lies at that vertex. At $d=0$ both lengths reduce to $y$.

In Fig.~\ref{fig:probes}(a) we compare two directions at the same $Q$. Taking averages in $\phi_d$, we define
\begin{align}
 F_\parallel&=\ave{\cos(Q y_z)},\qquad
 F_\perp=\ave{J_0(Q|\by_\perp|)},\nonumber\\
 A(d)&=1-\frac{F_\parallel}{F_\perp},\qquad
 L(d)=\frac{4A(d)-A(2d)}{2d}.
 \label{eq:ax}
\end{align}
The Bessel function averages over the transverse azimuth. For $F_\perp\ne0$, $A$ compares two Fourier amplitudes of the same state. At small $Q$ with $F_\perp>0$, a density elongated along the pair axis gives $A>0$. At finite $Q$, all even multipoles that differ between directions contribute to $A$. The combination $L$ cancels a quadratic term. The doubling factor $R_A=A(0.40)/A(0.20)$ uses full separations in fm.

For comparison, average the probe direction \emph{after} solving for the state,
\begin{align}
 F(t|d)&=\ave{j_0(Qy)},\quad
 \RR_d(t)=\frac{F(t|d)}{F(t|0)},\nonumber\\
 d_\epsilon(t)&=\inf\{d>0:|1-\RR_d(t)|\geq\epsilon\}.
 \label{eq:staticR}
\end{align}
We call $\Delta(d)=1-\RR_d(t)$ the monopole loss. It requires $F(t|0)\ne0$. Even the scalar response changes if we average the potential first.

\subsection{Conditioning a moving pair}\label{sec:conditional}
For finite heavy mass $M$ the internal kinetic energy is $\mathbf p_\rho^2/M+\mathbf p_y^2/(2\mu_y)$ with $\mu_y=2Mm/(2M+m)$. Let $\Psi_{J\alpha}$ be the ground state of spin $J$, with $\alpha$ labeling orthogonal spin components. Normalize each $J$ state in $d^3\rho\,d^3y$. The measurement in Fig.~\ref{fig:probes}(b) uses
\begin{align}
 \mathcal P_d(\by)&=\sum_{J,\alpha}p_J
     |\Psi_{J\alpha}(d\hat{\mathbf z},\by)|^2,\nonumber\\
 F_i^{\rm cond}(d)&=\frac{\int d^3y\,\mathcal P_d(\by)\cos(Qy_i)}
                           {\int d^3y\,\mathcal P_d(\by)} .
 \label{eq:cond}
\end{align}
The spin weights are $p_{1/2}=1/3$ and $p_{3/2}=2/3$. We average probabilities before conditioning because the spin partners have different distributions of $d$. The same directional ratio defines $A_{\rm cond}$. Measuring from the pair midpoint removes the need for a recoil factor.

For a moving hadron the monopole probes the light coordinate relative to the center of mass. For a baryon and a reference meson $\bar hq$ with heavy mass $m_h$, the impulse approximation gives
\begin{align}
 F_{B,J}(t)&=\ave{j_0(Q a_B y)}_{QQq,J},&
 a_B&=\frac{2M}{2M+m},\nonumber\\
 F_{H,J}(t)&=\ave{j_0(Q a_H r)}_{\bar hq,J},&
 a_H&=\frac{m_h}{m_h+m}.
 \label{eq:F}
\end{align}
Here $r$ is the meson relative distance. For a specified ratio $\RR(t)$ of normalized form factors the threshold is
\begin{equation}
 t_\epsilon=\inf\{t>0:|\RR(t)-1|\geq\epsilon\}.
 \label{eq:teps}
\end{equation}
Section~\ref{sec:dynamic} specifies the spin trace and mass matching. Since $t_\epsilon$ depends on both hadrons, setting $d$ equal to the rms pair separation cannot determine $d_\epsilon$ from $t_\epsilon$ alone.
\section{What sets the first angular response?}\label{sec:powers}
\subsection{External separation}
Suppose the light ground state at $d=0$ is an isolated $S$ wave. In matrix elements, assume the nonconstant part of the interaction has a Taylor expansion through second order in $\br$, even under exchange. We use nonrelativistic kinetics and a regular, color-diagonal density operator at fixed $t$ with a nonzero reference transform. The first allowed changes are
\begin{equation}
 \Delta(d)=O(d^2),\qquad A(d)=O(d^2).
 \label{eq:regular}
\end{equation}
The scalar and rank-two parts of $\rho_i\rho_j$ drive the two responses. For example, the pair sum in Eq.~(\ref{eq:fixed}) changes at leading order by $(d^2/8)\partial_z^2 v$. For a point Coulomb force this derivative includes a scalar contact term. The quadrupole matrix element converges because the regular probe response in this partial wave vanishes as $y^2$ near the origin. The cusp can produce odd powers at higher orders (Appendix~\ref{app:cubic}). Exchange symmetry alone allows functions of $|\br|$, so it cannot ensure Eq.~(\ref{eq:regular}).

Extending the minimal string down to $d=0$ gives a counterexample. Write $x=\hat{\br}\cdot\hat{\by}$ and $\mu=|x|$. At fixed $y>0$ the minimum length is
\begin{align}
 Y&=y+\tfrac12 d f(\mu)+O(d^2/y),\nonumber\\
 f(\mu)&=\begin{cases}
 \sqrt{3(1-\mu^2)},&0\leq\mu\leq1/2,\\
 2-\mu,&1/2<\mu\leq1 .
 \end{cases}\label{eq:tree}
\end{align}
For an interior junction the squared length is $y^2+3d^2/4+\sqrt3\,dy\sqrt{1-x^2}$. When the junction reaches a heavy source, the length is $d$ plus the shorter heavy--light distance. Expanding both expressions gives Eq.~(\ref{eq:tree}). The branches agree in value and slope at the limiting boundary.

The spherical average of the linear term is independent of $y$ and only shifts the energy. At first order around the $S$ wave, the higher multipoles affect only the directional response. The region $y=O(d)$ has volume of order $d^3$, too small to give a linear term in the normalized scalar response. Thus
\begin{equation}
 \Delta(d)=O(d^2),\qquad A(d)=a_1(t)d+O(d^2)
 \quad\text{(pinned $Y$)} .
 \label{eq:linear}
\end{equation}
The coefficient is generically nonzero for $t>0$. For example, writing $G'$ for $(h_0-E_0)^{-1}$ on the space orthogonal to the ground state and $O=J_0(Q|\by_\perp|)-\cos(Qy_z)$ gives
\begin{equation}
 a_1(t)=-\frac{\sigma}{F(t|0)}
 \operatorname{Re}\ave{0|O G' f|0}.
 \label{eq:resolvent}
\end{equation}
Here $d$ is in inverse energy units. Under these assumptions, a linear directional term signals that the angular force is nonanalytic in $\br$ at the origin. Its coefficient depends on the state and the probe.

A related selection rule holds in the soft multipole expansion of potential nonrelativistic QCD. For equal heavy masses the diagonal chromoelectric dipole vanishes. A single transition dipole turns the antitriplet into a sextet~\cite{Multipole}. The leading color-singlet light current cannot connect these sectors. A quadrupole or two dipoles can contribute at order $d^2$ up to logarithms, consistent with the power counting for short-distance energies~\cite{SotoPot}. This argument assumes an isolated channel, regular soft matching and the leading current. Matching the full short-distance current, including contact operators, remains a separate problem. Equation~(\ref{eq:linear}) tests how a long-distance string law extrapolates to small $d$.

\subsection{A dynamical separation}\label{sec:cubicfinite}
At fixed finite $M$, consider regular $L=0$ solutions of the local Schr\"odinger equation. We require a nonzero density and a nonzero limiting transverse transform at $d=0$. We allow isotropic poles $g_\pm/d$ in the triplet and singlet channels. At fixed $y>0$ we assume the diagonal angular terms start as $d\sum_{\ell=2,4,\ldots}v_\ell P_\ell(x)+O_y(d^2)$ with $v_\ell$ independent of $y$. Any odd spin mixing starts as $d\,u(y)P_1(x)$. We also assume the regularity and decay conditions of Appendix~\ref{app:conditional}. Boundedness alone allows an angular discontinuity proportional to $P_2(x)$, which could induce a $d^2\log d$ term in the wave function. The heavy kinetic term changes the power counting because
\begin{equation}
 \nabla_\rho^2[d^n P_\ell(x)]
 =[n(n+1)-\ell(\ell+1)]d^{n-2}P_\ell(x).
 \label{eq:radialidentity}
\end{equation}
A linear quadrupole in the wave function would require an anisotropic pole. The first quadrupole with a free coefficient is the regular harmonic $d^2P_2$. Hence
\begin{equation}
 A_{\rm cond}(d)=O(d^2)\qquad\text{at fixed }M .
 \label{eq:finitepower}
\end{equation}
The full three-body state sets this coefficient. The local force enters explicitly one power later.

For a pure triplet ($J=3/2$), define the normalized conditional moments $q_\ell(d)=\ave{y^2P_\ell(x)}_d/\ave{y^2}_d$. At small $t$ the asymmetry is $t\ave{y^2}_d q_2/2+O(t^2)$. To isolate the local force, we combine the quadratic and cubic coefficients as follows,
\begin{align}
 q_2(d)&=C_2 d^2+C_3 d^3+o(d^3),\label{eq:qcond}\\
 C_3+\tfrac13 M g_+ C_2&=\frac{M v_2}{15} .
 \label{eq:local}
\end{align}
To see this, let $S(y)$ be the amplitude at $d=0$ and $u_2(y)$ the coefficient of $d^2P_2$. Equation~(\ref{eq:radialidentity}) gives $Mg_+S/2$ for the isotropic cusp and $M(g_+u_2+v_2S)/6$ for the $d^3P_2$ coefficient. Squaring, averaging with $P_2$ and dividing by the conditional norm gives Eq.~(\ref{eq:local}). The factor $1/15$ includes the angular average $\ave{P_2^2}=1/5$. For $Y$ we obtain
\begin{align}
 v_2&=\frac{5\sigma}{2}\int_0^1 f(x)P_2(x)\,dx\nonumber\\
 &=-\sigma\left(\frac{15}{128}+\frac{5\sqrt3\pi}{192}\right).
 \label{eq:v2}
\end{align}
For the pair force $v_2=0$. Appendix~\ref{app:conditional} treats the additional spin-singlet component at $J=1/2$ and the integration through the region of triple coincidence.

The next angular moment is orthogonal to the free quadratic harmonic. For the same class of local interactions, including the spin mixture of Eq.~(\ref{eq:cond}), we find
\begin{equation}
 \lim_{d\to0}\frac{q_4(d)}{d^3}=-\frac{M v_4}{36} .
 \label{eq:fourlaw}
\end{equation}
No free rank-four harmonic appears below fourth order. The odd heavy spin-singlet amplitude starts with $dP_1$. Its square and first cusp correction contain only ranks zero and two. The radial equation and normalized angular projection give the factor $2/[(12-20)9]$ in Eq.~(\ref{eq:fourlaw}). This second test of the interaction has a very small signal. Appendix~\ref{app:fourth} examines the bias at finite $d$.
\section{Calibrating the two forces}\label{sec:models}
\subsection{How does the fit change with geometry?}\label{sec:offset}
We compare two independent $\pa+B_0$ fits. The symbol $\mathsf P$ denotes a finite-range hyperfine interaction, the subscript a central baryon interaction and $B_0$ an energy shift common to all baryons. The baryon potential is
\begin{align}
 V_B={}&\tfrac12\sum_{i<j}\left[
  -\kappa\,\frac{\operatorname{erf}(r_{ij}/w)}{r_{ij}}-C_0
  +w_{ij}^{\mathsf P}(r_{ij})\bm\sigma_i\cdot\bm\sigma_j\right]\nonumber\\
 &+\sigma Y_z+V_A+B_0,\nonumber\\
 Y_z={}&(1-z)Y_\Delta+zY,\qquad 0\leq z\leq1 .
 \label{eq:bridge}
\end{align}
The limits $z=0$ and $1$ give the half perimeter and the junction, respectively. We refit at each fixed intermediate $z$. Mesons use the full pair potential of Eq.~(\ref{eq:fixed}) and the full hyperfine term. In each fit, mesons and baryons share the same string tension. The Hamiltonian includes constituent rest masses and internal kinetic energy. Appendix~\ref{app:cal} gives the spin and mass dependence of $w_{ij}$ and $V_A$ following Refs.~\cite{PPNP,Noh}. All numerical predictions use new mass fits.

\begin{table}[!t]
\caption{Reference $\pa+B_0$ fits. Mass entries are unweighted rms residuals in MeV. The three orbital centroids and two doubly charmed masses are excluded from the fit. The last row uses the $n$ monopole with $t=0.50~\gev^2$.}
\label{tab:reference}
\begin{ruledtabular}
\begin{tabular}{lrr}
 & Half perimeter & Junction\\\hline
44 input masses & 6.04 & 6.09\\
Three orbital centroids & 12.44 & 12.92\\
$\X,\Om$ & 10.56 & 5.76\\
$\sigma$ ($\gev^2$) & 0.1852 & 0.1870\\
$w$ (fm)&0.0396&0.0379\\
$B_0$ (MeV)&$+18.1$&$-45.8$\\
$\df$ (fm)&0.375&0.423
\end{tabular}
\end{ruledtabular}
\end{table}

We give equal weight in MeV to 21 mesons and 23 baryons spanning light, charm and bottom flavors. We exclude all doubly heavy baryons and three spin-averaged quarkonium orbital levels. We vary four constituent masses, $\kappa,\sigma,C_0,w$, four hyperfine parameters and the central coupling. At each step the best common baryon shift is
\begin{equation}
 B_0=-\frac1{23}\sum_{\rm input\ baryons}
             (M_i^{\rm th}|_{B_0=0}-M_i^{\rm input}).
 \label{eq:offset}
\end{equation}
This shift sets the mean baryon residual to zero. At fixed couplings it leaves normalized wave functions unchanged. Refitting the other parameters can change their shape. Both fits use the same bounds, bases, starting points and loss function. We select the minima using masses alone. A change of geometry also moves the fitted pair couplings. The same issue arises in separate fits with and without three-quark forces in a study of $T_{cs0}(2870)$~\cite{BaekPole}. We therefore compare the full refitted Hamiltonians.

Switching from the half perimeter to the junction changes $B_0$ by about $64$ MeV and the tension by less than one percent (Table~\ref{tab:reference}). Without $B_0$, the same central interaction gives rms residuals of 6.93 and 9.77 MeV and orbital errors of 12.40 and 25.24 MeV. Allowing a common baryon shift thus matters for the comparison. Appendices~\ref{app:cal} and \ref{app:treefit} give the full fits and quadrature checks.

For pinned sources we use the fitted spin-independent Coulomb and confining potentials at each $z$. Taking the heavy masses to infinity at fixed $d>0$ removes the hyperfine response and suppresses $V_A$ exponentially in $M^2d^2$. We then take $d\to0$ in this light Hamiltonian. Setting $d=0$ first in $V_A$ gives a different limit (Appendix~\ref{sec:limit}). For moving quarks we keep $V_A$ and the spin interactions. We solve the two-center problem in prolate coordinates and the moving problem in coupled three-body bases.

\subsection{How much does the threshold distance vary?}\label{sec:static}
At the same momentum and five-percent tolerance, the first scalar threshold ranges from about $0.28$ to $0.46~\fm$ across the models in Table~\ref{tab:yfits}. The narrower range $0.33$--$0.37~\fm$ describes only the spread among variable-width pair fits without $B_0$ (Table~\ref{tab:free}). Both reference fits in Table~\ref{tab:reference} fall outside it.

Even a doubly charmed mass may leave the threshold uncertain. We add a bounded three-body perturbation specific to $QQq$ and combine its ranges to keep the calculated $\X$ mass fixed. With the point Coulomb pair force, opposite signs give $0.333$ and $0.406$ fm with all calibration masses unchanged (Appendix~\ref{sec:witness}). To first order an energy fixes a diagonal matrix element. A change in shape depends on off-diagonal matrix elements, as in Eq.~(\ref{eq:resolvent}). This motivates measuring the shape directly.
\section{What the mass fit leaves undetermined}\label{sec:direction}
\subsection{Nine independent fits}\label{sec:yresults}
\begin{figure*}[!t]
\centering
\includegraphics[width=\textwidth]{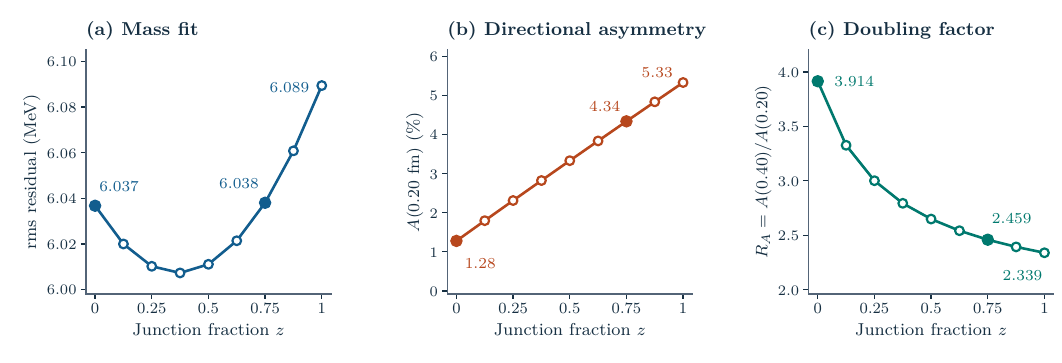}
\caption{Independent $\pa+B_0$ fits at $z=j/8$, $j=0,\ldots,8$, in Eq.~(\ref{eq:bridge}). (a) Mass residual on an expanded vertical scale. (b) Asymmetry at $d=0.20$ fm for $n$ at $t=0.50~\gev^2$. (c) Change on doubling $d$ at the same $t$. The two filled symbols in each panel mark fits with rms errors rounding to the same 6.04 MeV. Lines connect the sampled optima.}
\label{fig:profile}
\end{figure*}

At $t=0.50~\gev^2$ the two endpoints in Table~\ref{tab:reference} give
\begin{align}
 A_\Delta(0.20)&=1.28\%, & A_Y(0.20)&=5.33\%,\nonumber\\
 R_A^\Delta&=3.914, & R_A^Y&=2.339 .
 \label{eq:central}
\end{align}
The ratio of asymmetries is $4.17$. Most of the change comes from the transverse transform. At $0.20$ fm the parallel value changes only from 0.4932 to 0.4911, whereas the transverse value increases from 0.4996 to 0.5187. A larger asymmetry at fixed momentum can therefore reflect a more compact transverse distribution even if the longitudinal transform changes very little.

Figure~\ref{fig:profile} shows how little the mass errors tell us about the asymmetry. The nine rms residuals lie between 6.007 and 6.089 MeV. The lowest sampled value occurs at $z=3/8$. Across the same points the asymmetry increases monotonically and its doubling factor decreases. For the two filled points, $z=0$ and $3/4$, the predicted masses differ by 1.31 MeV rms. The largest individual change is 2.97 MeV for the $\Sigma$. The rms errors against the inputs agree to 0.002 MeV, yet the asymmetries differ by a factor of 3.39.

We checked two possible explanations for the difference. Subtracting the hyperangular mean difference of the two lengths leaves a sizable difference in $A$ even with nearly equal orbital errors (Appendix~\ref{sec:meangeometry}). Also, tuning the tension in a separate fit to reproduce one doubling factor still misses the absolute asymmetry and the ratio $A(0.20)/A(0.10)$ (Appendix~\ref{sec:unshifted}). Keeping the two transforms and their covariance retains information lost by taking a single ratio of asymmetries.

\subsection{Sensitivity to the interaction and current}\label{sec:current}
\begin{table*}[!tb]
\caption{Sensitivity of the fixed-source comparison for $n$ at $t=0.50~\gev^2$. The reference is $\pa+B_0$. Distances are in fm. The mass rms uses only fitted levels. The omission row reports extrema over 20 matched deletions, with the amplitude ratio formed before taking extrema. The last two rows replace only the $Y$ length by the switched form of Eq.~(\ref{eq:permswitch}) with $X=Y$ and refit that spectrum.}
\label{tab:budget}
\begin{ruledtabular}
\small
\setlength{\tabcolsep}{3pt}
\begin{tabular}{lrrrrrrrc}
& \multicolumn{2}{c}{Mass rms (MeV)} & \multicolumn{3}{c}{$A(0.20)$} & \multicolumn{2}{c}{$R_A$} & Ordering\\
Calculation & $\Delta$ & $Y$ & $\Delta$ (\%) & $Y$ (\%) & $A_Y/A_\Delta$ & $\Delta$ & $Y$ & $R_A^\Delta>R_A^Y$\\ \hline
$\pa+B_0$ & 6.04 & 6.09 & 1.279 & 5.331 & 4.17 & 3.914 & 2.339 & Yes\\
$\ga+B_0$ & 6.06 & 6.09 & 1.278 & 5.330 & 4.17 & 3.914 & 2.338 & Yes\\
Fixed $w=0$ & 6.26 & 6.31 & 1.234 & 5.420 & 4.39 & 3.905 & 2.305 & Yes\\
Fixed $w=0.10$ & 7.03 & 7.13 & 1.395 & 4.907 & 3.52 & 3.958 & 2.468 & Yes\\
Free-spinor current & 6.04 & 6.09 & 1.352 & 5.492 & 4.06 & 3.907 & 2.344 & Yes\\
Omit one flavor group & 5.22--6.20 & 5.30--6.22 & 1.26--1.40 & 5.17--5.36 & 3.68--4.24 & 3.91--3.93 & 2.33--2.44 & 20/20\\
\hline
$\ga+B_0$, $w=0.10$, NR & 7.06 & 7.15 & 1.393 & 4.912 & 3.53 & 3.957 & 2.466 & Yes\\
$\ga+B_0$, $w=0.10$, square root & 24.58 & 24.75 & 1.872 & 3.033 & 1.62 & 4.292 & 3.597 & Yes\\
\hline
Switch, $s=0.30$ & 6.04 & 6.04 & 1.279 & 1.554 & 1.22 & 3.914 & 5.047 & No\\
Switch, $s=0.60$ & 6.04 & 6.02 & 1.279 & 1.280 & 1.00 & 3.914 & 4.093 & No\\
\end{tabular}
\end{ruledtabular}
\end{table*}

For the unswitched geometries in Table~\ref{tab:budget}, changing the spin kernel, fixing the Coulomb width or inserting a free-spinor current gives $A_Y/A_\Delta=3.52$--$4.39$ in the nonrelativistic fits. The free-spinor test keeps the orbitals fixed. We use the light-front helicity and canonical Breit traces only for moving hadrons.

For each geometry we repeated the fit from five starting points in all four bases. The spread in $A(0.20)$ within each set was below $10^{-7}$ in absolute units. This tests local convergence. Leaving out one flavor group at a time gives ratios of 3.68--4.24. Since the fits share many inputs, we use this range only to show sensitivity to the choice of masses.

To test the nonrelativistic approximation, we calculate the rest-frame momentum ratio $\xi_n=\sqrt{\ave{\mathbf p_n^2}}/m_n$ with $c=1$. Our point Coulomb $\mathsf P$ fit without $B_0$ gives 1.40 in $ccn$ and 1.45 in the mass-matched meson, after spin averaging. Both lie in the range 1.1--1.8 reported for ground-state $u,d$ quarks in Sec.~5.2 (p.~51) of Ref.~\cite{PPNP}. For $\xi_n>1$ we cannot rely on an expansion in small $p/m_n$. There is no conflict with the speed of light. A free relativistic quark has speed $p/\sqrt{m_n^2+p^2}<1$.

Fitted masses and an energy shift can absorb part of the relativistic correction to the spectrum~\cite{JaczkoDurand}. We must still check the current matrix elements (Appendix~\ref{app:operator}). In this $\mathsf P$ example, replacing the density by a valence light-front helicity trace moves the five-percent crossing of the moving-state ratio from $0.410$ to $0.269~\gev^2$. For the fixed sources in our reference fits, a free-spinor overlap changes the two asymmetries from $1.28\%$ and $5.33\%$ to $1.35\%$ and $5.49\%$. The difference changes little in this test. Interaction terms in the current could still matter.

Changing the kinetic energy has a larger effect. At $w=0.10$ fm, using square-root kinetic energies and refitting the spectrum reduces the asymmetry ratio from 3.53 to 1.62 in $\ga+B_0$ (Table~\ref{tab:budget}). At the same width, removing $V_A$ and $B_0$ gives doubling factors 4.446 and 4.110 in the square-root fits (Table~\ref{tab:srgeom}). Both exceed four. Separate moving-state fits give rms residuals of 25.4 and 22.0 MeV (Appendix~\ref{app:operator}). The square-root fits describe the masses less accurately in these tests.

\subsection{The onset of a junction}\label{sec:onset}
The minimal string assumes that the junction survives at arbitrarily short distances. To test this assumption we define the permutation-invariant length $\ell_H=(\sum_{i<j}r_{ij}^{-2})^{-1/2}$ and first use
\begin{equation}
 Y_{X,s}=Y_\Delta+\exp[-s^2/\ell_H^2](X-Y_\Delta).
 \label{eq:permswitch}
\end{equation}
Here $X=Y$, with a mean-subtracted control $X=Y_{\rm c}$ in the Appendix. The switch is continuous on the space of shapes~\cite{YChange}. Since $\ell_H\leq d$, every $s>0$ suppresses the added term faster than any power as $d\to0$. Equation~(\ref{eq:regular}) then applies. Yet at intermediate distances the response can grow \emph{faster} than quadratically. At $s=0.30~\fm$ the doubling factor in Table~\ref{tab:budget} reverses the ordering of Eq.~(\ref{eq:central}). As the range increases the shorter probe loses its junction contribution before the longer probe does.

\begin{figure*}[t]
\centering
\includegraphics[width=\textwidth]{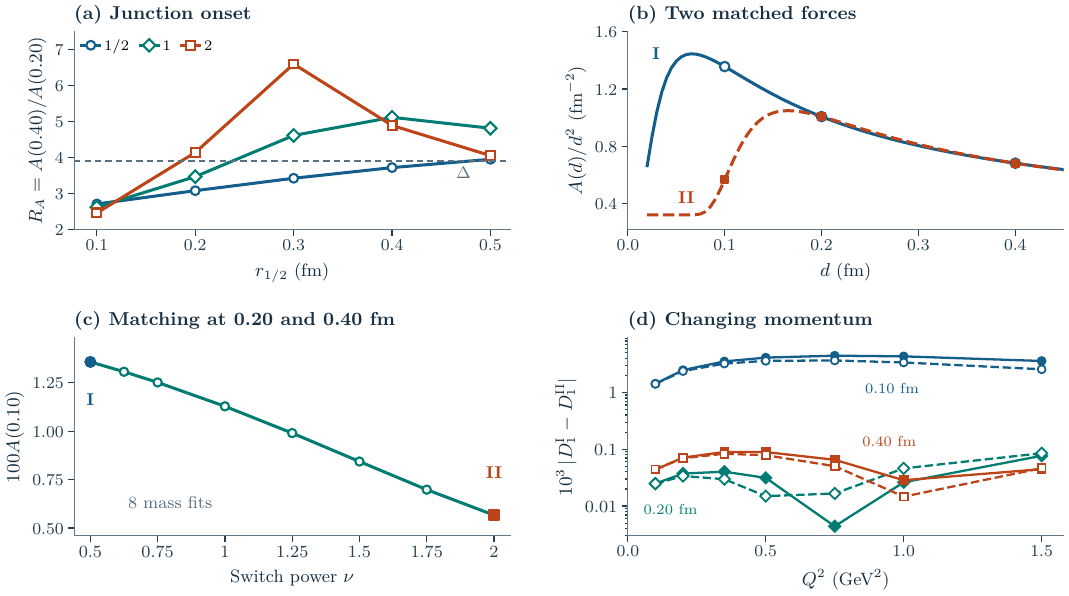}
\caption{What a third separation tells us. (a) Independent fits at five half-strength lengths for each power $\nu$ in Eq.~(\ref{eq:onset}) with $z=1$. The horizontal line gives the pair result. (b) Two forces tuned to the same asymmetries at 0.20 and 0.40 fm. Dividing by $d^2$ makes a quadratic law horizontal. The points at 0.10 fm are predictions. (c) Refits at intermediate powers with the same two constraints. Lines between the eight points guide the eye. Panels (a)--(c) use $Q^2=0.50~\gev^2$. (d) Absolute difference between the two predictions for the charge-normalized directional contrast at each separation, on a logarithmic vertical scale. Solid lines with filled symbols use a point density. Dashed lines with open symbols use the free-spinor insertion.}
\label{fig:onset}
\end{figure*}

To vary where the transition begins and how sharply it occurs, we generalize the interpolation to
\begin{align}
 Y_{\rm eff}&=Y_\Delta+zW_\nu(\ell_H)(Y-Y_\Delta),\nonumber\\
 W_\nu(\ell_H)&=\exp[-(\ln2)(r_{1/2}/\ell_H)^{2\nu}].
 \label{eq:onset}
\end{align}
At $\ell_H=r_{1/2}$ the coefficient of $Y-Y_\Delta$ reaches half its limiting value $z$. Since $\ell_H$ depends on \emph{all} sides, $r_{1/2}$ differs from the heavy-pair separation. For $\nu=1$, $z=1$ we recover Eq.~(\ref{eq:permswitch}) with $s=r_{1/2}\sqrt{\ln2}$. We use $\nu=1/2,1,2$ and five lengths from 0.10 to 0.50 fm, refitting the 44 masses at each point.

For $z=1$ the rms residuals of the 15 fits span 6.007 to 6.100 MeV, while $R_A$ ranges from 2.46 to 6.60 [Fig.~\ref{fig:onset}(a)]. At $r_{1/2}=0.30$ fm the three predictions for $A(0.40)$ agree within $1.2\%$. Those for $A(0.20)$ differ by a factor of 1.95. All 15 forces give quadratic behavior as $d\to0$. Inferring the short-distance power from growth at finite $d$ would therefore be misleading.

\subsection{The information in a third separation}\label{sec:matchtwo}
We next match \emph{both} $A(0.20)$ and $A(0.40)$ at $t=0.50~\gev^2$. Force I has $(\nu,r_{1/2},z)=(1/2,0.10~\fm,1)$. For force II we fix $\nu=2$ and tune $r_{1/2}$ and $z$ to reproduce both asymmetries of force I. We refit the masses at every step and find a solution near $(0.12588~\fm,0.81141)$. At $0.10$ fm, which we left out of the match, force I predicts 2.39 times the asymmetry of force II [Table~\ref{tab:third} and Fig.~\ref{fig:onset}(b)].

\begin{table}[tb]
\caption{Only the two starred asymmetries enter the tuning of force II. All asymmetries are in percent at $t=0.50~\gev^2$ for $n$.}
\label{tab:third}
\begin{ruledtabular}
\begin{tabular}{lrr}
 & I & II\\\hline
Mass rms (MeV) & 6.061 & 6.044\\
$100A(0.20)^*$ & 4.0319 & 4.0319\\
$100A(0.40)^*$ &10.9238 &10.9238\\
$100A(0.10)$ & 1.3573 & 0.5669\\
$100A(0.10)$, spinor & 1.3996 & 0.5894
\end{tabular}
\end{ruledtabular}
\end{table}

The geometry helps explain this difference. Even before solving for the density, we can compare the coefficients of $Y-Y_\Delta$ in the two lengths. Their ratio is
\begin{equation}
 \frac{z_{\rm II}W_2(\ell_H)}{W_{1/2}(\ell_H)}=
 z_{\rm II}\,2^{r_{\rm I}/\ell_H-(r_{\rm II}/\ell_H)^4},
 \label{eq:shortbound}
\end{equation}
where $r_{\rm I,II}$ are the two half-strength lengths. The ratio increases up to $\ell_H=(4r_{\rm II}^4/r_{\rm I})^{1/3}=0.216$ fm. Since $\ell_H\leq d$, the ratio never exceeds 0.285 for \emph{any} nondegenerate triangle at $d=0.10$ fm. At larger $d$, $\ell_H$ can pass through either point where the two weights agree, 0.174 and 0.301 fm. This bound applies only to the geometric coefficients. The density also depends on the light wave function and the refitted couplings.

The two forces give nearly identical spectra (0.138 MeV rms difference). Even the individual transforms at the two matched distances differ by less than $0.00082$. We repeat the match at six intermediate powers, solving for both parameters each time. Across all eight points the asymmetry at $0.10$ fm decreases monotonically [Fig.~\ref{fig:onset}(c)]. The rms difference between any two sets of 44 predicted masses stays below 0.139 MeV. No single mass varies by more than 0.394 MeV.

We then fix the two switch shapes, omit each of the 20 flavor groups in turn and refit the remaining masses. The ratio of asymmetries at $0.10$ fm ranges from 2.236 to 2.414. In every refit the gap in $A$ at $0.10$ fm is at least 53 times as large as either gap at the longer distances. This result applies to the chosen match. Other choices of a third distance need not separate the forces.

Changing momentum at the two longer distances is much less effective here. For the charge-normalized difference $D_1=F_\perp-F_\parallel$ we scan seven values of $Q^2$ from 0.10 to $1.50~\gev^2$ with both density operators. The \emph{smallest} absolute gap between forces at $0.10$ fm is more than 15 times the \emph{largest} gap at either longer separation [Fig.~\ref{fig:onset}(d)]. We can thus test the relative sizes of the signals without dividing by $F_\perp$ or treating $z$ as an observable.

How sensitive is the third point to a small change in shape? At the matched solution with $\nu=1$, let $\delta A$ denote the change after refitting the spectrum. Combining the three changes to cancel the first-order effects of $r_{1/2}$ and $z$ gives
\begin{align}
 &\delta A(0.10)-1.43403\,\delta A(0.20)\nonumber\\
 &\qquad+0.54027\,\delta A(0.40)
 \simeq -0.005260\,\delta\nu .
 \label{eq:shapecontrast}
\end{align}
We obtain the coefficients from the numerical derivatives in Appendix~\ref{app:onset}. They depend on the force and the calibration point. On this branch the longer distances constrain two combinations of parameters. The third distance adds an independent constraint on small changes in $\nu$.

This sensitivity does not guarantee a unique force. An algebraic switch also gives a spread in the third prediction at fixed $A(0.20)$ and $A(0.40)$. When we fit \emph{all three} asymmetries, an exponential and an algebraic force can both reproduce them with only 0.020 MeV rms difference between their mass predictions (Appendix~\ref{app:onset}). The data can test the response curve without uniquely identifying the string law.

\subsection{Precision for a directional measurement}\label{sec:pinnedlattice}
At $d=0.20$ fm suppose the two normalized transforms in each reference calculation have independent errors of common absolute size $v$. Linear propagation gives
\begin{equation}
 \sigma_A^2=v^2\frac{1+(1-A)^2}{F_\perp^2}.
 \label{eq:precision}
\end{equation}
Requiring the midpoint of the two predictions to be at least three standard deviations from either one gives $v\leq0.00240$. For the least favorable correlation the bound is $0.00170$. At $0.40$ fm the independent-error limit relaxes to $0.00438$. For the two forces matched at both distances the extra measurement at 0.10 fm requires $v\leq0.00048$ at the same momentum (Appendix~\ref{app:onset}). These are precision targets conditional on each pair of ground states. They do not include theoretical uncertainties or modifications of the junction at short distances. Appendix~\ref{app:design} compares three-distance projections and shows why a cancellation of the quadratic term can be statistically expensive.
\section{A lattice test of the directional response}\label{sec:gauge}
The reflection inequality below is a theorem for a class of scalar Hamiltonians. In lattice QCD we use its sign to test how the current and static action affect the measured density at finite lattice spacing.
\subsection{Measuring the light current along and across the pair}
At $d=0$ we can compare lattice static-light vector densities~\cite{GreenCharge,Becirevic,Blossier} with quark-model profiles~\cite{BecirevicModels}. The sampled transform on the $m_{\rm PS}=0.761$ GeV ensemble of Ref.~\cite{Becirevic} is 0.552 at $t=0.50~\gev^2$. Fitting only the light kinetic mass to this value gives $A(0.20)=1.30\%$ for the half perimeter and $5.03\%$ for the junction. At finite $d$, published Coulomb-gauge wave functions~\cite{Najjar} and the thermal induced density~\cite{Hubner} probe different quantities. Appendix~\ref{app:public} explains what we can extract from these data.

To measure the connected valence contribution, we transport the heavy fields from $\pm\br/2$ to the midpoint at both source and sink. There we contract them with the light field using $\epsilon_{abc}$. At coincidence the two SU(3) transporters are identical and satisfy
\begin{equation}
 \epsilon_{abc}U_{aa'}U_{bb'}=\epsilon_{a'b'c'}U^*_{cc'} .
\end{equation}
With the same spin projection this identity gives the static-light reference at $d=0$. At finite $d$ we keep the pair axis fixed and insert the temporal isovector current at displacement $\by$ in a state with a valence $u$ quark. Disconnected terms cancel in the isospin limit. Let $G_{3\rm pt}$ be the ensemble average of the three-point function at fixed source, sink and insertion times. We measure
\begin{equation}
 F_i(Q|d)=\frac{\sum_{\by}\cos(Qy_i)G_{3\rm pt}(\by)}
                    {\sum_{\by}G_{3\rm pt}(\by)} .
 \label{eq:pinlat}
\end{equation}
The common static factor and multiplicative current normalization cancel. For a pair along $z$, we average over the transverse directions $x,y$. Cubic rotations relate the three momenta. We average equivalent pair axes and resample all directions jointly. At large propagation times Eq.~(\ref{eq:pinlat}) gives the ground-state density transform. A modulated temporal source also gives this transform through an energy derivative~\cite{Chambers}. We insert the current directly.

For the first two harmonics we define $D_n=F_\perp(nQ|d)-F_\parallel(nQ|d)$, so $D_1=F_\perp A$. When we restrict the numerator in Eq.~(\ref{eq:pinlat}) to a subvolume, we keep the full denominator.

\subsection{A sign test independent of the propagation time}\label{sec:order}
Both forces predict the same sign for the density difference along and across the pair. This prediction assumes a nonnegative, cubically symmetric source and sink, a local scalar density and the regularized central interaction in Eq.~(\ref{eq:fixed}) with the heavy quarks held fixed. Write the coordinates as $(z,x,y)$, with $z$ along the pair. Let $R$ exchange $z$ and $x$. For both forces and any mixture in Eq.~(\ref{eq:onset}), the normalized model density satisfies
\begin{equation}
 \rho_T(z,x,y)\ \geq\ \rho_T(x,z,y)
 \quad (|z|\geq|x|).
 \label{eq:order}
\end{equation}
This holds at each insertion time between source and sink and in the ground-state limit.

Two properties explain the inequality. First, at fixed radius the potential decreases or stays constant as $|z|$ grows. The half perimeter and the minimum junction length both have this property. Giving more weight to the longer length away from the axis preserves the ordering. Appendix~\ref{app:reflect} proves the result on each branch of the junction length and where the branches meet.

Second, scalar Euclidean propagation preserves the ordering. For a nonnegative wave function, multiplying by the potential factor preserves it point by point. During free diffusion, the difference between the wave function and its reflection obeys the heat equation and vanishes on $z=\pm x$. A nonnegative difference therefore stays nonnegative. Alternating these steps and taking the product limit proves the result for propagation from both source and sink to the insertion. Appendix~\ref{app:reflect} gives the conditions for a periodic lattice, a square-root kinetic energy and the other forces considered here.

At $Q=2\pi/L_{\rm box}$, let $D_{\rm in}$ be the contribution to $D_1$ from the cube $\max_i|y_i|\leq d/2$, with the full normalization. The remaining contribution is $D_{\rm out}=D_1-D_{\rm in}$. Pair each site with its reflection. In the centered box, $\cos Qx-\cos Qz\geq0$ wherever $|z|\geq|x|$. Equation~(\ref{eq:order}) then gives
\begin{equation}
 D_{\rm in}\geq0,\qquad D_{\rm out}\geq0 .
 \label{eq:cubetest}
\end{equation}
The same sign holds for the weight $K_+$ defined below. A positive total can therefore hide a failure of the scalar model inside the cube. If $D_{\rm in}<0$, changing the mass, junction strength or propagation time within this class cannot reproduce the sign. The proof does not cover gauge transport or a Wilson current.

\subsection{Excluding the central cube with two momenta}\label{sec:filter}
The static action can distort the density near each heavy quark~\cite{Koponen,MullerField,Eichberg}. Place the quarks at $\pm a\hat{\mathbf z}$ in an $N^3$ spatial volume. With $Q=2\pi/(Na)$ and $u_0=\cos(Qa)$, define
\begin{align}
 K&=D_1-\frac{D_2}{2(1+u_0)}\qquad(d=2a).
 \label{eq:K}
\end{align}
With $u_i=\cos(Qy_i)$ the site weight of $K$ is
\begin{align}
 g(u_z)-\tfrac12[g(u_x)+g(u_y)],\qquad
 g(u)=\frac{(1-u)(u_0-u)}{1+u_0}.
 \label{eq:Kg}
\end{align}
The double-angle identity gives this form. Inside the cube $|y_i|\leq a$, each $u_i$ is 1 or $u_0$, so the weight vanishes at all 27 sites. With unit coefficient for $D_1$, these zeros uniquely fix the coefficient of $D_2$. A related zero in one dimension occurs in frequency-subtracted vacuum polarization weights~\cite{HVPsub,BlumWindow}.

At small $Q$, $g(\cos Qy)=Q^4y^2(y^2-a^2)/8+O(Q^6)$. The subtraction removes the usual second moment and changes the weights outside the cube. To keep $d$ fixed as we refine the grid, we set $u_0=\cos(Qd/2)$ in Eqs.~(\ref{eq:K}) and (\ref{eq:Kg}). The weight still vanishes at both quarks, but $g$ can be negative between a quark and the midpoint. Replacing each $g$ by $\max(0,g)$ gives $K_+$, which excludes the entire larger cube and requires more spatial information (Appendix~\ref{app:window}). The static action still affects the state in both cases.

For the forces in Table~\ref{tab:third} we use the third axial momentum in a $5.26$ fm periodic box. At $d=0.101$ fm the two values of $D_1$ differ by 0.0041. On grids with 104 and 208 sites per axis, $K$ retains $83\%$ of this gap (Appendix~\ref{app:onset}). Thus $K$ remains sensitive to how the junction contribution grows with separation.

\subsection{A second difference in the static action}\label{sec:curvature}
We can also vary how the heavy quarks propagate in time. At zero frequency the linear vertex of a hypercubic link is a symmetric polynomial in $c_i=\cos k_i$, with momentum in lattice units. It is at most linear in each $c_i$. If two vertices agree on each plane $k_i=0$, their difference must contain every factor $1-c_i$. Hence
\begin{equation}
 h_{\rm X'}-h_{\rm Z'}=\epsilon(1-c_x)(1-c_y)(1-c_z).
 \label{eq:planes}
\end{equation}
We construct these two actions with $\epsilon=0.15$. A third action, M$'$, has the mean of their linear couplings at every four-momentum. Appendix~\ref{sec:planes} gives the full row of each vertex, the link coefficients and the proof of uniqueness.

Average the normalized flavor density $\rho$ over reflections and interchange of the transverse axes. In coordinates $(z,x,y)$ let $C_j=\rho_{j00}-\rho_{0j0}$ be the difference along and across the pair. At $d=2a$ we write $C=C_1$ for the difference at radius $a$. For a common probe, define
\begin{equation}
 \mathcal H[O]=O_{\rm X'}+O_{\rm Z'}-2O_{\rm M'} .
 \label{eq:nullhyp}
\end{equation}
For any fixed traceless anti-Hermitian field $\mathcal A_\mu$, project $1+e\mathcal A_\mu$ onto SU(3). At each insertion and propagation time we obtain
\begin{align}
 \mathcal H[C_j(e)]&=O(e^3),\nonumber\\
 \tfrac12\mathcal H[C_j(e)+C_j(-e)]&=O(e^4).
 \label{eq:weaknull}
\end{align}
The quadratic term in the field amplitude $e$ cancels on each configuration. It also cancels in ratios of averaged correlators.

To see why, write the numerator as the color contraction of the two heavy paths $B$ with a probe difference $\Delta J$. At zero field $B=I$, and cubic symmetry gives $\Delta J=0$. The first-order color matrices are traceless. The quadratic coefficient of the numerator is therefore
\begin{equation}
 I:\Delta J^{(2)}+B^{(1)}:\Delta J^{(1)} .
\end{equation}
The first term is common to all actions. The second is linear in the first-order change of the heavy paths. Both cancel in Eq.~(\ref{eq:nullhyp}). Only the common nonzero free denominator enters at this order. The argument extends to normalized Fourier differences with zero free numerator and to a log ratio with a third static line. An individual density need not obey this cancellation. For these differences, a nonzero $\mathcal H$ reveals terms beyond quadratic order at the given time and cutoff.

\subsection{Tests on quenched gauge fields}\label{sec:gaugeres}
We use Wilson gauge fields, a Wilson valence quark and a conserved temporal current. We check the implementation on public example fields~\cite{Knuettel,Pfahler}. The first ensembles use $\beta=5.70$, $8^3\times16$ and $\kappa_{\rm v}=0.150$. The pseudoscalar effective mass at half the temporal period is about 1.23 GeV. We define $r_0$ by $r_0^2 F_{\rm static}(r_0)=1.65$ and adopt the quenched convention $r_0=0.50~\fm$~\cite{Sommer,YKoma}. With $r_0/a=2.922(9)$~\cite{Necco}, the separation $2a$ is $0.3422(11)$ fm and $Q^2=0.820(5)~\gev^2$. The errors come from the measured scale at fixed $r_0$. If we vary $r_0$, all lengths scale with $r_0$ and squared momenta with $r_0^{-2}$.

\begin{table*}[t]
\caption{Planned measurements and later checks. Counts refer to measured gauge fields. Comparisons within each ensemble use the same fields. Independent repeats test previously chosen observables.}
\label{tab:design}
\begin{ruledtabular}
\begin{tabular}{p{0.23\textwidth}p{0.34\textwidth}p{0.35\textwidth}}
Sample & Choice made before measurement & Use of the results\\\hline
640 early fields & Initial cost and noise tests complete & Chose two harmonics after inspecting data\\
800 fields, then 640 new & $K$ and $D_1$ at $5a$ for two standard actions & Paired test and separate repeat\\
640 fields, axial matching & Opposite kernel signs at the quarks & Led to matching all coordinate planes\\
960 fields, plane matching & Compare X$'$ and Z$'$ at the first site & Later checked compensation at the next site\\
400 repeat, 400 with U$'$ & Repeat $\delta' C_2$, then test U$'$ minus M$'$ at $C_1$ & Paired test of a different link construction\\
480 larger box, 320 broader source & New volume or source & Later tested the original calibration\\
960 fields, five times & $C$, $\mathcal H[C]$ and insertion sums & Time dependence with the same actions\\
1920 new, same five times & Slope for U$'$ minus M$'$, $4a$ to $6a$ & Independent repeat after the first time scan\\
160 finer, 120 near target & Matched lengths, then $0.20,0.40~\fm$ & Finite-time tests at two spacings\\
80 new at $a=0.10$ fm & HYP2 sign of $D_{\rm in}$ at $2a,4a$ & Separate test after examining both older meshes\\
32 new at $a=0.05$ fm & Three separations in M$'$, paired precision test & Check of short-distance sensitivity at fixed $T$\\
16 later, same streams & Larger intervals after further gauge updates & Check prompted by a hot--cold mass difference
\end{tabular}
\end{ruledtabular}
\end{table*}

In Table~\ref{tab:design}, $\delta'$ denotes X$'$ minus Z$'$. Unless stated otherwise, we use a paired jackknife and omit one block of ten consecutive fields at a time. We form ratios after averaging correlators. Appendix~\ref{app:gauge} gives the sources, identities, gauge updates and checks on block size.

\paragraph{Spatial weighting.}
On an independent sample of 800 fields at $T=5a$, the local difference changes sign between the two standard HYP actions~\cite{Della}. We find $100C=+0.850(29)$ for HYP1 and $-0.335(18)$ for HYP2. The integrated $D_1$ is positive for both. Writing $\delta$ for HYP1 minus HYP2 on the same fields, we obtain
\begin{align}
 100\,\delta D_1&=2.005(136),&
 100\,\delta K&=0.449(94).
 \label{eq:validation}
\end{align}
Thus $\delta K/\delta D_1=0.224(33)$. Omitting one entire stream at a time gives an error of 0.069. A separate 640-field repeat gives $0.177(50)$, with a whole-stream error of 0.065. This reduction depends on the actions and kinematics. A separate model test compares confinement geometries at the same box size, free source profile and propagation time. On the original mesh $K$ retains a fraction 0.874 of the model difference in $D_1$. Each ratio uses the differences for its own comparison.

\begin{figure*}[t]
\centering
\includegraphics[width=\textwidth]{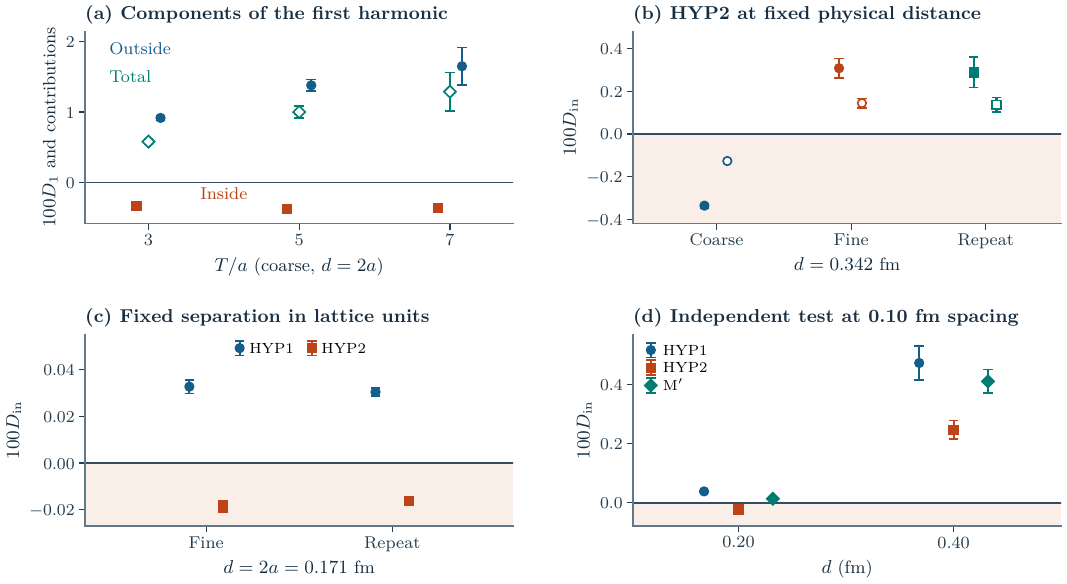}
\caption{Sign test of Eq.~(\ref{eq:cubetest}) at the lowest axial momentum. (a) On 800 fields with HYP2 and $d=2a$, the inner contribution is negative at all three times. The outer contribution and total are positive. (b) HYP2 at fixed physical $d$ and $T\simeq0.513$ fm on the coarse lattice and two independent samples of 120 and 80 fields on the finer lattice. Filled symbols count the cube boundary in full. Open symbols assign half weight per boundary face. (c) The same fine fields as in (b) with each heavy quark one lattice step from the midpoint. (d) Test of the predicted HYP2 signs on 80 new fields at $T=0.50$ fm. Shading marks values excluded by the scalar models. Error bars use paired blocks of ten fields in (a)--(c) and five in (d). Some are smaller than the symbols.}
\label{fig:reflection}
\end{figure*}

\paragraph{A negative contribution inside the cube.}
For HYP2 at $5a$ the 800 fields give
\begin{align}
 100D_{\rm in}&=-0.379(14),&
 100D_{\rm out}&=1.380(85).
 \label{eq:inner}
\end{align}
The inner sum stays negative at $3a$ and $7a$ [Fig.~\ref{fig:reflection}(a)]. At $5a$ the local current gives $100D_{\rm in}=-0.167(5)$. With HYP1 and the conserved current we find $100D_{\rm in}=+0.797(27)$. The two reference models on this mesh give $+0.298$ and $+0.396$, respectively. Thus the positive HYP2 total hides an inner sign that neither scalar model allows. At $d=2a$ the weight in $K$ vanishes throughout this cube, including its boundary, and changes the weights outside.

Does the sign track the physical separation or the number of lattice steps between the quarks? At fixed $d\simeq0.342$ fm and $T\simeq0.513$ fm, refining the grid places each quark two steps from the midpoint, up from one. For HYP2, $100D_{\rm in}$ changes from $-0.336(11)$ to $+0.309(46)$ [Fig.~\ref{fig:reflection}(b)]. At $d/a=2$ on the finer grid it is again negative, $-0.0185(23)$ [panel (c)]. Increasing the separation from $2a$ to $4a$ on the same fields gives a paired change of $+0.3275(445)$, with $+0.3053(708)$ in the repeat. Here the sign follows the number of lattice steps more closely. Its sensitivity to the lattice spacing and operator prevents us from inferring a physical resolution distance.

Before measuring 80 new fields at a spacing of 0.10 fm, we predicted a negative HYP2 sign at $2a$ and a positive one at $4a$ [Fig.~\ref{fig:reflection}(d)]. At $T=0.50$ fm we obtain
\begin{align}
 100D_{\rm in}(0.20)&=-0.0224(26),\nonumber\\
 100D_{\rm in}(0.40)&=+0.248(31).
 \label{eq:signvalidation}
\end{align}
The paired increase is $0.270(30)$ with five-field blocks and $0.270(32)$ when we omit one entire stream at a time. The local current gives $-0.0088(10)$ and $+0.122(15)$. At 0.20 fm all four streams give a positive inner sum for HYP1 and M$'$ and a negative one for HYP2. The total $100D_1$ is $0.319(124)$ for HYP1 and $0.373(87)$ for HYP2. In an exploratory comparison using five-field blocks, the paired HYP1 minus HYP2 difference is $100\,\delta D_{\rm in}=+0.0611(35)$ inside the cube and $100\,\delta D_1=-0.054(143)$ overall. The full spatial sum alone would miss the sign change.

\paragraph{Static-action dependence.}
For X$'$ and Z$'$ the linear vertices agree on the coordinate planes at zero frequency. For a third static line the one-exchange kernel suggests $C_{\rm X'}>C_{\rm Z'}$ with opposite signs. For a propagating light quark, linear matching guarantees only the quadratic cancellation in Eq.~(\ref{eq:weaknull}). On 960 fields at $5a$ both measured values are positive and their difference is consistent with zero. We do resolve the second difference,
\begin{equation}
 100\,\mathcal H[C]=0.0223(55).
 \label{eq:curvedata}
\end{equation}
The whole-stream error is 0.0031. Applying a common shift and scale factor to all three weak-field results would leave this second difference zero. The test with three static lines also gives a nonzero second difference. In that case we can calculate the signs for one exchange at finite time (Appendix~\ref{sec:planeobs}). Appendix~\ref{sec:fullvertex} tests a change in the link construction that leaves the entire linear vertex fixed.

\subsection{Testing the time dependence}\label{sec:times}
To check whether the result at $T=5a$ persists, we use independent streams with $T/a$ from 3 to 7 and all four primed actions on every field. For odd $T/a$ we insert the Wilson current on the temporal link centered at the midpoint. For even $T/a$ we average the two adjacent links with their common three-point normalization. We also sum normalized insertions over all links except the first and last and take the slope of this sum with respect to $T/a$ [Eq.~(\ref{eq:summation})].

\begin{figure*}[t]
\centering
\includegraphics[width=\textwidth]{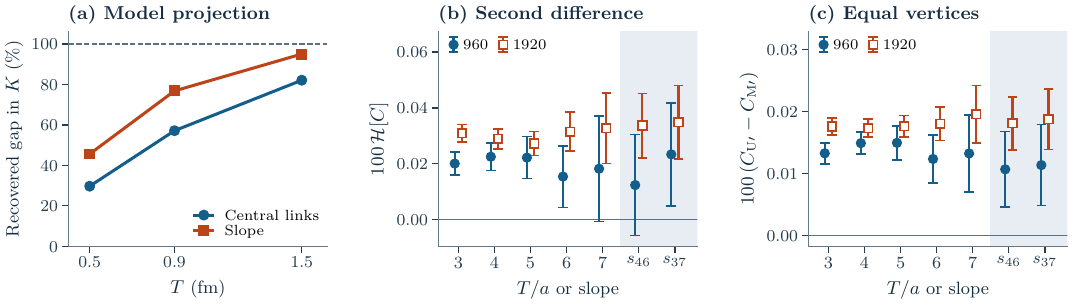}
\caption{Midpoint and slope measurements. (a) Fraction of the ground-state difference in $K$ (I minus II) recovered at finite time for $d=0.10$ fm and $t=0.50~\gev^2$. Both models use a Gaussian source of width 0.204 fm. (b) Quenched second difference $\mathcal H[C]$ at $d=2a$. (c) Change in $C$ from M$'$ to U$'$ on the same fields. In (b) and (c) the first five points use the central links and the last two give slopes [Eq.~(\ref{eq:summation})] over the indicated intervals in lattice units. Points within each sample are correlated. The scales and observables differ between (a) and (b),(c).}
\label{fig:time}
\end{figure*}

A large ground-state probability can coexist with a sizable error in the directional signal. The signal and its finite-time bias can both be first order in the angular interaction, even when the loss of ground-state probability is second order [Eq.~(\ref{eq:transitions})]. For forces I and II at $d=0.10$ fm we propagate the same Gaussian amplitude of width 0.204 fm. At $T=1.50$ fm both states at $T/2$ have a ground-state probability of $99.8\%$. Yet the two central links recover only $82\%$ of the ground-state difference in $K$. The slope between $T\pm 0.05$ fm recovers $95\%$ [Fig.~\ref{fig:time}(a)]. Even at 1.55 fm the midpoint alone gives only $84\%$. Choosing the Gaussian width by minimizing the energy at $d=0$ gives $97\%$ with the slope already at $0.90$ fm. Appendix~\ref{app:onset} tests this bias. The statistical cost of a slope requires a separate measurement.

For the gauge fields we define $C_{\rm diff}=C_{\rm U'}-C_{\rm M'}$. The links for U$'$ and M$'$ have the same linear coupling at every momentum and differ in their nonlinear terms (Appendix~\ref{sec:fullvertex}). On 960 fields the midpoint values of $\mathcal H[C]$ at $4a,5a,6a$ are positive. The slopes for both observables have larger errors [Fig.~\ref{fig:time}(b),(c)]. We found $100s_{C_{\rm diff}}(4,6)=0.0107(61)$ and chose this slope for an independent repeat on 1920 new fields. The repeat gives
\begin{align}
 100s_{C_{\rm diff}}(4,6)&=0.0181(43),\nonumber\\
 100[s_{C_{\rm diff}}(4,6)-C_{\rm diff}(5)]&=0.0005(34).
 \label{eq:repeat}
\end{align}
Here $C_{\rm diff}(5)$ uses the central link. The wider interval gives $100s_{C_{\rm diff}}(3,7)=0.0188(48)$. Both midpoint and slope detect the change from M$'$ to U$'$. Evidence for the second difference is weaker. The repeat gives $100s_{\mathcal H[C]}(4,6)=0.0337(115)$, with an error of 0.0212 when we omit one stream at a time. Excited states could still affect both estimators in the same way.
\subsection{Two lattice spacings at fixed separation}\label{sec:physical}
At fixed physical separation and propagation time, both $D_1$ and $K$ for M$'$ increase on the finer lattice (Appendix~\ref{app:target}). The dependence on the lattice setup persists even when the two source sites have zero weight.

\subsection{The response at 0.20 and 0.40 fm}\label{sec:target}
We measure the two longer separations in Table~\ref{tab:third} on 120 fields at $\beta=5.95980319$ on an $18^3\times24$ lattice. In the same scale convention $a\simeq0.10$ fm. The pseudoscalar effective mass at half the temporal period is 1.251(4) GeV. The lowest axial momentum gives $t=0.474~\gev^2$, close to the model example. We use M$'$ as the reference action and keep the same physical source geometry when we double the sites per axis in Sec.~\ref{sec:finer}.

\begin{table*}[t]
\caption{Responses on the $18^3$ lattice, all multiplied by 100. The quenched results use the conserved current and M$'$. All columns use the lowest axial momentum except $A_{0.50}$, a cosine moment at $t=0.50~\gev^2$ using shortest periodic distances. Model predictions use the same free source profile and propagation time. Each pair compares the half perimeter ($\Delta$) with the junction ($Y$). The final pair uses a light kinetic mass fitted separately for each force at $d=0$ and $T=0.50$ fm.}
\label{tab:target}
\begin{ruledtabular}
\begin{tabular}{ccrrrrrrrr}
&&\multicolumn{4}{c}{Quenched, 120 fields}&\multicolumn{2}{c}{Spectrum fit}&\multicolumn{2}{c}{Point match}\\
$T$ (fm)& $d$ (fm)&$A$&$D_1$&$K$&$A_{0.50}$&$A_\Delta$&$A_Y$&$A_\Delta$&$A_Y$\\\hline
0.50 & 0.20 &0.709(110)&0.542(83)&0.195(43)&0.750(116)&0.75&1.93&0.80&1.62\\
0.50 & 0.40 &2.245(311)&1.704(236)&0.519(110)&2.376(328)&2.65&4.65&2.70&4.06\\
0.90 & 0.20 &1.455(437)&1.047(320)&0.620(216)&1.53(46)&1.14&3.84&1.10&2.68\\
0.90 & 0.40 &$4.01\pm2.55$&$2.92\pm1.87$&$1.25\pm1.31$&$4.24\pm2.67$&4.31&9.08&3.98&6.82
\end{tabular}
\end{ruledtabular}
\end{table*}

At $T=0.50$ fm we resolve a directional response at both distances (Table~\ref{tab:target}). At $d=0.20$ fm the four primed actions give $100A$ between 0.698 and 0.727. If $A$ grows as $d^2$, doubling $d$ should quadruple $A$. The paired difference $100[4A(0.20)-A(0.40)]$ is $0.59(39)$ at $T=0.50$ fm and $1.81\pm2.53$ at $0.90$ fm. Both results are consistent with quadratic growth.

The independent 80 fields in Fig.~\ref{fig:reflection}(d) give $100A(0.20)=0.377(127)$ for M$'$ at $0.50$ fm. Combining all 200 fields at this time gives $100A(0.20)=0.571(86)$ and $100A(0.40)=2.01(25)$.

Evolving each reference Hamiltonian from the free smearing profile [Eq.~(\ref{eq:finiteT})] gives predictions at the measured momentum and time. The asymmetries in Table~\ref{tab:target} lie closer to the half-perimeter predictions. At $d=0$ and $T=0.50$ fm, however, the transform is $0.7678(23)$, well above the predictions of 0.6670 and 0.6763. After seeing this difference we fit only the light kinetic mass in each model to this value. The half perimeter remains closer in $A$. Both models still miss the transform at $d=0$ and the longer time by about 0.011 (Appendix~\ref{app:target}).

Identifying the force would require a consistent description of the state, the current and the dependence on lattice spacing. Even at fixed calibration, changing the volume or source can lead the scalar and directional observables to favor different models (Appendix~\ref{app:transferdata}).
\subsection{Can the finer lattice resolve the difference?}\label{sec:finer}
We measured all three separations on the same 32 quenched fields at $a=0.05$ fm. They span $2a,4a,8a$. These short runs test the attainable precision. We cannot establish thermal equilibrium from them. On the $36^3\times48$ lattice we keep the box size, $T=0.50$ fm, free source width and $t=0.47445~\gev^2$ of the shorter time in Table~\ref{tab:target}. We use common origins, axes, endpoints, conserved insertion and M$'$ transport throughout. We also measure coincidence, two other static actions and the local current. Errors use paired deletions of two fields within a stream unless specified otherwise.

\paragraph{Matching at the measurement time.}
Propagating I and II from Table~\ref{tab:third} gives $100A(0.10)=0.491$ and 0.247, with small residual differences at both longer distances. We refit the second force to the 44 masses and to the predictions of I at 0.20 and 0.40 fm at this time. We call the resulting force $\mathrm{II}_T$ (Appendix~\ref{app:finer}). Neither $A(0.10)$ nor any gauge measurement enters these fits. The short-distance ratio is now 1.79 (Table~\ref{tab:finer}).

\begin{table*}[t]
\caption{Three separations on the same $36^3$ fields. Responses and model predictions are multiplied by 100. The transverse sum divided by its error is $s_\perp$. Parentheses give jackknife standard errors. The intervals for $100A$ use a nominal 95\% Fieller construction with 16 blocks. At 0.40 fm the data do not resolve the transverse denominator at this confidence level. We omit the measured ratio there. Stars mark the values used to tune $\mathrm{II}_T$. $Z_i$ gives half the difference between the two models in units of the measured error at their midpoint [Eq.~(\ref{eq:pairedprecision})].}
\label{tab:finer}
\begin{ruledtabular}
\begin{tabular}{crrrrrrrr}
&\multicolumn{5}{c}{Conserved current, M$'$}&\multicolumn{2}{c}{Scalar $100A$}&\\
$d$ (fm)&$100A$&Fieller set&$100D_1$&$100K$&$s_\perp$&I&$\mathrm{II}_T$&$Z_i$\\\hline
0.10&$0.441(339)$&$[-0.255,1.222]$&$0.333(255)$&$0.212(147)$&10.96&0.4906&0.2734&0.322\\
0.20&$1.074(702)$&$[-0.615,2.608]$&$0.808(529)$&$0.468(279)$&5.95&1.4970&$1.4970^*$&$<10^{-7}$\\
0.40&---&unbounded&$0.09\pm1.97$&$-0.342(893)$&2.11&4.0891&$4.0891^*$&$<10^{-7}$
\end{tabular}
\end{ruledtabular}
\end{table*}

\begin{figure*}[t]
\centering
\includegraphics[width=\textwidth]{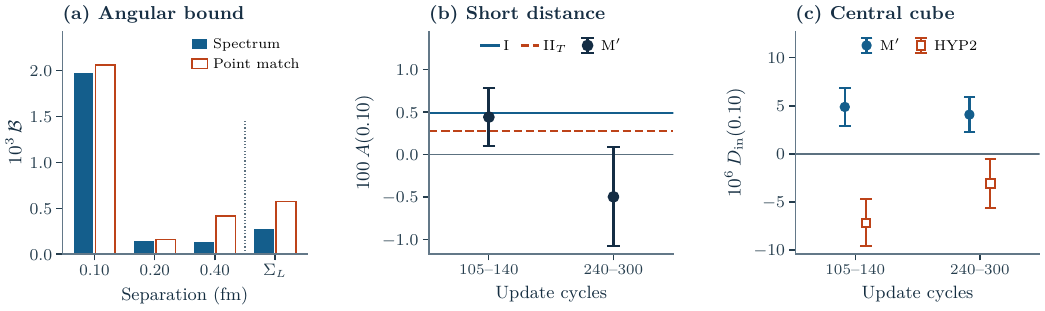}
\caption{Three distances at $T=0.50$ fm. (a) Largest angular difference between I and $\mathrm{II}_T$ under Eq.~(\ref{eq:angularbound}). $\Sigma_L$ adds the bounds at 0.20 and 0.40 fm. Filled bars use the masses from the spectrum fit. Open bars use kinetic masses adjusted to the coincident transform on the first 32 fields, with no further matching at the two longer distances. (b) Measured asymmetry at 0.10 fm and the two spectrum-based predictions. (c) Inner contribution to $D_1$ at the same separation for two static actions. Points in (b) and (c) use separate windows of the same four streams. Error bars use two-field blocks.}
\label{fig:finer}
\end{figure*}

\paragraph{How much can an angular weight gain?}
We first ask how far apart the model predictions can be, before considering noise. For the two normalized maps let $q=\rho_{\rm I}-\rho_{\mathrm{II}_T}$. Consider \emph{all} linear weights $w$ with $|w|\leq1$ and zero mean over cyclic permutations of the three coordinates at each site. Write $q_i$ for the three cyclic values. The largest possible absolute difference is
\begin{align}
 \mathcal B(d)&=\max_w\left|\sum_{\by}w(\by)q(\by)\right|\nonumber\\
 &=\tfrac13\sum_{\by}(\max_i q_i-\min_i q_i).
 \label{eq:angularbound}
\end{align}
To see this, subtract the median of the three $q_i$ from each value. The weighted sum is unchanged because the weights add to zero. Its magnitude cannot exceed the range of the three values. We reach that limit by giving the largest, middle and smallest values weights $1,0,-1$, averaging the weights in case of ties. This bound concerns one linear measurement per separation with a common sitewise normalization. It does not apply directly to the ratio $A$.

At 0.10 fm a simple rule reaches this limit. Compare $|z|$ with $|x|$ and $|y|$. In the computed maps $q(z,x,y)>q(x,z,y)$ for every $|z|>|x|$. Hence the largest of the three $q_i$ occurs when the largest absolute coordinate lies along the pair. With $\operatorname{sgn}(0)=0$ the weight
\begin{equation}
 w_{\rm sgn}=\tfrac12\sum_{j=x,y}\operatorname{sgn}(|z|-|j|)
 \label{eq:orderweight}
\end{equation}
attains the bound. This ordering holds numerically for the density difference of these two forces. Equation~(\ref{eq:order}) alone does not imply it.

At the three distances $10^3\mathcal B=1.968,0.1415,0.1268$. Thus a coordinate comparison at 0.10 fm separates these predictions 13.9 times more than even the best allowed weight at either longer distance [Fig.~\ref{fig:finer}(a)]. Even if we choose the best weight separately at each longer distance and add the two differences, the signal at 0.10 fm is still 7.34 times larger. Even $D_1/2$, normalized to the same unit bound, gives 2.73 times their sum. The advantage extends well beyond the sites next to the pins. Omitting the entire central cube of 27 sites retains $99.93\%$ of the gap for $w_{\rm sgn}$ and more than $99.99\%$ for $D_1$. With its modified exterior weight $K$ retains $66\%$ of the $D_1$ gap.

\paragraph{What the fields resolve.}
For I and $\mathrm{II}_T$ the three-standard-error midpoint criterion at 0.10 fm requires $\sigma_A\leq0.000362$, or $v\leq0.000172$ for independent transforms. For scale, the 200 coarser fields at 0.20 fm have correlation 0.940 between transforms. Their $\sigma_A=0.000862$ corresponds via Eq.~(\ref{eq:precision}) to an equivalent independent error $v=0.000467$, close to the ground-state target of 0.00048 and 2.7 times the finite-time target.

On the new fields the measured $A(0.10)$ contains both predictions within one standard error. Half the difference between the predictions amounts to 0.322 standard errors in the midpoint test. Reaching three standard errors would require reducing this error by a factor of $3/0.322\simeq9.3$ if the signal stays the same. Including the two longer distances and the measured correlations raises the score only to 0.354. For the original I and II the two longer distances together give 0.009 and all three give 0.392. The shortest distance carries most of the information. The corresponding single-distance scores for $D_1,K$ and the exploratory $w_{\rm sgn}$ are 0.288, 0.333 and 0.227. Maximizing the response difference need not maximize statistical precision.

The sign test probes a different feature. At 0.10 fm, $10^6D_{\rm in}$ is $+4.89\pm1.94$ in M$'$ and $-7.16\pm2.44$ in HYP2. The paired difference is $12.05\pm2.02$. The scalar predictions differ by only 0.022 in the same units. Changing the action has a large effect precisely where the models differ very little. Keeping the full map lets us check the rest of the volume separately.

\paragraph{Dependence on the starting fields.}
Hot and cold starts gave different pseudoscalar masses even though the plaquettes agreed closely. In 16 later fields from the same streams, the mass difference shrank and the central value of $A(0.10)$ changed sign [Fig.~\ref{fig:finer}(b)]. Neither window resolves the sign. We keep them separate and treat the result as a feasibility test (Appendix~\ref{app:finer}).
\section{From a fixed pair to a moving hadron}\label{sec:mobile}
\subsection{Conditional response}
For spin-averaged $ccn$ at $0.50~\gev^2$, the two reference Hamiltonians give $A_{\rm cond}(0.20)=0.74\%$ and $2.09\%$. The ratio falls from 4.17 for fixed sources to about 2.8 for moving quarks. The doubling factors are about 4.1 and 3.2. For $bbn$ the corresponding asymmetries are $0.80\%$ and $2.72\%$. The predicted asymmetries thus remain distinct when we include motion and spin.

The leading coefficient of $q_2$ depends on the wave function at larger separations. To see why, we add a force that acts only beyond $0.20~\fm$ and tune one parameter to keep the calculated $\X$ mass fixed. At smaller separations the pinned densities remain identical at every momentum. Yet the conditional asymmetry at $0.20~\fm$ changes from $0.74\%$ to $1.61\%$ (Appendix~\ref{sec:exterior}). The wave function at larger separations sets the boundary conditions for the interior solution.

Equations~(\ref{eq:local}) and (\ref{eq:fourlaw}) test the local force. For Eq.~(\ref{eq:bridge}) write $v_4=z\sigma c_4$ and define $Z_4(d)=-36q_4(d)/(M\sigma c_4 d^3)$. The next correction contains both $d\log d$ and $d$ (Appendix~\ref{app:fourth}). Both cancel in
\begin{equation}
 T_4(h)=4Z_4(h)-4Z_4(2h)+Z_4(4h).
 \label{eq:Tfour}
\end{equation}
At $h=0.05$ fm we find 0.980 for the pure $\pa+B_0$ junction and 0.003 for the pair. Individual $q_4$ values can even change sign between 0.10 and 0.20 fm. This accuracy requires large samples and deteriorates for forces with a separate onset scale. The leading asymmetry is easier to measure.

An equal-time three-density correlation~\cite{AlexandrouThree} could probe this response with two heavy insertions at $\pm\br/2$ and an isovector light insertion at $\by$. In the valence approximation the heavy densities must act on distinct lines. QCD would require separate treatment of same-line contractions, contact subtractions and current matching.

\subsection{A ratio of moving-state monopoles}\label{sec:dynamic}
We average over spin before taking the ratio,
\begin{equation}
 \bar F_B=\frac{F_{B,1/2}+2F_{B,3/2}}3,\quad
 \bar F_H=\frac{F_{H,0}+3F_{H,1}}4 .
 \label{eq:spin}
\end{equation}
For a spin-independent probe this average cancels the first-order heavy--light hyperfine contribution around the spin-independent ground state. The triplet heavy-pair interaction survives. We form $\Rt=\bar F_B/\bar F_H(m_\star)$ and tune the heavy antiquark mass to match the spin-averaged masses,
\begin{equation}
 \frac{M_{H,0}(m_\star)+3M_{H,1}(m_\star)}4
 =\frac{M_{B,1/2}+2M_{B,3/2}}3\equiv\bar M_B .
 \label{eq:match}
\end{equation}
For charm we can interpolate in the valence mass to reach this reference. Spin averaging and mass tuning reduce the mismatch in a direct $\X/\bar D$ comparison (Appendix~\ref{app:operator}).

The point Coulomb $\mathsf P$ fit gives $\Delta r_q^2=0.0779~\fm^2$ in the direct ratio and $0.0285~\fm^2$ after matching. Even the sign of the radius difference inferred from lattice plots~\cite{CanD,CanB} depends on the assumed shape (Appendix~\ref{sec:lattice}). A more direct test compares form factors at common spacelike momenta using correlated samples. In the four point Coulomb fits, separating predictions on opposite sides of the five-percent threshold near $t=0.472~\gev^2$ at three standard deviations requires independent fractional errors near $0.234\%$ per channel. The two nearby light-flavor $D$ points in Fig.~2 of Ref.~\cite{CanD} have marginal errors of roughly $2$--$3\%$. This roughly tenfold gap favors comparing directions in the same source state.

\paragraph{Scope and limitations.}
The mass fits sample local minima for specific constituent Hamiltonians. Their spread measures sensitivity to model choices. It gives neither a probability distribution for the forces nor an uncertainty band for QCD. The short-distance coefficients assume local nonrelativistic dynamics and the stated currents. The quenched calculations use a heavy valence quark, small boxes and finite propagation times. The errors measure fluctuations across the sampled blocks. At the finest spacing, dependence on the initial gauge fields leaves open whether slow modes have equilibrated. Several physical or regulator parameters change at once, so these comparisons give no continuum extrapolation. Agreement with a single projected moment would leave the confinement law undetermined.
\section{Conclusions}
Two forces that fit the same 44 masses to about 6 MeV give very different shapes for the light cloud. At a fixed heavy-quark separation of $0.20~\fm$ and $Q^2=0.50~\gev^2$, the asymmetry is $1.28\%$ for the half perimeter and $5.33\%$ for the minimal string. Most of this difference comes from the transverse density. Its size depends on how we treat the light quark. At a common Coulomb width, refitting with square-root kinetic energies reduces the ratio of asymmetries from 3.53 to 1.62.

The dependence on separation tells us when a junction starts to matter. With fixed sources, a linear term at small separation requires a nonanalytic angular interaction under the assumptions of Sec.~\ref{sec:powers}. With moving heavy quarks the conditional response starts at quadratic order. The cubic term carries information about the angular force.

The most useful additional measurement in our comparison is at 0.10 fm. We tuned two forces to give the same asymmetries at 0.20 and 0.40 fm. At 0.10 fm their predictions differ by a factor of 2.39 in the ground state and 1.79 when we repeat the fit at the measured time and momentum. Comparing the absolute longitudinal and transverse coordinates gives the largest possible difference between the two short-distance maps under Eq.~(\ref{eq:angularbound}). It exceeds the best difference at either longer distance by a factor of 13.9. This result concerns the signal for these two forces. The statistical precision also depends on the noise.

On 120 fields in the $18^3$ box at $T=0.50$ fm, we measure $0.71(11)\%$ and $2.25(31)\%$ at 0.20 and 0.40 fm. These values are close to the half-perimeter predictions of $0.75\%$ and $2.65\%$. The disagreement at zero separation and the sensitivity to the static action limit this comparison. Near the sources the measured contribution can even have the opposite sign to that required by the scalar models.

On the finer $36^3$ lattice, removing the central 27 sites leaves over $99.99\%$ of the predicted difference in $D_1$ at 0.10 fm. The present data cannot resolve it. The central value of the asymmetry changes sign between two windows of the same runs, and the transverse sum at 0.40 fm is too noisy to normalize the ratio reliably. A useful next measurement would keep the full spatial maps and both unnormalized sums, check that hot and cold starts agree over longer runs, and measure several propagation times and lattice spacings.

\begin{acknowledgments}
\raggedright
S.K. acknowledges support from the ANCHOR program through the Gyeongbuk ANCHOR CENTER, funded by the Ministry of Education (MOE) and Gyeongsangbuk-do, Republic of Korea (No.~\mbox{2026-ANCHOR-15-104}).
\end{acknowledgments}
\section*{Data availability}
The data supporting the findings of this study are available from the author upon reasonable request.

\appendix

\section{Spectrum inputs and numerical controls}\label{app:cal}

\subsection{Parameter conventions and the reference Hamiltonian}\label{sec:audit}
Before refitting, we evaluated the two-body Hamiltonian of Eqs.~(3.1)--(3.6) of Ref.~\cite{PPNP} using the printed parameters. We converted $78.22998~\mathrm{MeV\,fm}$ and $1144.73573~\mathrm{MeV/fm}$ to $\kappa=0.07822998/(\hbar c)$ and $\sigma=1.14473573(\hbar c)$ in GeV units. We reproduce all eight calculated meson masses in its Table~3.1(a) to within 0.004 MeV. An independent finite-difference integration of the radial equation agrees with the Gaussian solution to better than $10^{-5}$ MeV after extrapolation.

\begin{table}[!tb]
\caption{Test of the printed two-body input of Ref.~\cite{PPNP}. All entries are masses in MeV. The last column uses just nine trial functions and gives upper bounds in these spin sectors, rounded upward.}
\label{tab:audit}
\begin{ruledtabular}
\begin{tabular}{lrrr}
State & Published & Recomputed & Upper bound\\\hline
$\X$ &3622.232&3622.094&3625.739\\
$\Om$ &3724.128&3707.015&3712.300\\
$\Om^*$ &3810.968&3782.788&3785.273\\
\end{tabular}
\end{ruledtabular}
\end{table}

For baryons we find differences of $+11.31$ MeV for $\Lambda$ and $+8.22$ MeV for $\Lambda_c$ relative to Table~3.1(b) of Ref.~\cite{PPNP}. We can place variational upper bounds on the masses for the two $\Om^{(*)}$ entries of Table~4.1 of that work (Table~\ref{tab:audit} here). For this check we restricted the trial space to $S_{cc}=1$ and products $\exp(-\rho^2/u^2-y^2/v^2)$ with $u,v\in\{0.30,0.50,0.80\}~\fm$. In our conventions both upper bounds lie below the tabulated masses. Thus our implementation with the printed inputs does not reproduce the baryon spectrum in those tables. The check cannot identify the cause of the discrepancy. We therefore use independent fits throughout.

For the printed two-body check of Table~\ref{tab:audit}, only the values in Eq.~(3.6) of Ref.~\cite{PPNP} enter. The remaining inputs for this check, with dimensionful quantities in GeV, are
\begin{align*}
 m_n&=0.32955839,&m_s&=0.59242519,\\
 m_c&=1.87387408,&C_0&=1.09822352,\\
 \alpha&=0.28519763,&\beta&=0.666766,\\
 \gamma&=0.16728927,&\delta&=0.150533.
\end{align*}
For direct evaluation of the nine-function check let $\lambda=u_i^{-2}+u_j^{-2}$ and $\omega=v_i^{-2}+v_j^{-2}$. Each normalized pair density has the form $\exp(-r^2/D_r)/(\pi D_r)^{3/2}$ with $D_{12}=1/\lambda$, $D_{13}=D_{23}=1/\omega+1/(4\lambda)$. Its central matrix element divided by overlap is $2(\sigma D_r-\kappa)/\sqrt{\pi D_r}-C_0$, and the P spin coefficient is $2ab/[m_i m_j\sqrt{\pi D_r}(1+a^2D_r)]$. The kinetic term divided by overlap is
\begin{equation}
 \frac{6}{M u_i^2u_j^2\lambda}+
 \frac{3}{\mu_y v_i^2 v_j^2\omega}.
\end{equation}
The finite-difference meson check uses a 10 fm box with 0.002 and 0.001 fm spacings and second-order Richardson extrapolation. The spin-independent AL1 comparison~\cite{AL1} uses $\kappa=0.5069$, $\sigma=0.1653~\gev^2$, and $C_0=0.8321~\gev$. The $n,s,c,b$ masses in GeV are 0.315, 0.577, 1.836, and 5.227, respectively. It gives $\df=0.374~\fm$ for $n$ at $t=0.50~\gev^2$.

\subsection{Finite-mass interactions}

The Hamiltonian includes constituent rest masses and nonrelativistic kinetic energies with the center-of-mass kinetic energy subtracted. For particles $1,2,3=Q,Q,q$ the internal kinetic energy is $\mathbf p_\rho^2/M+\mathbf p_y^2/(2\mu_y)$ with $\mu_y=2Mm/(2M+m)$. The interaction is
\begin{align}
 V&=c_{\rm col}\sum_{i<j}\big[v(r_{ij})+
 w_{ij}(r_{ij})\,\bm\sigma_i\cdot\bm\sigma_j\big]+V_3,\\
 c_{\rm col}&=1\quad(\bar hq),\qquad
 c_{\rm col}=\tfrac12\quad(QQq).
\end{align}
We compare the short-range prescription of Ref.~\cite{PPNP}, denoted P, with a Gaussian G normalized to the same spatial integral,
\begin{align}
 w_{ij}^{\mathsf P}(r)&=\frac{a b}{m_i m_j r}e^{-a^2r^2},&
 w_{ij}^{\mathsf G}(r)&=\frac{2a^2 b}{\sqrt\pi m_i m_j}e^{-a^2r^2},\nonumber\\
 a&=\alpha+\beta\mu_{ij},&
 b&=\gamma+\delta\mu_{ij}.
 \label{eq:hyperfine}
\end{align}
Here $\mu_{ij}=m_i m_j/(m_i+m_j)$. Both integrate to $2\pi b/(a m_i m_j)$ at the same parameters. The point Coulomb pair model with $\mathsf P$ has the same radial and mass dependence as the valence Hamiltonian used for $\Xi_c$--$\Xi_c'$ mixing in Eqs.~(29)--(32) of Ref.~\cite{KimXiMixing}. We fit the parameters of $\mathsf P$ and $\mathsf G$ independently.

The unshifted pair model without a central interaction has $V_3=0$. For $\pa$ and $\ga$ we allow a baryon-only central Gaussian motivated by Refs.~\cite{Noh,PPNP},
\begin{align}
 V_A&=\frac{128}{9}\, \lambda_A\sum_i\frac{1}{m_i}\,{\cal G},\nonumber\\
 {\cal G}&=\exp\left[-\frac18\sum_{i<j}(2\mu_{ij}r_{ij})^2\right].
 \label{eq:three}
\end{align}
The coefficient of $V_A$ is defined without an additional color factor. The factor of two in the Gaussian range does not enter the definition of $\mu_{ij}$ in Eq.~(\ref{eq:hyperfine}). In the pair limit $V_3=V_A+B_0$ for $\pa+B_0$ and $\ga+B_0$. The geometrical change adds $\sigma z(Y-Y_\Delta)$. A prescription without the subscript has $V_A=0$. Unless a width or a width fit is specified in the following auxiliary tables, $w=0$.

\begin{table}[tb]
\caption{Point Coulomb pair fits without $B_0$. Dimensional entries use GeV to the appropriate power. The last three rows give rms mass residuals in MeV for the 44 inputs, the two held-out baryons, and predictions pooled over 20 flavor-group deletions, respectively. The displayed parameters are rounded.}
\label{tab:par}
\begin{ruledtabular}
\begin{tabular}{lrrrr}
& P&G&$\pa$&$\ga$\\\hline
$m_n$ &0.32485&0.33032&0.35288&0.35736\\
$m_s$ &0.61947&0.62091&0.61575&0.61598\\
$m_c$ &1.88597&1.88699&1.87365&1.87380\\
$m_b$ &5.27092&5.27233&5.25776&5.25851\\
$\kappa$&0.52534&0.52500&0.47672&0.48045\\
$\sigma$&0.17198&0.17245&0.19500&0.19392\\
$C_0$&0.90192&0.90504&0.96936&0.96519\\
$\alpha$&0.04694&0.15242&0.11269&0.35097\\
$\beta$&1.24056&1.70198&1.80000&1.80000\\
$\gamma$&0.21625&0.28136&0.18588&0.25991\\
$\delta$&0.07460&0.10943&0.13204&0.13966\\
$10^3\lambda_A$&0&0&$-1.55044$&$-1.56932$\\\hline
Fit&11.92&11.87&7.39&7.44\\
$ccq$&7.89&8.29&4.69&4.37\\
Deletion&28.52&30.52&16.31&16.04\\
\end{tabular}
\end{ruledtabular}
\end{table}

\subsection{Mass inputs and point Coulomb controls}

We minimize the sum of squared mass residuals in MeV with equal weight per state. The 21 mesons comprise $\pi,\rho,K,K^*,\phi$, the pseudoscalar and vector $D,D_s,B,B_s$ multiplets, $B_c$, $\eta_c,J/\psi,\eta_b,\Upsilon$, and $\eta_c(2S),\psi(2S),\Upsilon(2S)$. The 23 baryons comprise the light octet and decuplet isomultiplets, $\Lambda_Q,\Sigma_Q^{(*)},\Xi_Q,\Xi'_Q,\Xi_Q^*,\Omega_Q$ for $Q=c,b$, and $\Omega_c^*$. Appendix~\ref{app:cal} gives the numerical inputs from Ref.~\cite{PDG} and the state-by-state residuals. We do not count hyperfine splittings a second time. The $\X$ isospin average $3620.76$ MeV and $\Om$ mass $3725.9$ MeV~\cite{Xipp,Xip,Omegacc} are held out. The two experimental inputs share reference masses, so we use their rms residual only to describe the size of the discrepancies.

For the spectrum we permute the Gaussian exponents among the three pair distances. The basis is independent of the masses, so the Hellmann--Feynman energy derivatives require no derivatives of the basis. We refine several local solutions in larger bases and choose the one with the smallest residual on the fitted masses. Table~\ref{tab:par} lists the point-Coulomb pair fits. Section~\ref{sec:yresults} compares the two geometries with a variable Coulomb width. The upper limit $\beta=1.8$ is active in both central-force extensions. Releasing this bound gives $\beta=1.819$ and 2.289, with rms residuals of 7.39 and 7.40 MeV. The corresponding $\X$ matched crossings change by less than $0.005~\gev^2$.

To test extrapolation, we group states by their valence quarks and refit after removing one group at a time. Bottomonium accounts for part of the reduction in the overall error in Table~\ref{tab:par}. The central extension improves the group rms error in only 10 of 20 groups for P and 9 for G. The two withheld $ccq$ masses alone place little constraint on the wave functions. For instance, removing all eight mesons containing two heavy constituents permits pair fits with $ccq$ rms residuals near 9 MeV but rms errors above 180 MeV on those eight mesons.

Table~\ref{tab:calibration} reports the point Coulomb pair calibration without $B_0$. For charge multiplets we use the specified representative masses or isospin averages. For broad states we treat the quoted masses as approximate targets. Equal weights prevent a few precisely measured masses from dominating the fit. The fit residual measures the model's agreement with the input masses and has no interpretation as a measurement uncertainty.

\begin{table*}[!t]
\caption{Calibration masses and signed theory-minus-input residuals, in MeV. Each side of the table is ordered independently. Mass targets are taken from the 2026 Summary Tables~\cite{PDG}. The two $ccq$ test masses and all form factors are excluded from the objective.}
\label{tab:calibration}
\begin{ruledtabular}
\begin{tabular}{lrrrrr@{\qquad}lrrrrr}
Meson & Input & P & G & $\pa$ & $\ga$ & Baryon & Input & P & G & $\pa$ & $\ga$\\\hline
$\pi$ & 138.039 & +0.66 & +1.35 & +1.80 & +0.56 & $N$ & 938.919 & +6.12 & +6.60 & +1.72 & +3.08\\
$\rho$ & 775.160 & $-$45.83 & $-$43.87 & $-$6.16 & $-$6.02 & $\Delta$ & 1232.000 & +20.62 & +20.98 & +5.17 & +5.12\\
$K$ & 495.644 & $-$3.36 & $-$3.07 & $-$5.05 & $-$2.72 & $\Lambda$ & 1115.683 & +5.68 & +5.00 & +5.31 & +5.59\\
$K^*$ & 893.720 & $-$11.97 & $-$11.72 & +11.73 & +12.03 & $\Sigma$ & 1193.154 & +9.36 & +11.10 & +2.65 & +2.51\\
$\phi$ & 1019.460 & $-$3.34 & $-$3.72 & +7.23 & +7.78 & $\Sigma^*$ & 1384.610 & +16.07 & +15.69 & +6.20 & +6.03\\
$D$ & 1867.250 & $-$12.08 & $-$12.41 & $-$0.57 & $-$1.01 & $\Xi$ & 1318.285 & +13.27 & +13.55 & +13.70 & +13.12\\
$D^*$ & 2008.565 & $-$2.40 & $-$3.15 & +6.16 & +6.38 & $\Xi^*$ & 1533.400 & +6.28 & +5.47 & +1.49 & +1.29\\
$D_s$ & 1968.350 & $-$1.07 & +0.28 & +1.62 & +2.01 & $\Omega$ & 1672.450 & $-$0.86 & $-$1.84 & $-$3.53 & $-$3.60\\
$D_s^*$ & 2112.200 & $-$4.63 & $-$5.07 & $-$6.36 & $-$5.72 & $\Lambda_c$ & 2286.460 & $-$14.49 & $-$16.48 & $-$12.65 & $-$12.85\\
$\eta_c$ & 2984.090 & +25.41 & +25.70 & +15.82 & +16.41 & $\Sigma_c$ & 2453.457 & $-$10.83 & $-$9.55 & $-$14.47 & $-$14.92\\
$J/\psi$ & 3096.900 & +21.25 & +20.90 & +7.68 & +8.28 & $\Sigma_c^*$ & 2518.097 & +1.91 & +1.36 & $-$6.07 & $-$5.89\\
$B$ & 5279.565 & $-$1.36 & $-$1.73 & +6.92 & +6.49 & $\Xi_c$ & 2469.145 & +1.51 & +1.30 & +3.74 & +2.94\\
$B^*$ & 5324.750 & +9.86 & +9.19 & +14.91 & +15.22 & $\Xi'_c$ & 2578.550 & $-$8.22 & $-$7.37 & $-$7.25 & $-$8.38\\
$B_s$ & 5366.930 & $-$8.24 & $-$7.51 & $-$6.91 & $-$7.25 & $\Xi_c^*$ & 2645.705 & $-$3.94 & $-$4.70 & $-$7.44 & $-$7.23\\
$B_s^*$ & 5415.400 & $-$0.05 & +0.02 & $-$2.93 & $-$2.16 & $\Omega_c$ & 2695.300 & $-$2.50 & $-$1.65 & $-$1.90 & $-$3.44\\
$B_c$ & 6274.470 & +11.62 & +11.45 & +3.71 & +3.40 & $\Omega_c^*$ & 2766.000 & $-$7.42 & $-$8.12 & $-$11.77 & $-$11.34\\
$\eta_b$ & 9398.700 & $-$14.27 & $-$15.38 & $-$9.83 & $-$9.62 & $\Lambda_b$ & 5619.570 & $-$8.78 & $-$11.07 & $-$6.74 & $-$6.85\\
$\Upsilon$ & 9460.400 & $-$1.77 & $-$0.87 & +2.43 & +1.75 & $\Sigma_b$ & 5813.100 & +3.93 & +4.59 & $-$0.83 & $-$0.79\\
$\eta_c(2S)$ & 3637.800 & $-$11.03 & $-$10.90 & $-$2.56 & $-$1.45 & $\Sigma_b^*$ & 5832.530 & +13.81 & +13.65 & +6.89 & +7.34\\
$\psi(2S)$ & 3686.097 & $-$6.96 & $-$6.25 & +7.65 & +6.87 & $\Xi_b$ & 5794.350 & +3.13 & +2.85 & +5.99 & +5.48\\
$\Upsilon(2S)$ & 10023.400 & +9.41 & +10.51 & +3.95 & +4.49 & $\Xi'_b$ & 5934.900 & $-$5.69 & $-$5.25 & $-$5.59 & $-$5.83\\
&&&&& & $\Xi_b^*$ & 5953.900 & +3.29 & +3.02 & +1.06 & +1.58\\
&&&&& & $\Omega_b$ & 6045.800 & $-$8.84 & $-$8.26 & $-$9.85 & $-$10.12\\
\end{tabular}
\end{ruledtabular}
\end{table*}

The spectrum basis uses products of three pair-distance Gaussians with all assignments of the widths. The final fit grid contains eight principal widths with four additional short-distance widths in a separate grid. The meson widths span $0.0005$--6 fm in 65 steps. The normalized overlap cutoffs are $10^{-10}$ for baryons and $10^{-11}$ for mesons. For nonidentical light flavors in the singly heavy systems both spin couplings are retained at $J=1/2$. The largest change of any fitted mass on the last basis refinement is below 0.08 MeV at the fitted primary parameters. A separate Jacobi-basis code computes the form factors after fitting.

\subsection{Three-body wave functions}
For the density calculation we use a second implementation based on rearranged Jacobi coordinates~\cite{GEM}. Each primitive has the form
\begin{equation}
 \exp[-\alpha_i\rho^2-\beta_i y^2-2\gamma_i\br\cdot\by].
\end{equation}
The exchange-even and exchange-odd spatial sectors are coupled to $S_{QQ}=1$ and 0, respectively, at $J=1/2$. The two $Qq$ spin matrices have opposite off-diagonal entries of magnitude $\sqrt3$, and triplet-sector diagonal entries $-2$. At $J=3/2$ each Pauli product is unity. Dropping the odd sector would remove a spin-induced correlation. We restrict total orbital angular momentum to zero.

Our main basis has 15 geometric widths for each coordinate in three rearrangements, spanning $0.005$--$3.8$ fm for a pair and $0.035$--$3.8$ fm for the spectator. We add two sets of $9^2$ correlated Gaussians with $\gamma_i/\sqrt{\alpha_i \beta_i}=\pm0.32$. Overlap eigenvalues below $10^{-11}$ of the largest are removed after normalization. A product of two primitives, integrated over $\br$, gives a Gaussian in $\by$ of width squared
\begin{equation}
 \mathcal W_{ij}^{(y)}=\left[\beta_i+\beta_j-\frac{(\gamma_i+\gamma_j)^2}{\alpha_i+\alpha_j}\right]^{-1}.
\end{equation}
The transform is a weighted sum of $\exp[-a_B^2 t\mathcal W_{ij}^{(y)}/4]$. We check the unit sum and Eq.~(\ref{eq:slope}) against the analytic moment $3a_B^2\mathcal W_{ij}^{(y)}/2$ in each term. Enlarging the main pair-model basis from 15 to 18 widths changes $\tf$ for $\X$ by less than $0.00003~\gev^2$. The change from 12 to 15 widths in $\pa,\ga$ is about $0.001~\gev^2$. We retain extra digits in intermediate checks to distinguish numerical changes from model variation.

\subsection{Fixed-source basis and scalar contours}

For $w=0$ we solve Eq.~(\ref{eq:fixed}) in prolate spheroidal coordinates. For $a_d=d/2$ and $r_\pm=|\by\pm\br/2|$ put $s=(r_++r_-)/2=u+a_d$, $\eta=(r_+-r_-)/(2a_d)$. The Jacobian $J=s^2-a_d^2\eta^2$ cancels the Coulomb singularities. In the axially symmetric sector
\begin{align}
 J\nabla^2&=\partial_u[(s^2-a_d^2)\partial_u]
       +\partial_\eta[(1-\eta^2)\partial_\eta],\nonumber\\
 J(V+C_0)&=-\kappa s+\sigma sJ .
\end{align}
We expand in $e^{-\zeta u/2}L_j(\zeta u)P_\ell(\eta)$ with 24 radial functions, even $\ell\leq10$, and $\zeta=2.4~\gev$. Increasing to 32 functions, $\ell\leq16$, and $\zeta=2.9~\gev$ changes the sampled light transforms by less than $10^{-9}$ for the pairwise Cornell tests through $d=2$ fm and $t=2~\gev^2$.

\subsection{Unshifted pair fits}\label{sec:free}
In the $w=0$ point Coulomb $\mathsf P$ model $\df$ for $n$ is 0.371 fm at $t=0.50~\gev^2$. For the independently fitted, variable-width pair models, Table~\ref{tab:free} shows how changing the central interaction alters the result. The fitted widths apply to all two-body Coulomb terms, including those of the quarkonia. The point Coulomb and variable-width fits carry no $B_0$ here.

\begin{table}[!tb]
\caption{Pair fits with variable width. The two mass errors are rms residuals (MeV) on the 44 inputs and on the excluded $1P$ charmonium and $1P,2P$ bottomonium centroids. Both $w$ and $\df$ are in fm. The last column gives the matched $ccn$ crossing in $\gev^2$.}
\label{tab:free}
\begin{ruledtabular}
\begin{tabular}{lrrrrr}
Fit & $w$ & 44 states & $P$ waves & $\df$ & $\tf$\\\hline
P &0.0880&10.77& 9.25&0.3334&0.339\\
G &0.0864&10.66& 9.68&0.3344&0.343\\
$\pa$&0.0459&6.93&12.40&0.3713&0.512\\
$\ga$&0.0459&6.94&12.46&0.3710&0.514\\
\end{tabular}
\end{ruledtabular}
\end{table}
\section{Confinement fits and numerical controls}\subsection{Fitting the Coulomb width}\label{app:widthfit}

The left block of Table~\ref{tab:widthparams} gives the parameters for the intermediate width discussed in Appendix~\ref{sec:smear}. We list the original fit bounds in the same order as the parameters in the table. The intervals for the first four masses in GeV are $[0.19,0.48]$, $[0.35,0.82]$, $[1.25,2.32]$, and $[4.35,5.80]$. In the units of the table the remaining intervals are
\begin{align*}
 0.10&\le\kappa\le0.86,&0.07&\le\sigma\le0.34,\\
 0.10&\le C_0\le1.85,&0.035&\le\alpha\le0.95,\\
 0&\le\beta\le1.80,&0.01&\le\gamma\le0.70,\\
 0&\le\delta\le0.85,&-10&\le10^3\lambda_A\le10 .
\end{align*}
\begin{table*}[!t]
\caption{Pair Hamiltonians at fixed and fitted Coulomb width $w$ in fm. Parameters follow Table~\ref{tab:par}. The masses, $C_0,\alpha,\gamma$ are in GeV and $\sigma,\lambda_A$ in $\gev^2$. The right block gives the coefficients for Table~\ref{tab:free}.}
\label{tab:widthparams}
\begin{ruledtabular}
\begin{tabular}{lrrrrrrrr}
& \multicolumn{4}{c}{Fixed width} & \multicolumn{4}{c}{Fitted width}\\
& P & G & $\pa$ & $\ga$ & P & G & $\pa$ & $\ga$\\\hline
$w$ & $0.10$ & $0.10$ & $0.10$ & $0.10$ & $0.087980$ & $0.086371$ & $0.045907$ & $0.045925$\\
$m_n$ & $0.32539$ & $0.32757$ & $0.34205$ & $0.34431$ & $0.325222$ & $0.327766$ & $0.348131$ & $0.350407$\\
$m_s$ & $0.60401$ & $0.60451$ & $0.60267$ & $0.60281$ & $0.606442$ & $0.607447$ & $0.611627$ & $0.611903$\\
$m_c$ & $1.87334$ & $1.87351$ & $1.86397$ & $1.86397$ & $1.875708$ & $1.876363$ & $1.871514$ & $1.871506$\\
$m_b$ & $5.24872$ & $5.24893$ & $5.23914$ & $5.23931$ & $5.252389$ & $5.253277$ & $5.252310$ & $5.252380$\\
$\kappa$ & $0.82351$ & $0.82124$ & $0.74711$ & $0.74775$ & $0.765369$ & $0.756268$ & $0.549708$ & $0.549716$\\
$\sigma$ & $0.12592$ & $0.12663$ & $0.15031$ & $0.15015$ & $0.133599$ & $0.135239$ & $0.180968$ & $0.181046$\\
$C_0$ & $0.61713$ & $0.62047$ & $0.70693$ & $0.70629$ & $0.667380$ & $0.676992$ & $0.891430$ & $0.891669$\\
$\alpha$ & $0.10649$ & $0.22385$ & $0.13469$ & $0.30110$ & $0.096747$ & $0.207679$ & $0.102726$ & $0.243695$\\
$\beta$ & $0.82935$ & $1.20713$ & $1.49553$ & $1.80000$ & $0.903207$ & $1.321572$ & $1.792650$ & $2.289035$\\
$\gamma$ & $0.23022$ & $0.29572$ & $0.18749$ & $0.25581$ & $0.226831$ & $0.291645$ & $0.182758$ & $0.248851$\\
$\delta$ & $0.06704$ & $0.09959$ & $0.13458$ & $0.16200$ & $0.070589$ & $0.105400$ & $0.147641$ & $0.185955$\\
$10^3\lambda_A$ & 0 & 0 & $-1.32229$ & $-1.32325$ & $0$ & $0$ & $-1.451665$ & $-1.461813$\\
\end{tabular}
\end{ruledtabular}
\end{table*}

For each of the four nonzero widths in the pair fits we start from the two point-Coulomb solutions and seven additional initial parameter sets. We refine up to two distinct candidates within 1 MeV in rms error of the best fit and continue the preferred branch. For the $w=0.10$ fm fits with $V_A$ we use three starts, including the point-Coulomb central fit and the finite-width pair fit supplemented with $\lambda_A=-0.001~\gev^2$.

For the orbital check, put $D_r=(a_i+a_j)^{-1}$ for two Gaussian exponents. With a common angular momentum $\ell$, the smeared Coulomb kernel divided by overlap is
\begin{equation}
 \frac{\Gamma(\ell+1)}{\Gamma(\ell+3/2)\sqrt{D_r}}
 I_{D_r/(D_r+w^2)}(1/2,\ell+1),
\end{equation}
where $I$ is the regularized incomplete beta function. This follows by integrating the representation of $\operatorname{erf}(r/w)/r$ as a superposition of Gaussians. The radial check uses a 6 fm box and the two mesh sizes of Appendix~\ref{app:cal}.

For the right block of Table~\ref{tab:widthparams} we vary $0\leq w\leq0.4$ fm with the second set of relaxed bounds in Appendix~\ref{sec:smear}. The two spin prescriptions have 12 free parameters each, or 13 with $V_A$. For each variant we used five starting points, including three fixed-width solutions. All five converged to the same branch on the initial grid. We repeated the optimization on three larger grids. No parameter reaches a bound in the final fit. In $\ga$ the optimized $\beta=2.289$ exceeds the original upper limit of 1.80. This procedure is a local minimization. On the final two bases the mass changes are below 0.065 MeV. The independent Jacobi calculation agrees on the two excluded baryon masses to 0.0014 MeV.

\subsection{Gaussian matrix elements for the confinement fit}\label{app:treefit}
For a triangle of area $\mathcal A$ with sides $r_i$, the minimum connected length satisfies $Y^2=\sum_i r_i^2/2+2\sqrt{3}\,\mathcal A$ when every angle is below $120^\circ$. Otherwise $Y$ is the sum of the sides adjacent to the largest angle~\cite{YGeometry}. Keeping the second sector matters even at arbitrarily small $d$ in Eq.~(\ref{eq:tree}).

Write the product of two basis functions as a constant times $\exp(-\sum_i p_i r_i^2)$, with $\Lambda=p_1p_2+p_2p_3+p_3p_1>0$. The relative-coordinate measure is $8\pi^2 r_1r_2r_3\,dr_1dr_2dr_3$ on triangles. Its Gaussian integral is $\pi^3/\Lambda^{3/2}$. Order the lengths and set
\begin{align}
 (r_{\min},r_{\rm mid},r_{\max})&=R(u,b,c),\nonumber\\
 b=1-uv/2,\qquad &c=1+uv/2,\nonumber\\
 0<u<1,\qquad &0<v<\min(1,2/u-2).
\end{align}
The measure becomes $8\pi^2R^5u^2bc\,dR\,du\,dv$. With $\mathbf x=(u,b,c)$ and $K_\pi=\sum_i p_i x_{\pi(i)}^2$, a symmetric homogeneous length $R e(\mathbf x)$ has the overlap-normalized matrix element
\begin{equation}
 \frac{4\Gamma(7/2)}{\pi}\Lambda^{3/2}
 \sum_{\pi\in S_3}\int du\,dv\,\frac{u^2bc\, e(\mathbf x)}{K_\pi^{7/2}}.
 \label{eq:shapemat}
\end{equation}
We integrate the excess over the known half perimeter, splitting at $v=(1+u)/(2+u/2)$ when inside the domain. Above this boundary $e=(Y-Y_\Delta)/R=u(1-v)/2$. Below it, use the area formula, rationalizing the difference for small $u$. The rule uses 14 Gauss points per interval in each variable, subdividing $u$ toward zero and at $2/3$ and $\sqrt3-1$.

For the force of Eq.~(\ref{eq:permswitch}) multiply each integrand for the excess by
\begin{align}
 h(z)&=e^{-z}(1+z+2z^2/5+z^3/15),\nonumber\\
 z&=2s\sqrt{K_\pi\textstyle\sum_i x_i^{-2}} .
\end{align}
This follows by integrating $R^6\exp[-K_\pi R^2-(s/R)^2\sum_i x_i^{-2}]$ with $s$ in inverse GeV. It reduces to Eq.~(\ref{eq:shapemat}) for $s=0$.

At $p_1=p_2=p_3$ the ratio $\ave{Y}/\ave{Y_\Delta}=1.098666$ provides a normalization check. We also used independent Gaussian integrals in Jacobi variables. Across the six bases, differences in the 761633 upper-triangle elements of the unswitched excess are below $10^{-14}$ of the tree length before orthogonalization. The largest spectral norm of the difference after multiplying by the overlap and projecting into the retained orthonormal basis is below $1.3\times10^{-7}~\gev^{-1}$. For $\sigma\leq0.34~\gev^2$ this corresponds to a mass difference below $4.5\times10^{-5}$ MeV on the same basis. These comparisons test integration and projection separately from basis truncation.

\subsection{A control with zero hyperangular average}
In the equal-mass Jacobi metric set $\mathcal R_3^2=\sum_i r_i^2/3$. At fixed $\mathcal R_3$ let $\langle\cdot\rangle_\Omega$ denote the uniform average on the five-sphere. Since all lengths in Eq.~(\ref{eq:center}) are homogeneous, the coefficient
\begin{equation}
 c_H=\frac{\langle Y-Y_\Delta\rangle_\Omega}
                 {\langle \ell_H\rangle_\Omega}
     =0.2996941981
 \label{eq:ch}
\end{equation}
is independent of $\mathcal R_3$. The same radial integral cancels in the ratio for any isotropic weight. Equation~(\ref{eq:shapemat}) at equal $p_i$ and direct integration in Jacobi angles agree to $10^{-9}$. The subtraction preserves confinement since $\ell_H\leq2Y_\Delta/(3\sqrt3)$ and $Y\geq Y_\Delta$. Its purpose is to remove the $K=0$ projection of the difference from the pair force~\cite{YHyper}. For a wave function of $\mathcal R_3$ alone the first-order energy shift is then exactly zero. With physical constituent masses and spin forces the wave functions have higher hyperspherical components. We therefore diagonalize and refit without imposing this radial approximation.

At fixed $y>0$, $\ell_H=d-d^3/y^2+O(d^5/y^4)$. To first order the subtraction shifts the potential by a constant independent of the light coordinate. At unchanged couplings the slope of the normalized angular response is identical for $Y$ and $Y_{\rm c}$, and the quadratic monopole coefficient is unchanged as well. The region $y=O(d)$ contributes only at higher orders under the nonrelativistic regularity assumptions of Sec.~\ref{sec:powers}. This control preserves the point Hamiltonian. It need not be the minimum length of a flux network.

\subsection{Geometry fits without the common energy shift}\label{sec:unshifted}
We now fit Eq.~(\ref{eq:yfit}) to exactly the same 21 meson and 23 baryon masses as the pair model. We vary the masses, $\kappa,\sigma,C_0$, the four spin parameters, $w$, and, when present, the strength of $V_A$. The meson and baryon share the same tension within each fit. For each choice of spin and central interactions, the two unshifted fits use the same number of parameters, the same bounds and the same five starting points. We choose the minimum without using densities or doubly heavy masses. Appendix~\ref{app:treefit} gives the matrix elements and numerical checks. We keep $V_A$ in the finite-mass spectrum and in the moving state. For the pinned comparison we retain the fitted Coulomb and confining forces. The short-range $V_A$ has a nonuniform limit at coincidence, as discussed in Appendix~\ref{sec:limit}.

Write $R_A=A(0.40)/A(0.20)$ and $R_D=\Delta(0.40)/\Delta(0.20)$ with distances in fm. Unless indicated otherwise the probe is $n$ at $t=0.50~\gev^2$. In all four independent comparisons the string gives a larger $A(0.20)$ and a smaller $R_A$. The pair fits give $A(0.20)=1.295$--$1.475\%$ and $R_A=3.918$--3.957. The string fits give $2.346$--$4.370\%$ and 2.618--3.666 (Table~\ref{tab:yfits}). Their $5\%$ contours span 0.281--0.355 fm, overlapping the pair interval. For each prescription we repeated both fits 20 times, omitting the same flavor group from each fit in turn. Both inequalities hold in every case (Appendix~\ref{sec:treechecks}).

Even within the original bounds, the two models can give nearly equal $R_A$. Fixing $\sigma$ at its lower endpoint $0.010~\gev^2$ in the P string fit and reoptimizing the remaining parameters gives $R_A=3.915$ at 13.80 MeV rms. To test whether the ratios can agree exactly, we widen the bounds to $\kappa\leq3.5$, $\sigma\geq0.001~\gev^2$ and $C_0\geq-2~\gev$. The freely optimized string gives 13.002 MeV rms and $R_A=3.730$. We then refit the 44 masses at several fixed values of $\sigma$ and choose $\sigma$ to reproduce the pair model's $R_A$. At $\sigma=0.00804~\gev^2$, $\kappa=2.214$, $w=0.251$ fm we find 3.9571 versus 3.9571 for the pair. The rms residual rises to 13.129 MeV. This deliberately selected example misses the bottomonium $1P$ centroid by $-69.7$ MeV. It also gives $A(0.20)=0.02009$ versus 0.01475 and $A(0.20)/A(0.10)=3.62$ versus 3.99. The last ratio tests the response at shorter distances. We can also match the asymmetry itself. This gives substantially larger mass errors in the local fits of Appendix~\ref{app:constrained}.

\subsection{Removing the mean difference between shapes}\label{sec:meangeometry}
An auxiliary length removes the first-order energy shift of a purely hyperradial state. Define
\begin{align}
 \ell_H &=\left(\sum_{i<j}r_{ij}^{-2}\right)^{-1/2},\qquad
 Y_{\rm c}=Y-c_H \ell_H,\nonumber\\
 Y(\lambda)&=Y_\Delta+\lambda(Y_{\rm c}-Y_\Delta).
 \label{eq:center}
\end{align}
The coefficient $c_H=0.2996942$ is fixed by geometry before any fit. The average of $Y_{\rm c}-Y_\Delta$ over the five hyperangles vanishes at every equal-mass Jacobi hyperradius (Appendix~\ref{app:treefit}). The subtraction is symmetric under permutations, vanishes when any two quarks coincide and preserves the linear angular response of $Y$. We use $Y_{\rm c}$ as a control and do not assume it gives the minimum string length.

Refitting P at $\lambda=0$ and 1 gives rms errors of 10.77 and 10.71 MeV on the spectrum and 9.25 and 9.98 MeV on the excluded orbital centroids. The $5\%$ separation moves from 0.3334 to 0.2932 fm. The change in $A(0.20)$ is substantially larger in relative terms, from 0.01475 to 0.05261. The control separates the contribution of shape from the large common shift of baryon energies. A related cancellation can be tested using three static sources alone. Appendix~\ref{app:connected} constructs a mixed difference that vanishes for any sum of pair energies and evaluates it on published data.

\paragraph{Switching the confining length.}

We fix $s$ and refit the other parameters. For nondegenerate triangles the weight changes continuously between the two lengths without a sharp boundary~\cite{YChange}. Since $\ell_H\leq d$, for any $s>0$ the added term is exponentially suppressed as $d\to0$. The leading power of the normalized density agrees with the pair result. For $X=Y_{\rm c}$ the weight depends on shape, and the cancellation of the $K=0$ projection holds exactly only at $s=0$. This prescription does not match the complete static energy to QCD. In particular $\sigma d/2$ in the pair length is independent of the light coordinate and survives in the energy.

Consider $X=Y$, $s=0.20$ fm, and $\pa$. The rms mass error is 6.82 MeV, compared with 6.93 MeV for the corresponding pair model. The excluded orbital errors are 12.68 and 12.40 MeV. The two values of $R_A$ are 3.946 and 3.918. The switch changes the response rapidly below 0.20 fm. The $5\%$ contours are 0.462 and 0.371 fm, the asymmetries $A(0.20)$ are 0.02445 and 0.01295, and $L(0.10)$ is $-0.05138$ versus $+0.00035~\fm^{-1}$. This switch also worsens the two excluded baryon masses, with residuals of $+10.8$ and $+14.4$ MeV. A three-body force can therefore change the density substantially even when the asymmetry nearly quadruples as the distance doubles.

A separate check combines the short-distance weight with the subtraction, $X=Y_{\rm c}$. With $s=0.20$ fm the $\pa$ residuals on the 44 masses, the orbital levels and the two excluded baryons are 7.16, 12.82 and 5.08 MeV. Its $\df=0.3337$ fm falls within the four pair results. Nevertheless $A(0.20)=0.02548$ is almost twice the corresponding pair prediction, and $L(0.10)=-0.05569~\fm^{-1}$. The directional measurement therefore separates these models even when their resolution distances overlap.

\begin{table*}[!t]
\caption{Independent calibrations with common Coulomb width and common meson and baryon tension within each fit. Rows containing $B_0$ allow the common baryon energy shift of Eq.~(\ref{eq:offset}). The first three numerical columns are rms residuals in MeV on the 44 inputs, three excluded orbital centroids, and two excluded $ccq$ masses. The last two blocks use $s=0.20$ fm in Eq.~(\ref{eq:permswitch}). The density is for $n$ at $t=0.5~\gev^2$. We quote $\df$ in fm, $A$ in percent and $L$ in $\fm^{-1}$. The arguments of $A,L$ are full separations in fm. The factors $R_A,R_D$ double $d$ from 0.20 to 0.40 fm.}
\label{tab:yfits}
\begin{ruledtabular}
\small
\setlength{\tabcolsep}{3pt}
\begin{tabular}{llrrrrrrrrrrr}
Length&Fit&44&Orbital&$ccq$&$\df$&$A(0.10)$&$A(0.20)$&$A(0.40)$&$R_A$&$R_D$&$L(0.10)$&$L(0.20)$\\\hline
$Y_\Delta$ & P & 10.77 & 9.25 & 7.28 & 0.3334 & 0.370 & 1.475 & 5.839 & 3.957 & 3.503 & $+0.0001$ & $+0.0016$\\
 & G & 10.66 & 9.68 & 7.66 & 0.3344 & 0.368 & 1.469 & 5.812 & 3.956 & 3.500 & $+0.0002$ & $+0.0016$\\
 & $\pa$ & 6.93 & 12.40 & 4.75 & 0.3713 & 0.325 & 1.295 & 5.073 & 3.918 & 3.491 & $+0.0003$ & $+0.0027$\\
 & $\ga$ & 6.94 & 12.46 & 4.73 & 0.3710 & 0.326 & 1.296 & 5.076 & 3.918 & 3.489 & $+0.0003$ & $+0.0027$\\
\hline
$Y$ & P & 13.02 & 37.67 & 3.35 & 0.2806 & 0.725 & 2.346 & 8.602 & 3.666 & 3.705 & $+0.0278$ & $+0.0196$\\
 & G & 13.30 & 38.98 & 1.86 & 0.2824 & 0.742 & 2.373 & 8.629 & 3.636 & 3.708 & $+0.0297$ & $+0.0216$\\
 & $\pa$ & 9.77 & 25.24 & 20.87 & 0.3549 & 1.865 & 4.370 & 11.438 & 2.618 & 3.527 & $+0.1546$ & $+0.1510$\\
 & $\ga$ & 9.88 & 26.41 & 20.58 & 0.3547 & 1.860 & 4.360 & 11.424 & 2.620 & 3.532 & $+0.1540$ & $+0.1504$\\
\hline
$Y_\Delta+B_0/\sigma$ & $\pa$ & 6.04 & 12.44 & 10.56 & 0.3747 & 0.321 & 1.279 & 5.005 & 3.914 & 3.481 & $+0.0004$ & $+0.0028$\\
 & $\ga$ & 6.06 & 12.39 & 10.27 & 0.3750 & 0.321 & 1.278 & 5.000 & 3.914 & 3.482 & $+0.0004$ & $+0.0028$\\
\hline
$Y+B_0/\sigma$ & $\pa$ & 6.09 & 12.92 & 5.76 & 0.4232 & 2.439 & 5.331 & 12.467 & 2.339 & 3.384 & $+0.2212$ & $+0.2214$\\
 & $\ga$ & 6.09 & 12.86 & 5.50 & 0.4237 & 2.439 & 5.330 & 12.463 & 2.338 & 3.384 & $+0.2212$ & $+0.2215$\\
\hline
$Y_{\rm c}$ & P & 10.71 & 9.98 & 6.78 & 0.2932 & 2.316 & 5.261 & 13.020 & 2.475 & 3.311 & $+0.2002$ & $+0.2006$\\
 & G & 10.58 & 10.42 & 7.30 & 0.2937 & 2.314 & 5.255 & 12.996 & 2.473 & 3.306 & $+0.2001$ & $+0.2006$\\
 & $\pa$ & 7.44 & 12.89 & 4.99 & 0.3122 & 2.512 & 5.545 & 13.060 & 2.355 & 3.222 & $+0.2252$ & $+0.2280$\\
 & $\ga$ & 7.44 & 13.00 & 4.98 & 0.3120 & 2.501 & 5.524 & 13.025 & 2.358 & 3.219 & $+0.2240$ & $+0.2268$\\
\hline
$Y_{Y,s}$ & P & 12.89 & 36.91 & 1.69 & 0.2843 & 0.445 & 1.971 & 8.262 & 4.193 & 3.692 & $-0.0095$ & $-0.0095$\\
 & G & 13.14 & 36.37 & 1.30 & 0.2872 & 0.445 & 2.008 & 8.401 & 4.185 & 3.680 & $-0.0114$ & $-0.0093$\\
 & $\pa$ & 6.82 & 12.68 & 12.71 & 0.4618 & 0.354 & 2.445 & 9.648 & 3.946 & 3.287 & $-0.0514$ & $+0.0033$\\
 & $\ga$ & 6.88 & 12.79 & 12.67 & 0.4626 & 0.354 & 2.445 & 9.646 & 3.946 & 3.288 & $-0.0514$ & $+0.0033$\\
\hline
$Y_{Y_{\rm c},s}$ & P & 10.74 & 9.45 & 7.28 & 0.3081 & 0.398 & 2.603 & 10.440 & 4.010 & 3.637 & $-0.0506$ & $-0.0007$\\
 & G & 10.62 & 9.90 & 7.75 & 0.3088 & 0.397 & 2.597 & 10.414 & 4.010 & 3.634 & $-0.0506$ & $-0.0006$\\
 & $\pa$ & 7.16 & 12.82 & 5.08 & 0.3337 & 0.358 & 2.548 & 10.107 & 3.967 & 3.641 & $-0.0557$ & $+0.0021$\\
 & $\ga$ & 7.16 & 12.89 & 5.08 & 0.3336 & 0.358 & 2.541 & 10.083 & 3.968 & 3.637 & $-0.0554$ & $+0.0020$\\
\end{tabular}
\end{ruledtabular}
\end{table*}
Table~\ref{tab:ypar} reports the parameters of the independent finite-width fits.
\begin{table*}[!t]
\caption{Refitted parameters for Table~\ref{tab:yfits}, in the units of Table~\ref{tab:widthparams}, with $w$ in fm. The last two blocks have $s=0.20$ fm. The right block of Table~\ref{tab:widthparams} supplies the unshifted pair rows. For $\pa,\ga$ in order, $B_0$ in MeV is $(18.145,17.828)$ for the pair and $(-45.842,-46.335)$ for the tree. Calculations use unrounded coefficients.}
\label{tab:ypar}
\begin{ruledtabular}
\footnotesize
\setlength{\tabcolsep}{1.2pt}
\begin{tabular}{llrrrrrrrrrrrrr}
Length & Fit & $w$ & $m_n$ & $m_s$ & $m_c$ & $m_b$ & $\kappa$ & $\sigma$ & $C_0$ & $\alpha$ & $\beta$ & $\gamma$ & $\delta$ & $10^3\lambda_A$\\\hline
$Y$ & P & 0.23398 & 0.33139 & 0.57751 & 1.84542 & 5.20987 & 2.00000 & 0.01908 & -0.17872 & 0.15465 & 0.14022 & 0.29921 & 0.11854 & 0\\
 & G & 0.23569 & 0.32973 & 0.57539 & 1.84288 & 5.20756 & 2.00000 & 0.02030 & -0.17661 & 0.31307 & 0.25482 & 0.35253 & 0.14918 & 0\\
 & $\pa$ & 0.13833 & 0.38188 & 0.60213 & 1.86036 & 5.23140 & 0.92947 & 0.12619 & 0.57094 & 0.49788 & 0.33606 & 0.20912 & 0.06101 & $-3.5471$\\
 & $\ga$ & 0.14037 & 0.38044 & 0.60067 & 1.85862 & 5.22939 & 0.93872 & 0.12539 & 0.56249 & 0.74865 & 0.45350 & 0.28216 & 0.07411 & $-3.5152$\\
\hline
$Y_\Delta+B_0/\sigma$ & $\pa$ & 0.03962 & 0.36309 & 0.61133 & 1.87149 & 5.25252 & 0.52364 & 0.18520 & 0.92076 & 0.27440 & 1.02270 & 0.19658 & 0.09571 & $-2.0739$\\
 & $\ga$ & 0.03965 & 0.36333 & 0.61101 & 1.87084 & 5.25186 & 0.52268 & 0.18554 & 0.92121 & 0.45978 & 1.33916 & 0.26552 & 0.12263 & $-2.0615$\\
\hline
$Y+B_0/\sigma$ & $\pa$ & 0.03789 & 0.37596 & 0.61500 & 1.87284 & 5.25444 & 0.51915 & 0.18695 & 0.92975 & 0.30822 & 1.40590 & 0.18922 & 0.11983 & $-3.0048$\\
 & $\ga$ & 0.03768 & 0.37639 & 0.61482 & 1.87227 & 5.25387 & 0.51785 & 0.18734 & 0.93059 & 0.51228 & 1.81592 & 0.25787 & 0.15070 & $-2.9990$\\
\hline
$Y_{\rm c}$ & P & 0.08559 & 0.32144 & 0.60574 & 1.87489 & 5.25205 & 0.75441 & 0.13590 & 0.67629 & 0.07595 & 1.05232 & 0.22113 & 0.07755 & 0\\
 & G & 0.08434 & 0.32423 & 0.60680 & 1.87561 & 5.25296 & 0.74741 & 0.13725 & 0.68418 & 0.17590 & 1.53232 & 0.28528 & 0.11583 & 0\\
 & $\pa$ & 0.04885 & 0.34327 & 0.61030 & 1.87088 & 5.25188 & 0.56255 & 0.17857 & 0.87650 & 0.06515 & 1.95689 & 0.17958 & 0.15920 & $-1.3228$\\
 & $\ga$ & 0.04889 & 0.34587 & 0.61066 & 1.87098 & 5.25206 & 0.56288 & 0.17856 & 0.87646 & 0.19150 & 2.51448 & 0.24447 & 0.20182 & $-1.3330$\\
\hline
$Y_{Y,s}$ & P & 0.23276 & 0.33072 & 0.57804 & 1.84561 & 5.21041 & 1.98343 & 0.02068 & -0.16838 & 0.15884 & 0.14733 & 0.29219 & 0.11646 & 0\\
 & G & 0.22824 & 0.32974 & 0.57716 & 1.84477 & 5.21000 & 1.91486 & 0.02535 & -0.13034 & 0.31742 & 0.27169 & 0.34697 & 0.14382 & 0\\
 & $\pa$ & 0.04538 & 0.38913 & 0.61674 & 1.87352 & 5.25388 & 0.53051 & 0.18438 & 0.92296 & 0.46729 & 0.80546 & 0.20191 & 0.08032 & $-3.6726$\\
 & $\ga$ & 0.04549 & 0.38904 & 0.61620 & 1.87260 & 5.25283 & 0.52918 & 0.18479 & 0.92342 & 0.71948 & 1.05259 & 0.27426 & 0.10036 & $-3.6740$\\
\hline
$Y_{Y_{\rm c},s}$ & P & 0.08749 & 0.32290 & 0.60546 & 1.87496 & 5.25187 & 0.76352 & 0.13419 & 0.66813 & 0.08727 & 0.96457 & 0.22461 & 0.07286 & 0\\
 & G & 0.08598 & 0.32552 & 0.60650 & 1.87566 & 5.25278 & 0.75502 & 0.13574 & 0.67726 & 0.19260 & 1.41301 & 0.28896 & 0.10927 & 0\\
 & $\pa$ & 0.04683 & 0.34568 & 0.61060 & 1.87111 & 5.25217 & 0.55457 & 0.18010 & 0.88554 & 0.08657 & 1.85967 & 0.18140 & 0.15186 & $-1.4009$\\
 & $\ga$ & 0.04688 & 0.34810 & 0.61092 & 1.87115 & 5.25229 & 0.55477 & 0.18013 & 0.88561 & 0.22111 & 2.38193 & 0.24694 & 0.19187 & $-1.4110$\\
\end{tabular}
\end{ruledtabular}
\end{table*}
\subsection{Fit stability and omitted families}\label{sec:treechecks}
For each primary $Y$ fit we tried the five starting points of Appendix~\ref{app:widthfit}. On the first grid the rms residual varied by less than $10^{-4}$ MeV. For both geometries we also repeated the initial optimization with five starting points taken from previous fits. We used the $B_0$ fit, the fit with separate tensions described below, $Y_{\rm c}$, the switched string and the primary fit for each geometry. We removed any extra terms from these starting models and let all parameters of the target model vary. The spread was again below $10^{-4}$ MeV in each group of five. This checks local stability but cannot establish a global minimum.

The four spectrum bases have 5, 6, 7, 8 logarithmically spaced principal widths and 2, 3, 4, 4 additional short widths. All three inverse squared widths can be principal or zero, with at most one zero. An extra short width is combined with one principal width and one zero, in every order. The principal lower endpoints are $(0.085,0.080,0.080,0.075)$ fm and the upper endpoints $(2.8,3,3,3)$ fm. The extra geometric sequence extends the principal widths down to $(0.008,0.004,0.002,0.002)$ fm, respectively. The four primary $Y$ fits change by less than 0.022 MeV on any of the 46 levels between the last two bases at common parameters. An independent Jacobi calculation differs from the final basis by less than 0.002 MeV on five calibration baryons per fit and both excluded baryons. On the spectrum basis itself we also reassembled the interactions with a separate integration over Gaussian covariances and diagonalized again. For the 16 nonrelativistic models with and without $B_0$ and the 12 regulated fits of Appendix~\ref{app:srgeom}, all 1288 masses agree to within $2\times10^{-8}$ MeV. This comparison shares the basis and spin algebra. It uses direct Bessel functions in place of the interpolated square-root kinetic integrals. Increasing the Jacobi basis from 15 to 18 widths changes $\tf$ by less than $1.5\times10^{-4}~\gev^2$ across $ccn,ccs,bbn$ in these four fits.

We divide the training set into 20 groups by valence flavors, keeping spin partners and radial excitations with the same content together. We leave out one group at a time and repeat both fits in the first basis. Each fit starts from its solution for the full data set in that basis. This gives 80 paired comparisons without $B_0$, plus 40 for $\pa,\ga$ with $B_0$ reestimated on the remaining baryons. The smallest differences without $B_0$ are $0.00644$ in $A_Y(0.20)-A_\Delta(0.20)$ and 0.244 in $R_A^\Delta-R_A^Y$. With $B_0$ the minima are 0.03762 and 1.490. Refitting all levels on the final basis changes $A(0.20)$ and $R_A$ from their respective first-basis values by at most 0.00113 and 0.036. For each prescription we select the omitted groups that give the smallest gap in either test. Reoptimizing these eight pairs of fits on the final basis leaves the smallest gaps at 0.00649 and 0.247, respectively. These checks share many of the same levels, so we cannot count them as independent trials.

We predict each mass from a fit that excludes its whole flavor family and take the rms of the 44 residuals. The range for the four unshifted trees is 28.95--30.81 MeV, versus 12.17--21.87 MeV for their pair counterparts. With $B_0$ and $\pa,\ga$ the ranges are 15.58--15.75 and 14.32--14.89 MeV. The similar calibration errors in Sec.~\ref{sec:offset} do not guarantee equally accurate predictions for the omitted masses.

\subsection{Changes of calibration}
For the fixed-width check at $w=0,0.10$ fm we use the original parameter bounds of Appendix~\ref{app:widthfit}. The eight $Y$ fits give $R_A=2.335$--2.604 and 9.95--23.98 MeV rms. We also fit the baryon tension $\sigma_B$ and meson tension $\sigma_M$ independently in both geometries, with no baryon offset. The fitted $\sigma_B/\sigma_M$ ranges are 0.977--1.025 for the half perimeter and 0.896--0.941 for the junction. In $\pa$ the two residuals are 5.99 and 6.11 MeV and the two $R_A$ are 3.912 and 2.337. The point-source limit now differs from the meson, so we compare directions only within each model.

Finally we include the three previously excluded orbital centroids in the fit, each with unit weight. This gives a separate 47-level test. We retain the same 44-state calibration for all main results. Without $B_0$, the change in P increases the string tension from 0.0191 to $0.0337~\gev^2$ and moves $\kappa$ away from its upper bound, to 1.685. The gap in $R_A$ widens to 3.975 versus 3.413. The corresponding factors in G are 3.973 and 3.351. The density difference can persist when the fit includes orbital levels.

In $\pa$ with $B_0$ the pair and string residuals on the 47 levels are 6.37 and 6.43 MeV. The three orbital rms errors are now both about 8.24 MeV. The two predictions for $A(0.20)$ are 0.01311 and 0.05241. In $\ga$ they are 0.01309 and 0.05241. We have not used these refits in quoting any held-out orbital error.

\subsection{Forcing agreement of the asymmetries}\label{app:constrained}
We next ask how well the models can fit the masses if they must give the same asymmetry at one distance. We fit their parameters independently within the original variable-width bounds and impose $A_\Delta(0.20)=A_Y(0.20)$. We minimize the sum of the two 44-state squared errors on the initial basis, adding the squared difference of asymmetries times a penalty coefficient that increases from $10^6$ to $2.5\times10^{11}~\mathrm{MeV}^2$. We then impose the equality directly with sequential quadratic programming, refine it in the $(30,16)$ pinned basis and reevaluate both mass spectra on the final Gaussian basis with all parameters fixed. We exclude these constrained fits from comparisons based on masses alone.

In $\pa$ with independent $B_0$ the asymmetries agree at 0.019296, with 14.98 and 16.11 MeV rms. The corresponding $F_\perp$ are 0.4102 and 0.5475. In P without $B_0$ we find 0.019790 with 18.66 and 18.00 MeV rms. In both examples the string fit reaches $\kappa=2$, $\sigma=0.010~\gev^2$ and $\delta=0$. These examples show that the forces can also agree on one amplitude. The increase in the mass residuals along these local branches does not tell us the smallest increase needed for agreement.

\subsection{Independent pinned calculation}
We checked the prolate calculation in spherical coordinates, using even partial waves through $\ell=26$ with continuous degree-eight radial finite elements in a box of $30~\gev^{-1}$. A second resolution uses $\ell=34$, degree nine and $35~\gev^{-1}$. The integration splits across the three sectors of the minimum length. The point-Coulomb control includes the two-center cusp through a multiplicative exponential in the sum of focal distances. Among 26 inputs (four trees, eight fits with $B_0$, twelve centered or switched fits and two fixed-coupling controls), the largest discrepancies between coordinates at $0.50~\gev^2$ are below $5\times10^{-9}$ fm in $\df$ and $10^{-10}$ in $A$ at the sampled separations. These are agreements between calculations.

For an additional check, let $E$ and $\delta$ be the expectation of the pinned Hamiltonian and the norm of its residual in a normalized trial state. Use the potential convention $\sigma(Y-d/2)$ without constant terms. In the even sector the two heavy--light Coulomb terms give equal expectations, as do the two linear pair terms. The bound $Y\geq Y_\Delta$ and $\sigma r\geq 2\sqrt{\sigma b}-b/r$ give the following lower bound on the first excited even level by comparison with the second Coulomb eigenvalue,
\begin{equation}
 B=\max_{b>0}\left(2\sqrt{\sigma b}
                 -\frac{m(\kappa+b)^2}{8}\right).
\end{equation}
Subtract $\sigma c_H d$ from $B$ when the centered subtraction is present. For $E<B$, the part of the variational state orthogonal to the ground state has norm at most $\delta/(B-E)$. The energy error is at most $\delta^2/(B-E)$. We integrate the differential residual separately, restricting to the scalar channel at $d=0$. The largest evaluated energy bound is below $1.7\times10^{-6}~\gev$ over the 26 checks. Numerical integration and rounding affect this bound. These checks cannot tell us how accurately the potential model describes the physical system.

\subsection{Separations on a periodic grid}\label{app:cube}
In the potential model we can change the lattice spacing while keeping the physical distances fixed. Choose the third Fourier mode on an extent $L_{\rm box}=6\pi/\sqrt{t}=5.2602$ fm, with $t=0.50~\gev^2$. Place the midpoint and the sources on sites of a periodic cube with $N=104,208$ sites per side. The three separations are $h,2h,4h$ with $h=L_{\rm box}/52=0.101158$ fm. Evaluate the potential at the image of the light coordinate nearest the midpoint. The reflection-even subspace can be represented on one octant by a cosine transform. For spacing $a$ and momentum component $p_i$ use $k_i=2\sin(ap_i/2)/a$. We compare $\sum_i k_i^2/(2m)$ with the stencil that replaces $k_i^2$ by $k_i^2(1+a^2 k_i^2/12)$.

For $\pa$ with $B_0$, compare the two pinned solutions with their continuum values at the same three separations. The largest absolute changes in the individual normalized Fourier components are 0.00109 and 0.00027 for $N=104$ and 208. The corresponding changes in $A$ are below 0.000147 and 0.000036. At $N=104$ the higher-order stencil reduces the latter bound to 0.000007. For the $\pa$ pair and switched examples without $B_0$ the change in $V$ of Eq.~(\ref{eq:uv}) is below $0.00010~\fm^{-1}$ on both lattices. The spherical and prolate continuum solutions at these separations agree to $10^{-8}$ in $V$ in $\fm^{-1}$. This comparison tests a discretized constituent Hamiltonian. The cutoff effects of a gauge theory, static paths and renormalized currents require separate control.

\subsection{Refitting the onset of the angular force}\label{app:onset}
In the shape integral of Eq.~(\ref{eq:shapemat}), let $x_i$ be the three dimensionless side lengths and $K_\pi$ the quadratic exponent at unit scale for a given permutation. For Eq.~(\ref{eq:onset}) multiply the excess by $z$ times
\begin{align}
 \mathcal I_\nu(\chi)&=\frac{2}{\Gamma(7/2)}
 \int_0^\infty du\,u^6 e^{-u^2-(\ln2)(\chi/u)^{2\nu}},\nonumber\\
 \chi&=r_{1/2}\sqrt{K_\pi\textstyle\sum_i x_i^{-2}} .
 \label{eq:radialswitch}
\end{align}
Here $r_{1/2}$ is in inverse energy units. This substitution follows by setting $u=\sqrt{K_\pi}R$ in the radial integral. Spline interpolation at a spacing $1/512$ differs from adaptive quadrature by less than $2\times10^{-12}$ on the test points. At $\nu=1$ the analytic radial factor reproduces the direct integral. The independent refit at $s=0.20~\fm$ recovers the three earlier asymmetries to $4\times10^{-11}$ in absolute units.

For each of the 15 points in Fig.~\ref{fig:onset}(a) we start the fit from both unswitched endpoints. The two rms residuals agree within $10^{-7}$ MeV in the first spectrum basis. We refine the better solution in the remaining bases. Increasing the prolate basis from $(n_r,\ell_{\max})=(30,16)$ to $(36,22)$ and the subinterval quadrature order from 23 to 34 changes the three asymmetries by less than $10^{-9}$. For Table~\ref{tab:third} we solve for the two parameters that cancel the residuals at the two longer distances. At each step we repeat the same spectrum fit. Force II has $r_{1/2}=0.125876866$ fm and $z=0.811405139$. Both residuals in $A$ are below $10^{-8}$ using the unrounded parameters. At $0.20$ and $0.40$ fm the free-spinor substitution increases them to about $2.3\times10^{-5}$ and $4.9\times10^{-5}$.

We impose the same constraints for six intermediate values of the exponent, $\nu=0.625,0.75,1,1.25,1.5,1.75$. The largest absolute deviation from a target is $2.2\times10^{-10}$ or less. At $\nu=1$, $r_{1/2}=0.105514$ fm and $z=0.865237$. Take central differences with steps $(0.0005~\fm,0.0025,0.005)$ in $(r_{1/2},z,\nu)$, refitting the 44 masses at every displaced point. In the dimensionless coordinates $(r_{1/2}/0.10~\fm,z,\nu)$, the derivatives of $A$ at 0.10, 0.20 and 0.40 fm give the rows of
\begin{equation}
 J\simeq\begin{pmatrix}
 -0.012518&0.009098&-0.001131\\
 -0.012586&0.030774& 0.006755\\
 -0.010236&0.064844& 0.010286
 \end{pmatrix}.
\end{equation}
Its singular values are 0.07512, 0.01249 and 0.002810. Doubling all steps changes the matrix by $4.2\times10^{-7}$ in spectral norm. We choose a row vector $w$ with $w_1=1$ and zero dot product with each of the first two columns. Using the unrounded matrix gives Eq.~(\ref{eq:shapecontrast}) and the last entry of $wJ$ changes by less than $2\times10^{-7}$ on doubling the steps. For an estimated covariance $V$ of the three asymmetries the variance is $wVw^\top$. For equal independent errors the standard deviation grows by a factor of 1.83. These derivatives assume that the fitted spectrum parameters vary smoothly along the same local minimum.

When we omit a flavor family, we refit the masses in the first spectrum basis and keep the shape parameters fixed. The $\alpha$ lower bound is reached by both shapes after omitting the $nn$ or $ns$ family. Combining the predictions for all 44 omitted masses gives rms errors of 15.52 and 15.46 MeV against the inputs and an rms difference of 0.39 MeV between the predictions. We keep the boundary solutions. With the point density, the smallest advantage of the short separation measured by $|\delta D_1(0.10)|/\max\{|\delta D_1(0.20)|,|\delta D_1(0.40)|\}$ is 29 in these trials, where $\delta$ denotes I minus II.

To choose the third distance we compute the target precision for independent errors in Eq.~(\ref{eq:precision}) at steps of $0.005$ fm and the seven momenta in Fig.~\ref{fig:onset}(d). For $0.02\leq d\leq0.60$ fm the largest allowed $v$ is $0.000523$ at $d=0.095$ fm and $t=0.75~\gev^2$. At $0.10$ fm and $0.50~\gev^2$ it is $0.000481$. We assume the same absolute error for every transform. Correlations and finite propagation times can change which distance works best.

\paragraph{Finite-volume check of the third separation.}
For I and II take a periodic cube of length $6\pi\hbar c/\sqrt{0.50~\gev^2}$, about 5.26 fm, and axial momentum index three. At 104 sites the three separations are $2a,4a,8a$. At 208 sites they are $4a,8a,16a$. In the nonrelativistic model use the shortest image from the midpoint and a second-order finite difference. The difference $A_{\rm I}-A_{\rm II}$ at the shortest separation ($0.1012$ fm) is 0.007851 and 0.007857 on the two grids, respectively. At the two longer separations the differences stay below 0.00008 in magnitude. The corresponding first-harmonic gap at the shortest separation is 0.00408 and 0.00407. Forming $K$ with the physical pin zero retains 0.829 and 0.830 of these two gaps. At this higher Fourier index the zeros repeat outside the central region.

We also propagate a periodic Gaussian amplitude of one-coordinate width $0.204$ fm to $T/2$ using Eq.~(\ref{eq:finiteT}). At 104 sites the short-distance asymmetry gap falls to 0.00235 at $T=0.50$ fm, rising to 0.00438 at $0.90$ fm and 0.00636 at $1.50$ fm. The corresponding fractions retained by $K$ are 0.65, 0.75 and 0.80. Changing to fourth-order differences moves each gap in $A$ by less than $10^{-5}$. This calculation checks the grid used for the Hamiltonian and shows how much of the signal is lost at finite time. The potential uses point sources, so the test does not cover errors from discretizing the static action on gauge fields.

\paragraph{Ground-state weight and directional bias.}
To isolate the source of the effect, let $h_0$ contain the angular average of the potential at fixed $d$. Start both legs in its exact isolated ground state $|0\rangle$. Write $h_\lambda=h_0+\lambda V_{\rm ang}$ with the angular average removed from $V_{\rm ang}$. For excited states of $h_0$ put $\omega_n=E_n-E_0$, $b_n=\langle n|V_{\rm ang}|0\rangle/\omega_n$. The loss of squared overlap with the interacting ground state after propagating to $T/2$ is
\begin{equation}
 1-P_0(T)=\lambda^2\sum_{n>0}|b_n|^2e^{-\omega_n T}
    +O(\lambda^3).
\end{equation}
For a real scalar Hamiltonian and $O=D_1,K$ the spherical expectation vanishes. Expanding the two evolution operators separately gives the normalized insertion
\begin{align}
 C(T,\tau)={}&-\lambda\sum_{n>0}
     \operatorname{Re}(O_{0n}b_n)\nonumber\\
 &\ \times[2-e^{-\omega_n\tau}-e^{-\omega_n(T-\tau)}]
     +O(\lambda^2).
 \label{eq:transitions}
\end{align}
The signal and its finite-time bias usually both start at first order. The bias can therefore be a substantial fraction of the signal even when the overlap is close to unity. The source here is an idealized version of the Gaussian used below.

\paragraph{Summed insertions for the matched forces.}
For a single normalized amplitude $\Phi_R\propto e^{-y^2/(2R^2)}$ and a pinned Hamiltonian $h$ put $u(s)=e^{-(h-E_0)s}\Phi_R$ in natural units. For either Fourier difference $O$ use $\tau_j=(j+1/2)a_t$, $T=Na_t$ and
\begin{equation}
 C_N(j)=\frac{\langle u(T-\tau_j)|O|u(\tau_j)\rangle}
                  {\langle u(T-\tau_j)|u(\tau_j)\rangle}.
\end{equation}
The charge denominator equals the two-point function on each link. We use Eq.~(\ref{eq:summation}) with $l=N-1,h=N+1$ for the slope, where $a_t$ is a sampling interval. Propagation uses the eigenvalues of the spatial problem throughout. At $d=0.100$ fm we expand in even Legendre polynomials through $\ell=16$ with radial finite elements of degree 10 out to 5.3 fm. Use 48 angular nodes per sector split at the junction boundary and a separate 96-point quadrature for the current. The ground-state differences I minus II are $0.004096$ and $0.003401$ for $D_1$ and $K$. With $\ell\leq12$, degree 8, a 4.4 fm wall and 36 nodes per sector, the recovered fractions at the three times in Fig.~\ref{fig:time} change by less than $4\times10^{-8}$.

At $T=0.90$ fm and $R=0.204$ fm the midpoint and slope recover 57.1 and 76.8 percent of the difference in $K$. Broadening the common source to $R=0.408$ fm raises these to 79.7 and 93.6 percent. For a separable transition term $C_N(j)=C_\infty+f(j+1/2)+g(N-j-1/2)$ the slope equals the central-link average at $2N-2$ time steps. Subtracting the sums leaves only the two outermost arguments of each function. In the actual narrow-source calculation this longer central measurement recovers 86.8 percent. Transitions on both legs and excited states in the denominator limit the accuracy of this relation.

Reducing $a_t$ from 0.05 to 0.0125 fm at fixed omitted endpoint width 0.05 fm changes the fractions from the $T\pm a_t$ slope by less than 0.060 percentage points. Keeping a single omitted link instead changes them by up to 1.88 points. At the physical separation $2L_{\rm box}/104$ above we compare to a Cartesian periodic calculation with the same $d$. Across the three times and $R=(1,\sqrt2,2)\times0.204$ fm the maximum differences in the fractions are below 0.071 and 0.0018 percentage points for second- and fourth-order spatial differences.

\paragraph{A source fixed without the angular data.}
For each of I and II evaluate the Gaussian trial energy at $d=0$, dropping additive constants. In natural units it is
\begin{equation}
 E(R)=\frac{3}{4m R^2}+\frac{2}{\sqrt\pi}
 \left[\sigma R-\frac{\kappa}{\sqrt{R^2+w^2}}\right].
\end{equation}
Minimizing the average of the two energies fixes $R_*=0.45872$ fm. Since $R^3 E'(R)$ increases strictly, there is only one positive solution. At $T=0.90$ fm both propagated states have $P_0>0.99995$. The two central links recover 87.1 and 85.7 percent of the differences in $D_1$ and $K$. The slopes recover 97.3 and 96.9 percent. Increasing the width to $1.3R_*$ overshoots the slope targets by 3.3 and 4.3 percent. Increasing the source radius further can therefore worsen the estimate. As a separate check, starting with the exact spherical ground state in each model and halving $\lambda$ from $1/8$ to $1/16$ gives effective powers between 2.000 and 2.004 in $1-P_0$ and between 1.000 and 1.002 in the central-link bias over the three times.

\paragraph{Changing the functional form.}
For an algebraic turn-on take
\begin{equation}
 W_\nu(\ell_H)=[1+(r_{1/2}/\ell_H)^{2\nu}]^{-1}.
 \label{eq:rational}
\end{equation}
At $\nu=1,2$ the correction to the half perimeter is $O(d^{2\nu+1})$, so the leading short-distance response remains quadratic. For the mass fit replace the switch in Eq.~(\ref{eq:radialswitch}) by $[1+(\chi/u)^{2\nu}]^{-1}$. With $v=\chi/(1+\chi)$ tabulate $(1+\chi)^{2\nu}$ times the resulting integral on 8192 equal intervals in $v$. Its endpoint at $v=1$ is $\Gamma(7/2+\nu)/\Gamma(7/2)$. Keeping this tail gives relative differences below $10^{-13}$ on the adaptive-quadrature test through $\chi=10^{15}$.

Imposing the two longer-distance constraints separately with $\nu=1$ and 2 gives $(r_{1/2}/\fm,z)=(0.096418,0.876164)$ and $(0.118593,0.813743)$. The rms residuals are 6.054 and 6.045 MeV. The predictions for $100A(0.10)$ are 1.2551 and 0.8564. The first is very close to the exponential fit at $\nu=0.75$. We therefore asked whether the exponential form could reproduce all three asymmetries of the first algebraic fit. We refit the exponential form with all three parameters free. The result is $\nu=0.742471$, $r_{1/2}=0.099809$ fm and $z=0.908924$, at 6.056 MeV rms. With unrounded inputs all three target residuals are smaller than $2\times10^{-10}$. The 44 predictions differ by just 0.020 MeV rms between the two fits.

After matching these values we scan $d=0.025$--$0.650$ fm in steps of 0.005 fm at $t=0.50~\gev^2$. The largest sampled discrepancy in $D_1$ is $0.000316$ at 0.045 fm. Within the interval from 0.10 to 0.40 fm it stays below $0.000057$. At 0.65 fm the discrepancy reaches $0.000300$, and the absolute difference in monopole loss there is $0.000456$. For this pair the two ends of the scan give similar differences. The advantage of a shorter separation in Fig.~\ref{fig:onset}(d) depends on which measurements we have already used.
At the two candidate separations 0.045 and 0.650 fm the free-spinor insertion gives absolute differences 0.000277 and 0.000266 in $D_1$. Across the full scan the final basis enlargement changes the point-density discrepancies by less than $4\times10^{-12}$.

\subsection{A scalar ambiguity at fixed mass}\label{sec:witness}

To hold a doubly charmed mass fixed we allow one spin-independent interaction specific to $QQq$, with $Q=c,b$. It leaves all 44 calibration masses unchanged. We use
\begin{align}
 \delta V &=\eta\,x e^{1-x}\big[g_1(y)-c\,g_2(y)\big],\nonumber\\
 x&=(d/d_*)^2,\qquad g_i(y)=e^{-y^2/R_i^2},
 \label{eq:deform}
\end{align}
with $d_*=R_1=0.35~\fm$ and $R_2=0.80~\fm$. The perturbation is bounded, even under exchange, independent of the probe, and vanishes quadratically at coincidence. The choice of range targets the vicinity of the reference crossing. The two signs of $\eta$ illustrate an ambiguity.

Setting $c=\ave{g_1}_{d_*}/\ave{g_2}_{d_*}$ cancels the first-order static energy shift while leaving off-diagonal density corrections. In point-Coulomb P, $c=0.3267515$ and $|\eta|=50$ MeV gives a maximum perturbation of 33.7 MeV. This is on the scale of the 25--40 MeV differences $V_{3Q}-3V_{Q\bar Q}/2$ for equilateral sides of 0.395 and 0.526 fm in Ref.~\cite{YKoma}. Those energies do not fix a $QQq$ perturbation. The two signs shift the static energy by less than 49 keV at $d_*$ yet give $\RR_{d_*}=0.9640,0.9459$, on opposite sides of the threshold.

Next drop the static constraint and solve for $c$ separately at each sign to hold the calculated $\X$ mass fixed. Table~\ref{tab:equal} shows a 0.073 fm split in P and a 0.069 fm split in the finite-width refit. The latter already agrees with the held-out $\X$ input to 1.01 MeV. The two interactions do change other energies, as the $\Om$ column illustrates. With this freedom in the force, the specified masses leave the resolution distance undetermined. This example cannot tell us the typical size of a new force or establish that the spectra agree.

For Eq.~(\ref{eq:deform}) the static calculation expands from $(N_r,\ell_{\max})=(20,10)$ to $(28,14)$. The six crossings with common $c$ and $\eta=0,\pm 50$ MeV change by less than $2\times10^{-8}$ fm. In the moving calculation define $a=\alpha_i+\alpha_j$, $b=\beta_i+\beta_j$, $k=\gamma_i+\gamma_j$ for two primitives and $p=d_*^{-2}$, $q=R_i^{-2}$ for one of the ranges in the force. The product expectation of $\exp(-p\rho^2-q y^2)$ is
\begin{equation}
 Z(p,q)=\left[\frac{ab-k^2}{(a+p)(b+q)-k^2}\right]^{3/2}.
\end{equation}
Apply $-\exp(1)p\,\partial_p$ for the radial prefactor. For fixed nonzero $\eta$ the derivative of the mass with respect to $c$ has sign $-\operatorname{sgn}(\eta)$ by positivity of $x e^{1-x}g_2$. The mass roots in Table~\ref{tab:equal} are unique within this ansatz. Holding their unrounded $c$ fixed and reducing the 15 widths to 12 changes the mass differences from zero by less than $0.00004$ MeV.

\begin{table}[tb]
\caption{Separate constraint on the calculated spin-$1/2$ $\X$ mass. For each sign of $\eta$ we adjust $c$ to reproduce the undeformed result, 3613.642 MeV in P and 3621.768 MeV in P with $w=0.10$ fm (P10). The last column is the change in the $\Om$ mass (MeV) with that same $c$.}
\label{tab:equal}
\begin{ruledtabular}
\begin{tabular}{lrrrrr}
 & $\eta$ (MeV) & $c$ & $\RR_{d_*}$ & $\df$ (fm) & $\Delta M_{\Om}$\\\hline
P &$-50$&0.340353&0.9637&0.4056&$-2.19$\\
P &$+50$&0.338086&0.9461&0.3326&$+2.14$\\
P10 &$-50$&0.337446&0.9533&0.3613&$-2.20$\\
P10 &$+50$&0.335118&0.9343&0.2925&$+2.15$\\
\end{tabular}
\end{ruledtabular}
\end{table}

\subsection{Directional convergence}
For a probe making an angle $\arccos\nu$ with the axis, the Legendre coefficients of the transform are
\begin{equation}
 f_\ell=(2\ell+1)(-1)^{\ell/2}
 \ave{j_\ell(Qy)P_\ell(y_z/y)}
\end{equation}

For even $\ell$ this gives $2(F_\perp-F_\parallel)/3=-f_2-5 f_4/12+\cdots$. All reported asymmetries use the full transforms.

\subsection{Refitting a finite Coulomb width}\label{sec:smear}
Table~\ref{tab:width} gives the changes of the scalar contour with and without refitting.
\begin{table}[!htbp]
\caption{Refitting all couplings at fixed Coulomb width $w$ (fm). Fit is the rms mass error in MeV. The next two columns are signed residuals of the excluded $1P$ centroids (MeV). The last columns give $\df$ (fm) at $t=0.5~\gev^2$ for the pair potential and $\tf$ ($\gev^2$) for the matched $ccn$ ratio with all fitted forces. Primes indicate relaxed parameter bounds described in the text.}
\label{tab:width}
\begin{ruledtabular}
\begin{tabular}{lrrrrrr}
& $w$ & Fit & $c\bar c$ & $b\bar b$ & $\df$ & $\tf$\\\hline
P & 0.000 & 11.92 & $-11.4$ & $+39.5$ & 0.371 & 0.410\\
P & 0.025 & 11.52 & $-9.4$ & $+37.3$ & 0.365 & 0.399\\
P & 0.050 & 11.04 & $-6.4$ & $+31.3$ & 0.353 & 0.377\\
P & 0.100 & 10.79 & $-2.8$ & $+9.6$ & 0.327 & 0.327\\
P & 0.200 & 22.82 & $-35.5$ & $-61.8$ & 0.384 & 0.391\\
P$^\prime$ & 0.200 & 12.19 & $-11.3$ & $-45.8$ & 0.304 & 0.262\\
P$^{\prime\prime}$ & 0.200 & 11.70 & $-6.9$ & $-44.5$ & 0.291 & 0.237\\
$P_{A}$ & 0.000 & 7.39 & $-15.3$ & $+20.0$ & 0.385 & 0.552\\
$P_{A}$ & 0.100 & 7.78 & $-7.6$ & $-5.0$ & 0.346 & 0.442\\
\hline
G & 0.100 & 10.69 & $-2.8$ & $+9.4$ & 0.328 & 0.329\\
G$^{\prime\prime}$ & 0.200 & 11.80 & $-8.8$ & $-45.4$ & 0.293 & 0.239\\
$G_{A}$ & 0.100 & 7.80 & $-7.7$ & $-4.8$ & 0.346 & 0.442\\
\end{tabular}
\end{ruledtabular}
\end{table}

Refitting the couplings after smearing the Coulomb interaction can reverse the shift in the contour. Replace $1/r$ by $\operatorname{erf}(r/w)/r$ in the central Coulomb term of every pair, including quarkonia, with a common width. In a normalized Gaussian density proportional to $\exp(-r^2/D_r)$ this replaces $2/\sqrt{\pi D_r}$ by $2/\sqrt{\pi(D_r+w^2)}$. Keep the spin kernels of Eq.~(\ref{eq:hyperfine}) and refit their parameters together with the masses and central couplings. In P at $w=0.10$ fm, keeping the couplings fixed raises $\df$ from 0.371 to 0.391 fm. The refit raises $\kappa$ from 0.525 to 0.824, lowers $\sigma$ from 0.172 to $0.126~\gev^2$, and brings $\df$ down to 0.327 fm. Adding and refitting $V_A$ at this width raises $\tf$ from 0.327 to $0.442~\gev^2$, a smaller change than in the point-Coulomb pair of fits.

At $w=0.20$ fm the bound $\kappa\leq0.86$ becomes active. In the singly primed test we increase the upper bounds on $\kappa,\beta$ to 1.5 and 3.5 and reduce the lower limit on $\alpha$ to $0.005~\gev$. Now $\sigma$ reaches its lower bound. In the doubly primed test we further allow $\kappa\leq2$, $\sigma\geq0.01~\gev^2$ and $C_0\geq-0.5~\gev$. P then gives $\kappa=1.567$, $\sigma=0.054~\gev^2$ and a mass error comparable to the baseline with a much earlier crossing. The fits at relaxed bounds use the penultimate spectrum basis with a final energy evaluation on the largest basis.

\subsection{Three-body assumptions}
One extension restores the two spin-dependent terms of the Gaussian interaction in Ref.~\cite{PPNP} by adding to the coefficient $\lambda_A\sum_i1/m_i$ in Eq.~(\ref{eq:three}) the expression
\begin{equation}
 \sum_{i<j}\frac{\bm\sigma_i\cdot\bm\sigma_j}{m_i m_j}
 \left[\frac{B}{m_k^3}+C\left(\frac1{m_i}+\frac1{m_j}\right)\right],
 \quad k\ne i,j .
 \label{eq:abc}
\end{equation}
Allowing $\lambda_A,B,C$ to vary independently gives matched $\X$ crossings of 0.543 and $0.541~\gev^2$ in P and G. Constraining them to a common multiple of Eq.~(4.12) of Ref.~\cite{PPNP} gives 0.531 and $0.529~\gev^2$. The ratios used in this constraint come from a fit that included $\X$. We therefore keep the constrained fits separate from the independent validation.

\subsection{Order of coalescence and the heavy-mass limit}\label{sec:limit}
For Eq.~(\ref{eq:three}) the limiting interaction depends on the path. At fixed $d>0$, $M\to\infty$ kills the Gaussian. Setting $d=0$ first leaves a potential proportional to $e^{-m^2 y^2}$. The bound state with fixed Coulomb coupling and $w=0$ follows a third path. In $x=M\rho$ the leading $QQ$ Hamiltonian, divided by $M$, contains $-\nabla_x^2-\kappa/(2x)$ and a short-range triplet term when retained. Its size in $x$ is finite. Projection on this core gives
\begin{equation}
 V_{\rm lim}(y)=\frac{128\lambda_A}{9m}\,
 \ave{e^{-x^2/8}}_{\rm core}\,e^{-m^2 y^2}.
 \label{eq:limit}
\end{equation}
For $\pa$, $q=n$, the triplet core factor is 0.03243, and the limiting spin-averaged radius difference is $-0.000390~\fm^2$. This asymptotic offset is small compared with the finite-charm slope difference, but a nonzero asymptote is a defect if one imposes exact static symmetry.

For the auxiliary fits marked $p=1$ in Table~\ref{tab:currents}, the central term and its mass-dependent generalization are used only in the moving calculation.

We therefore repeat the entire fit after multiplying $V_A$ by
\begin{equation}
 f^p=\left[\frac{9}{(\sum_i m_i)(\sum_i 1/m_i)}\right]^p.
 \label{eq:power}
\end{equation}
This symmetric factor is unity for equal masses and behaves as $(9m/2M)^p$ in $QQq$. We vary this factor to test the sensitivity to the mass dependence. We do not derive its power from QCD. For $p=1$ the coefficient $\lambda_A\sum_i1/m_i$ becomes $9\lambda_A/\sum_i m_i$. The P and G fits have rms errors of 7.55 and 7.52 MeV and no active range bound. They yield $\tf=0.495$ and $0.497~\gev^2$ for $ccn$, and 0.889 and $0.890~\gev^2$ for $bbn$. At $t=0.5~\gev^2$ both charm ratios are within 0.0005 of 0.95. A small change in the mass dependence can thus move the result across the 5\% threshold. The spectrum alone places little constraint on this dependence.

\subsection{Planning a three-distance test}\label{app:design}

We use the vector $\mathbf A=(A(d_0),A(2d_0),A(4d_0))^T$ with $d_0=0.10~\fm$ and its full covariance. For example, momentum index 3 on a spatial extent of 5.26 fm gives $t\simeq0.5~\gev^2$. Two linearly independent combinations cancel any quadratic term. We choose
\begin{align}
 U &= \frac{(200,254,-76)\cdot\mathbf A}{404d_0},
 \nonumber\\
 V &= \frac{(8,-6,1)\cdot\mathbf A}{4d_0}
      =L(d_0)-L(2d_0).
 \label{eq:uv}
\end{align}
Fitting $A(d)=a_1d+a_2d^2$ by ordinary least squares gives $U$ as the coefficient of $d$. The second combination cancels both the linear and quadratic terms. Its weights form a vector orthogonal to the first. If each $A$ has independent absolute error $u$, the two standard deviations are $8.22u$ and $25.12u$ in $\fm^{-1}$, compared with $10.31u$ for $L(2d_0)$. For correlated errors propagate $W\,{\rm Cov}(\mathbf A)W^T$, where $W$ contains the two rows in Eq.~(\ref{eq:uv}). With only three finite separations, neither combination determines the leading power as the separation approaches zero.

For example $V$ is $-0.00231~\fm^{-1}$ in the $\pa$ pair fit and $-0.05467~\fm^{-1}$ after fitting Eq.~(\ref{eq:permswitch}) with $X=Y$ at $s=0.20$ fm. The individual asymmetries also retain the term proportional to $d^2$ that both combinations remove.

For planning, choose the sign of a contrast $\mathbf w\cdot\mathbf A$ to put the larger prediction second. Let $g$ be the distance between the nearest edges of two disjoint prediction ranges. This test requires a gap. To place the midpoint of the gap at least three standard deviations from either edge, we require $u\leq g/(6\|\mathbf w\|_2)$ for equal independent errors and $u\leq g/(6\|\mathbf w\|_1)$ for arbitrary correlations. These estimates apply to the chosen Hamiltonians. For equal independent absolute errors $v$ on the individual normalized transforms,
\begin{equation}
 \frac{{\rm Var}(\mathbf w\cdot\mathbf A)}{v^2}
 =\sum_i w_i^2\frac{1+(1-A_i)^2}{F_{\perp,i}^2}
\end{equation}
to linear order. For the two $\pa$ predictions in the preceding example the independent-error limits on $u$ are $1.92\times10^{-3}$ using $A(0.20)$ alone, $3.47\times10^{-4}$ using $V$, and $1.02\times10^{-5}$ using $L(0.20)$. Here the asymmetry alone can distinguish the models even with larger errors.
\section{Short-distance expansions and angular moments}\subsection{Coulomb cusp in the two-center problem}\label{app:cubic}
For the point Coulomb pair Hamiltonian with kinetic mass $\mu$ define the following response coefficients.
Let $\psi$ be the positive normalized ground state at $d=0$, $E$ its energy, and $G'=(h_0-E)^{-1}_{\perp}$ the reduced resolvent. Define linear responses to an added potential $W$ by
\begin{align}
 {\cal L}_E(W)&=\ave{W},\nonumber\\
 {\cal L}_O(W)&=-2\,\mathrm{Re}\langle (O-\ave{O})\psi|G' W|\psi\rangle
\end{align}
for $O=r^2$ or $j_0(Qr)$ at fixed $Q$. For a contact term the resolvent acts to the left first. Set
\begin{align}
 C_O&={\cal L}_O\left(\tfrac{2\pi\kappa}3\delta^3(\mathbf r)\right),&
 S_O&={\cal L}_O\left(\tfrac{\sigma}{3r}\right).
\end{align}
With $a_d=d/2$ the two-center shift has the expansion
\begin{equation}
 \Delta O_d=(C_O+S_O)a_d^2-2\mu\kappa C_O a_d^3+o(a_d^3).
 \label{eq:cubic}
\end{equation}

We give the terms through cubic order for the energy, $r^2$, and $j_0(Qr)$ at fixed $Q$. In this appendix $a=d/2$, $g=\mu\kappa$, $r_\pm=|\mathbf r\pm a\hat{\mathbf z}|$, and $K=h_0-E$. Put
\begin{align}
 f&=(r_++r_-)/2-r,\qquad U=-\tfrac12\kappa\nabla^2f,\nonumber\\
 V&=U+\sigma f,\qquad B=1-gf,\qquad A=K+V .
\end{align}
Thus $U$ is the Coulomb change. For $X=O-\ave{O}$ define $u=-G'X\psi$ and the radial weights $p_E=\psi^2$, $p_O=2\psi u$. Here $u$ is a three-dimensional response function. Both $u$ and $\psi$ obey the Coulomb cusp, so that $p'(0)=-2g p(0)$. Direct multiplication gives
\begin{align}
 AB\chi&=BK\chi+R_\chi,\nonumber\\
 R_\chi&=\kappa\nabla f\cdot\nabla\chi+\sigma f B\chi-gfU\chi,\nonumber\\
 BAB&=\tfrac12\{K,B^2\}+W,\nonumber\\
 W&=B^2 V+\tfrac12 g\kappa|\nabla f|^2 .
 \label{eq:identity}
\end{align}
The cancellation of $U\chi$ in $R_\chi$ controls the short-distance region where direct expansion in powers of $a/r$ fails.

For completeness, $f=O(\min(a,a^2/r))$ and $|\nabla f|=O(\min(1,a^2/r^2))$. Scaling $U=a^{-1}U_1(\mathbf r/a)$ gives $\|U\|_{3/2}=O(a)$ and $\|fU\|_{6/5}=O(a^{5/2})$. For $\chi=\psi,u$ we have $\|R_\chi\|_{6/5}=O(a^2)$ by regularity at the origin and exponential decay. Put $e=E_a-E$ and $P=1-|\psi\rangle\langle\psi|$. The form norm of $V$ is $O(a)$ by the Sobolev bound and the estimate on $U$, giving $e=o(1)$. Choose the scale of the perturbed ground state so $\Psi=B\psi+w$ with $w\perp\psi$. Then
\begin{equation}
 P(A-e)Pw=P(eB\psi-R_\psi).
\end{equation}
Since $\|PB\psi\|_2=O(a^2)$, the spectral gap and the bound on $R_\psi$ give $\|w\|_{H^1}=O(a^2)$.

Projecting the eigenvalue equation on $B\psi$ and $Bu$ gives
\begin{align}
 e\langle B\psi|\Psi\rangle&=\int p_E W\,d^3r+\langle R_\psi|w\rangle,\nonumber\\
 \Delta O\|\Psi\|^2&=\int p_O W\,d^3r+2\langle R_u|w\rangle\nonumber\\
 &\quad+\langle w|X|w\rangle-2e\langle Bu|\Psi\rangle .
 \label{eq:project}
\end{align}
The denominators differ from unity by $O(a^2)$. The first equation gives $e=O(a^2)$ since the radial average of $U$ is confined to $r<a$. To control the unbounded operator $r^2$ in the second equation, the same estimate on $w$ holds with a small fixed exponential weight. Indeed one can test the exterior equation for $w$ with the squared weight times $w$, first with a bounded cutoff. The uniform exterior potential gap absorbs the squared logarithmic derivative. The sources decay exponentially and the interior contribution is controlled by the unweighted estimate. Removing the cutoff gives $\langle w|r^2|w\rangle=O(a^4)$. Thus both shifts equal $\int p W\,d^3r$ through cubic order without differentiating a remainder.

For $\overline{U}=\kappa(1/r-1/a)\theta(a-r)$ the constant and linear terms of $p(r)$ give
\begin{equation}
 \int p U\,d^3r=C_O a^2-g C_O a^3+O(a^4).
\end{equation}
The spherical average of $f$ outside $a$ is $a^2/(3r)$, giving $S_Oa^2+O(a^4)$ from $\sigma f$. For the remaining cubic term one may replace $p$ by $p(0)$ by scaling. Integrating $f U$ by parts yields
\begin{align}
 \int p\left(-2gfU+\tfrac12g\kappa|\nabla f|^2\right)d^3r
   &=-\tfrac12g\kappa p(0)\int|\nabla f|^2 d^3r\nonumber\\
   &\quad+o(a^3).
\end{align}
With Fourier convention $\tilde f(\mathbf k)=\int e^{-i\mathbf k\cdot\mathbf r}f\,d^3r$, $\tilde f=8\pi(1-\cos ak_z)/k^4$ away from zero. The transform of $f$ is distributional. Applying Parseval to $\nabla f\in L^2$ and integrating over transverse momenta gives
\begin{equation}
 \int|\nabla f|^2d^3r=4a^3\int_{-\infty}^\infty
       \frac{(1-\cos u)^2}{u^4}\,du=\frac{4\pi}{3}a^3 .
\end{equation}
The extra term is $-g C_O a^3$, precisely equal to the cusp contribution. This proves Eq.~(\ref{eq:cubic}). For the pure Coulomb case $\mu=1,\kappa=2$ the energy terms are $8d^2/3-16d^3/3$, in agreement with the united-atom expansion of the hydrogen molecular ion~\cite{United}. A spherical average of the potential before solving would retain only the monopole part of $\int|\nabla f|^2$, equal to $3/5$ of the full integral. It would miss one fifth of the total cubic coefficient.

For a spin-independent (SI) check, subtract the point-source $\ave{y^2}$ at the same reduced mass from the intrinsic mean-square radius. Average the fixed-$d$ shift over the normalized marginal $\int d^3y\,|\Psi_{\rm SI}(\br,\by)|^2$ with measure $d^3\rho$. At $\mu=\mu_y$ we use the P $ccn$ SI distribution to average the shift in the intrinsic mean-square radius. Keeping only the quadratic term gives 0.04350, and including the cubic term gives $0.03009~\fm^2$. Averaging the full adiabatic result gives $0.03161~\fm^2$. The direct three-body SI calculation gives $0.03142~\fm^2$. For $ccs$ the two truncations give 0.05816 and $0.02114~\fm^2$. The full adiabatic average gives $0.03467~\fm^2$ and the direct three-body solution gives $0.03434~\fm^2$. Because the truncation error varies this much, we use numerical diagonalization to find the contours.

\subsection{Spin mixture and the local force}

A spin-singlet heavy pair is possible in the $J=1/2$ state with odd spatial parity under exchange. Define
\begin{equation}
 S_2=\frac25\lim_{d\to0}
 \frac{\ave{y^2\,\mathcal P_{S_{QQ}=0}}_d}{d^2\ave{y^2}_d},
\end{equation}
where $\mathcal P$ projects on this channel. Write $g_-/d$ for its pole. Then the combination that equals $M v_2/15$ for either spin or their mixture is
\begin{equation}
 {\cal C}=C_3+\frac{M g_+}{3} C_2
        -M\left(\frac{g_-}{2}-\frac{2g_+}{3}\right)S_2 .
 \label{eq:mixcusp}
\end{equation}
For a smooth Coulomb kernel and G spin force both poles vanish, and $C_3$ alone tests the linear angular potential. Equations~(\ref{eq:local}) and (\ref{eq:mixcusp}) require regular nonrelativistic $L=0$ states and the specified local forces. In particular a tensor force, a different singularity, or an angular coefficient depending on $y$ would require a new analysis.

Consider $\ga$ with $B_0$ and the family of Eq.~(\ref{eq:bridge}). Write $c_2=15/128+5\sqrt3\pi/192$ and $\mathcal Q(d)=q_2(d)/d^2$. Since the poles vanish, the quantity
\begin{equation}
 z_{\rm eff}(d)=-\frac{15}{M\sigma c_2}
                 \frac{\mathcal Q(2d)-\mathcal Q(d)}{d}
 \label{eq:zeff}
\end{equation}
tends to the input $z$. For the pure string it gives 0.46 at 0.10 fm and 0.97 at 0.0025 fm in $ccn$. Even a pure pair force can give a small negative value at finite distance. Estimating the interaction strength from a slope measured over a finite distance can therefore give a large bias.

\subsection{Coalescence with a dynamical heavy pair}\label{app:conditional}
Here $d$ is in natural units. Consider the conditional distribution of Sec.~\ref{sec:conditional} for a regular nonrelativistic ground state with nonzero probability density at $\br=0$ and nonzero limiting Fourier denominator. For a fixed $y>0$ choose $x=\hat{\boldsymbol\rho}\cdot\hat{\mathbf y}$. In the spin-triplet and spin-singlet heavy channels the spatial amplitudes $\Psi_+$ and $\Psi_-$ have opposite exchange parities. Write $g_\pm/d$ for their singular heavy-pair potentials. With a point Coulomb term each contains $-\kappa/2d$. The P spin kernel contributes a cusp even with a finite Coulomb width.

The Coulomb cusp and its partial-wave generalizations are local conditions~\cite{CuspKato,CuspPack,CuspFournais,CuspGCC}. The junction adds an angular source term. We treat it separately because the potential is only Lipschitz continuous at coincidence. With the radial kinetic coefficient $-1/M$ the regular solutions have the form
\begin{align}
 \Psi_+&=S(y)(1+Mg_+d/2)\nonumber\\
 &\quad+d^2[u_0(y)+u_2(y)P_2(x)]+O_y(d^3),\\
 \Psi_-&=d\,P_1(x)u_1(y)+O_y(d^2).
\end{align}
Here the $u_j(y)$ denote radial functions. The angular source from the junction is $d\sum_{\ell\geq2}v_\ell P_\ell(x)$ for even $\ell$. Using
\begin{equation}
 \nabla_\rho^2(d^n P_\ell)
 =[n(n+1)-\ell(\ell+1)]d^{n-2}P_\ell
\end{equation}
shows why an $O(d)$ anisotropy in $\Psi_+$ would be inconsistent. It would require an anisotropic $1/d$ potential. In the $\ell=2$ equation the source $v_2 S\,d$ instead contributes to the coefficient of $d^3 P_2$, which is $M(g_+ u_2+v_2 S)/6$. The allowed $d^2 P_2$ solution has a coefficient fixed by the global wave function. A regular heavy--light spin mixing is odd in $\br$ and multiplies $\Psi_-$ in the even equation. The central $V_A$ is a scalar in the two angles. The spin trace sums the two probabilities, so there is no even--odd interference.

We can bound the local remainder without assuming a Coulomb expansion where all three quarks coincide. Outside $y\leq C d$, for a fixed sufficiently large $C$, scale a neighborhood of $(0,\by)$ by $r_0=\min(y,r_*)$ with $r_*$ fixed. The heavy--light singularities are outside this neighborhood. Factoring out $\exp(Mg_\pm d/2)$ cancels the heavy Coulomb poles and leaves bounded radial drifts. The remaining scaled potential coefficients are uniformly bounded and Lipschitz for bounded $y$. At large $y$ they grow at most linearly. Near $\br=0$ we assume that the amplitudes decay exponentially with the light-quark distance. This decay compensates for any polynomial growth in the local derivative bounds. Interior elliptic estimates give bounded first derivatives with H\"older continuity. The even amplitude has zero first derivative in $\br$ at zero, so its drift term is also H\"older continuous. A second derivative estimate then makes this source Lipschitz. For example, at large $y$ one can first shrink the local scale by $1/(1+y/r_*)$ to bound the scaled potential.

For the even amplitude subtract the source at the expansion point. In the six-dimensional Newton integral the resulting source is $O(r)$ at scaled radius $r$. With $h=d/r_0$, the symmetric Taylor remainder after second order is $O(h^3)$ inside $2h$. Outside, cancellation of the odd orders bounds the local remainder by a constant times $h^4\int_{2h}^1r^5r^{-8}r\,dr=O(h^3)$. For the odd amplitude a bounded source and the antisymmetric difference give an $O(h^2)$ remainder after first order. Smooth boundary terms obey the same estimates. For $y\leq Cd$ the bounded density and $J_0(Qy_\perp)-\cos(Qy_z)=O(y^2)$ give an $O(d^5)$ contribution to the directional numerator. Outside, the factor $y^2$ in this probe makes the integrated $O((d/r_0)^3)$ remainder finite. The denominator has a nonzero constant plus $O(d)$. Hence the first allowed directional term is quadratic at every fixed finite $M$.

For a Gaussian product $\exp[-a\rho^2-b y^2-2c\br\cdot\by]$ the fixed-$\br$ weight is proportional to $b^{-3/2}\exp[-(a-c^2/b)d^2]$. The transverse kernel is $\exp[-t/(4b)]$. Multiply by $\cos(Qcd/b)$ or $j_0(Qcd/b)$ for the parallel or angle-averaged transform. In the spin average we sum the unnormalized weights before conditioning. At finite basis size these expressions are analytic in $d^2$. They are suitable for testing finite distances but cannot establish the absence of a linear term or determine a cubic cusp by extrapolation to zero.

\subsection{The cubic coefficient}
With $a_{QQ},b_{QQ}$ as in Eq.~(\ref{eq:hyperfine}), the two pole strengths are
\begin{equation}
 g_\pm=-\frac{\kappa}{2}\mathbf 1_{w=0}
       +\frac{a_{QQ}b_{QQ}}{2 M^2}
          \mathbf 1_{\mathrm P}\begin{cases}1 &(+),\\-3 &(-).\end{cases}
\end{equation}
Let $\overline{\cdot}$ stand for the angular average over $x$ at fixed $y$ and, if needed, the probabilistic spin sum. The odd wave is $d u_1 P_1(1+Mg_-d/4)+o_y(d^2)$ by its $\ell=1$ equation. In the even channel the $d^3P_2$ term derived above suffices for the quadrupole. To see that the cubic term exists, work near $(0,\by_0)$ with $y_0>0$. Project in $\hat{\br}$ with fixed axis $\hat{\by}_0$ so that projection commutes with $\nabla_y^2$. Write $a_\pm=Mg_\pm/2$, $\Phi_\pm=e^{-a_\pm d}\Psi_\pm$, and let $R$ be the six-dimensional distance to the expansion point. After the two derivative estimates above, $\partial_d\Phi_+=2d(\widetilde u_0+u_2 P_2)+O(R^{1+\alpha})$ for some $0<\alpha<1$. Mixed derivatives with one $\br$ derivative vanish at coincidence by exchange parity. In the equation for $(\nabla_\rho^2+\tfrac{M}{2\mu_y}\nabla_y^2)\Phi_+$ the $\ell=2$ source is $d(Mv_2S-4a_+u_2)P_2+O(R^{1+\alpha})$, evaluated about $\by_0$. Subtract its first term times $d^2/6$ as a particular solution. The same symmetric Newton estimate gives an $o_y(d^3)$ remainder beyond the free quadratic harmonic. Restoring the exponential gives $M(g_+u_2+v_2S)/6$. For $\Phi_-$ the $\ell=1$ source is $-2a_-u_1P_1+O(R^\alpha)$. Its leading particular solution is $-a_-u_1d^2P_1/2$, since $2(2+1)-1(1+1)=4$. A linear angular force can also drive $\ell\geq4$ at this order, but these waves are orthogonal to $P_2$.

Put $I=\int y^4\,dy\,\overline{|S|^2}$. At second order the contributions to Eq.~(\ref{eq:qcond}) are
\begin{align}
 T_2&=\frac{2}{5I}\int y^4\,dy\,\overline{\operatorname{Re}(S^*u_2)},\nonumber\\
 S_2&=\frac{2}{15I}\int y^4\,dy\,\overline{|u_1|^2},\qquad
 C_2=T_2+S_2 .
\end{align}
Here $\overline{P_2^2}=1/5$ and $\overline{P_2 P_1^2}=2/15$. Cancel the common conditional normalization $\int d^3y\,\mathcal P_d$ in Eq.~(\ref{eq:qcond}) first. The remaining denominator $N_2(d)=\int d^3y\,y^2 \mathcal P_d$ obeys $N_2(d)/N_2(0)=1+Mg_+d+o(d)$. Before dividing by this last factor, the cubic coefficient is
\begin{equation}
 \frac{2Mg_+}{3}T_2+\frac{Mg_-}{2}S_2+\frac{Mv_2}{15}.
\end{equation}
The first term contains both the product of the cusp with $u_2$ and the cusp contribution to the cubic wave. The denominator gives the additional $-Mg_+ C_2$, proving Eq.~(\ref{eq:mixcusp}). On $y\leq Cd$ the weighted numerator is $O(d^5)$ by boundedness. The subtracted quadratic term there is bounded by a constant times $d^2\int_0^{Cd}y^4 r_0^{-2}\,dy=O(d^5)$. Outside this region the remainder divided by $d^3$ is dominated near zero by a constant times $y^4 r_0^{-3}=O(y)$ and at infinity by an exponentially decreasing function. Thus one can integrate the cubic limit. This argument does not exclude logarithms at higher order.

\subsection{Radial test without a Gaussian expansion}\label{app:dvr}
For a direct test we expand the $L=0$ wave function in $\sqrt{2\ell+1}P_\ell(x)$, with even $\ell$ in the triplet and odd $\ell$ in the singlet channel. Multiply the radial amplitudes by $d\,y$, the product of the two radii. Their kinetic operator is
\begin{align}
 T_\ell={}&\frac1M\left(-\partial_d^2+
                \frac{\ell(\ell+1)}{d^2}\right)\nonumber\\
 &+\frac1{2\mu_y}\left(-\partial_y^2+
                \frac{\ell(\ell+1)}{y^2}\right).
\end{align}
We impose zero boundary values on the reduced amplitudes. The potential matrix is the angular projection of the full finite-mass force, including the off-diagonal heavy--light spin term $\sqrt3(w_{13}-w_{23})/2$ up to a spin phase. It couples even to odd waves for $J=1/2$. No cusp or directional power is inserted at the inner boundary.

We use continuous radial finite elements with Gauss--Lobatto nodes and diagonal quadrature weights. In each element the kinetic matrix is the integrated product of derivatives of the Lagrange polynomials. The potential is evaluated at the nodes. For $0\leq x\leq1$ we integrate in $\sqrt{1-x}$, splitting at the change of junction. The angular multiplication matrix can be formed from moments up to $2\ell_{\max}$ by integrating the product of three Legendre polynomials. The lowest eigenvector is obtained by subspace iteration with a separable radial preconditioner. We compare the masses and finite-distance transforms with Gaussian solutions, independently of the coalescence test.

The first calculation uses polynomial degree 7 and $\ell_{\max}=6$. Our main grid has degree 9, $\ell_{\max}=10$, radial boxes of 3.8 and 5.6 fm with 233 and 224 interior nodes, and 24 Gauss points per angular sector. In $ccn$ the eight primary fits and the four shifted $\pa,\ga$ fits agree with the 18-width Jacobi calculation to $1.8\times10^{-5}$ in spin-averaged $A_{\rm cond}(0.20)$ and 0.009 in its doubling factor. The shifts in $A_{\rm cond}(0.20)$ relative to the separate mass-fit basis are below $1.8\times10^{-4}$ in these examples. At shorter separations the numerical estimates of $A_{\rm cond}/d^2$ depend on the choice of Gaussian widths. A finite sum of regular Gaussians enforces zero cubic coefficient at the origin. We therefore use the radial calculation for derivatives. Integrating the conditional density back over the heavy separation, with the appropriate recoil factor, reproduces the ordinary transform within $3\times10^{-12}$ in the Jacobi calculation.

To test Eq.~(\ref{eq:mixcusp}), interpolate $q_2(d)/d^2$ by a quadratic at $(h,2h,4h)$. Its intercept and slope estimate $C_2,C_3$. Extrapolate the singlet moment in $S_2$ on the same nodes. For $h=0.0025$ fm in $ccn$ the largest absolute discrepancy in $\mathcal C$ is below $7.3\times10^{-6}~\gev^3$ across the primary, shifted and interpolated fits and the $\pa,\ga$ tests with $Y_{\rm c}$ and $Y_{Y,0.20~{\rm fm}}$. The nodes are well below $1/M\simeq0.105$ fm for charm. This checks the short-distance continuation of the wave equation outside the domain of physical interpretation.

For the four shifted $\pa,\ga$ fits we also use degree 11, $\ell_{\max}=14$, boxes enlarged by 15\%, 32 angular points and $h=0.00125$ fm. In the spin average for the $\pa$ string, $C_3=-0.006578~\gev^3$ becomes $\mathcal C=-0.006041~\gev^3$ after both cusp corrections, against $-0.006043~\gev^3$ from the potential. Omitting the singlet correction produces a spin dependence. In the difference of $C_3+Mg_+C_2/3$ between $J=3/2$ and $1/2$ we find $2.18\times10^{-5}~\gev^3$, compared with $2.19\times10^{-5}~\gev^3$ from the singlet projection. For the $\ga$ string the spin-averaged result is $-0.006052~\gev^3$, against $-0.006054~\gev^3$. For both pair fits $|\mathcal C|<10^{-7}~\gev^3$.

For the exterior deformation of Eq.~(\ref{eq:exterior}) we place element boundaries at both endpoints of the switching interval and match the $J=1/2$ eigenvalue on each mesh. In $\ga$ the signed mass changes at $\eta=0,1$ on the enlarged grid are $+54.33$ and $-131.19$ MeV. The match is at 0.32490083 compared with 0.32490116 on the main grid. Both give $3627.26$ MeV for the pair and its deformation, with differences below $10^{-5}$ MeV within each grid. The change in the deformed spin-averaged asymmetry at 0.20 fm between grids is below $2\times10^{-8}$.

\begin{table}[tb]
\caption{Spin-averaged $ccn$ with $B_0$ along
Eq.~(\ref{eq:bridge}). $Q_{10}$ and $Q_{20}$ give $10^6 q_4$
in $\ga$ at 0.10 and 0.20 fm. The last three columns estimate
$z$ from the same three distances $h,2h,4h$ with $h=0.05$ fm.
For $\widehat z_2^{\rm G}$ we replace the secant in Eq.~(\ref{eq:zeff})
by the slope at zero of the quadratic interpolant.
$T_4^{\rm G,P}$ uses $4Z_4(h)-4Z_4(2h)+Z_4(4h)$ in $\ga,\pa$,
respectively.}
\label{tab:rankfour}
\begin{ruledtabular}
\begin{tabular}{rrrrrr}
$z$ & $Q_{10}$ & $Q_{20}$ & $\widehat z_2^{\rm G}$ & $T_4^{\rm G}$ & $T_4^{\rm P}$ \\\hline
0.00 & 1.44 & 22.08 & $-0.030$ & 0.003 & 0.003 \\
0.25 & $-1.18$ & 21.75 & 0.169 & 0.246 & 0.246 \\
0.50 & $-3.49$ & 24.75 & 0.369 & 0.489 & 0.490 \\
0.75 & $-5.48$ & 31.01 & 0.571 & 0.733 & 0.735 \\
1.00 & $-7.17$ & 40.41 & 0.776 & 0.978 & 0.980
\end{tabular}
\end{ruledtabular}
\end{table}
\subsection{An independent angular moment at finite mass}
\label{app:fourth}
Use the same $y^2$ weight as in Eq.~(\ref{eq:qcond}) for every
$q_\ell=\ave{y^2P_\ell(x)}_d/\ave{y^2}_d$.
For even $\ell\geq4$, neither the free quadratic harmonic nor a
central cusp contributes through third order. In particular,
$P_1^2$ has ranks zero and two. The coefficient of $d^3P_\ell$ in
$\Psi_+$ is $M v_\ell S/[12-\ell(\ell+1)]$.
Interference with $S$ and angular integration give
\begin{equation}
 \lim_{d\to0}\frac{q_\ell(d)}{d^3}
 =\frac{2M v_\ell}{(2\ell+1)[12-\ell(\ell+1)]}.
 \label{eq:higherlocal}
\end{equation}
This holds separately for both spins and for their probability
mixture under the assumptions of Appendix~\ref{app:conditional}.

For Eq.~(\ref{eq:bridge}), put $v_4=z\sigma c_4$. Expanding
the two lengths in Eq.~(\ref{eq:tree}) one order further gives
$d^2 b(x)/y$, with $b=3x^2/8$ for $|x|<1/2$ and
$b=(1-x^2)/8$ otherwise. The moving boundary does not change this
coefficient since the branches match through first derivative.
Thus
\begin{align}
 c_4&=\tfrac92\int_0^1 P_4 f\,dx
 =\frac{135}{2048}-\frac{3\sqrt{3}\pi}{512},\\
 w_4&=9\int_0^1 P_4 b\,dx=-\frac{81}{1024}.
\end{align}
The rank-four potential is $z\sigma(c_4 d+w_4d^2/y)$ through
second order. The formulas apply with $z=1$ to $Y_{\rm c}$
and with $z=0$ to the pair and the switched forces at fixed $s>0$.

The next term is resonant. Write $a_+=Mg_+/2$.
At fixed $y>0$ the rank-four source in the wave equation
for $\nabla_\rho^2+\tfrac{M}{2\mu_y}\nabla_y^2$ is
\begin{align}
 Mz\sigma S\bigg[c_4 d+
 \bigg(\frac{w_4}{y}+\frac{3Mg_+c_4}{8}\bigg)d^2\bigg]P_4(x)
 +o_y(d^2).
\end{align}
The cusp contributes $a_+ c_4$ from $S(1+a_+d)$ and
$-Mg_+c_4/8$ from the pole acting on the cubic wave.
The regular heavy--light mixing term at order $d^2$ is
proportional to $P_1^2$.
Since $\nabla_\rho^2[d^4\log(d/d_0)P_4]=9d^2 P_4$,
for any fixed $d_0>0$ we obtain
\begin{align}
 Z_4(d)&\equiv-\frac{36q_4(d)}{M\sigma c_4d^3}
 =z+\lambda d\log(d/d_0)+B d+o(d),\nonumber\\
 \lambda&=-z\left[\frac{Mg_+}{3}
 +\frac{8w_4}{9c_4}\frac{\ave{y}_{0}}{\ave{y^2}_{0}}\right].
 \label{eq:rankfourlog}
\end{align}
The coefficient $B$ contains the free fourth harmonic and depends
on $d_0$. Both terms proportional to $d$ and $d\log d$ cancel in
$4Z_4(h)-4Z_4(2h)+Z_4(4h)$.

For the remainder, use the scaled neighborhood and Newton
estimate of Appendix~\ref{app:conditional}, projecting in
$\hat{\br}$ only. At rank four, subtracting the cubic particular
solution at the expansion point leaves a source of order $R^2$
at scaled distance $R$. The fourth derivative of the kernel
then gives a logarithm, bounding the remainder by
$O(u^4[1+|\log u|])$ for $u=d/r_0$. Inserting this bound back
into the pole term justifies the displayed source. Subtract the
logarithmic particular solution and include the first Taylor
variation of the cubic solution in $\by$ about the expansion
point. This variation is linear in $\by-\by_0$ and vanishes at
evaluation. The remaining source is $O(R^{2+\alpha})$ for
some $\alpha>0$, so the fourth derivative is integrable and
the free fourth coefficient exists. For odd ranks at least
three the initial source is $O(R)$, giving
$O(u^3[1+|\log u|])$ by the same argument. Reinsertion into
the pole improves the source to $O(R^{1+\alpha})$ since the
leading mixing is rank one. Hence the odd density contributes
a finite fourth coefficient. After subtraction the weighted
bound near $y=0$ is proportional to
$y^4r_0^{-4}[1+|\log(r_0/d_0)|]$ outside $y\leq C d$.
The inner contribution is $o(d^4)$. This also explains the
use of the $y^2$ weight.

For a numerical check define $T_4(h)=4Z_4(h)-4Z_4(2h)+Z_4(4h)$.
On the main grid the largest $|T_4-z|$ at $h=0.0025$ fm is
0.0022 or less across 124 combinations of fits, flavors and spin
prescriptions. For the $ccn$ endpoints with $B_0$ we inserted
three successive halvings below 0.00125 fm on a degree-10
grid with $\ell_{\max}=10$. At the smallest $h$ the error is
below $6\times10^{-6}$. The independent estimate
$[2Z_4(h)-3Z_4(2h)+Z_4(4h)]/(2h\log 2)$ agrees with
$\lambda$ within $0.0071~\gev$.

We also solved the $ccn$ endpoint problems with sine collocation
on 299 by 239 interior sites in 3.0 and 4.8 fm boxes, retaining
$\ell\leq12$. We integrated directly at 144 Gauss nodes in
$\sqrt{1-|x|}$ and reconstructed both spin probabilities before
angular projection. At $h=0.05$ fm the resulting $T_4$ agrees
with the degree-11, $\ell_{\max}=14$ finite elements within
$8\times10^{-5}$ for both spins and their mixture in
$\pa,\ga$ with $B_0$.
Table~\ref{tab:rankfour} summarizes the comparison of angular moments.

\subsection{Identical pins and different conditional densities}\label{sec:exterior}
Can heavy-quark motion change the density even when we know the exact pinned solution over the full range of measured separations? We construct a second Hamiltonian with the same 44 calibration masses, the same calculated $\X$ mass and the same potential at every light position for $d\leq d_c=0.20$ fm. As in Sec.~\ref{sec:witness} the deformation is specific to $QQq$. Retain the parameters of the $\ga$ pair fit with $B_0$ and add
\begin{align}
 \delta V&=\sigma S(d)\big[Y-Y_\Delta-\eta\,d/2\big],\nonumber\\
 S(d)&=10u^3-15u^4+6u^5,\quad
 u=\min\!\left(1,\frac{(d-d_c)_+}{0.10~\fm}\right).
 \label{eq:exterior}
\end{align}
Here $(x)_+=\max(0,x)$. Beyond 0.30 fm the light quark feels the junction potential. The term containing $\eta$ affects only the motion of the heavy quarks.

We can match the mass without using any density information. The length of any connecting tree is at least the half perimeter by the triangle inequality. Joining the heavy pair and connecting the light quark to the nearer end gives $Y-Y_\Delta\leq d/2$. Thus $\delta V$ is nonnegative at $\eta=0$ and nonpositive at $\eta=1$. The force remains confining since $Y_\Delta\geq d$. The lowest energy in a fixed spin sector decreases strictly with $\eta$ because $\langle d S(d)\rangle>0$. The variational principle and continuity give a unique match for $J=1/2$.

We find $\eta\simeq0.32490$ in $ccn$. At $d=0.20$ fm the common pinned asymmetry is $1.278\%$. In the mass-matched $J=1/2$ state alone, $A_{\rm cond}$ changes from $0.994\%$ to $1.666\%$. The spin average changes from $0.740\%$ to $1.606\%$. The $J=3/2$ mass increases by 1.94 MeV. Repeating the construction in $\pa$ gives $\eta\simeq0.32524$ and a change from $0.740\%$ to $1.606\%$ in the spin average. We hold one calculated mass fixed. The two spectra can differ elsewhere.

Changing the potential outside the measured interval changes the boundary conditions for the wave function inside it. The conditional density can therefore distinguish Hamiltonians that give exactly the same pinned densities there at \emph{all} momenta. The effect persists in the quadratic coefficient of Eq.~(\ref{eq:qcond}). In the spin-averaged $\ga$ calculation $C_2$ changes from 0.002315 to $0.005070~\gev^2$ while $C_3$ vanishes for both. The cubic relation tests the local force. The coefficient $C_2$ also depends on motion outside the measured interval.

\subsection{Short distances with square-root kinetics}\label{app:sr}
\begin{table}[!htbp]
\caption{Static sensitivity to the light kinetic operator at $t=0.5~\gev^2$. For $w>0$ the two distance columns hold the original SR or SR3 parameters fixed and then refit them. The rms residual on 44 masses and the axial doubling factor $A(0.4)/A(0.2)$ use the fitted parameters. Distances are in fm and residuals in MeV.}
\label{tab:srstatic}
\begin{ruledtabular}
\begin{tabular}{lrrrrr}
 & $w$ & $\df$ fixed & $\df$ refit & rms & Axial\\\hline
SR & 0.000 & --- & 0.0121 & 25.43 & 3.904\\
SR & 0.025 & 0.1198 & 0.1017 & 25.80 & 3.973\\
SR & 0.050 & 0.1646 & 0.1283 & 26.46 & 4.104\\
SR & 0.100 & 0.2273 & 0.1627 & 28.03 & 4.446\\
\hline
SR3 & 0.000 & --- & 0.0236 & 22.02 & 3.891\\
SR3 & 0.025 & 0.1273 & 0.1087 & 22.48 & 3.958\\
SR3 & 0.050 & 0.1719 & 0.1345 & 23.27 & 4.087\\
SR3 & 0.100 & 0.2346 & 0.1677 & 25.01 & 4.434\\
\end{tabular}
\end{ruledtabular}
\end{table}

\paragraph{The point-source singularity.}
The square-root tests in Sec.~\ref{sec:current} have a further implication for the static problem. Replace the light kinetic term in Eq.~(\ref{eq:fixed}) by $\sqrt{\mathbf p^2+m^2}-m$. Use only the pair parts of the Gaussian-spin fit (SR) and its constrained three-body extension (SR3). At coincidence their point Coulomb strengths 0.6253 and 0.6157 lie just below the one-body stability limit $2/\pi$~\cite{Herbst}. At nonzero separation the two singularities have half this strength each.

\paragraph{A finite core.}

Table~\ref{tab:srstatic} separates regularization from calibration. The SR and SR3 mass fits use the Gaussian spin kernel, whose form is held fixed. SR3 allows one common scale for the three coefficients of Eq.~(\ref{eq:abc}). Relative to the primary bounds in Appendix~\ref{app:widthfit}, we allow $m_n,m_s,m_c,m_b$ to vary in $[0.18,0.65]$, $[0.35,0.90]$, $[1.25,2.50]$, $[4.35,5.95]$ GeV and $\beta\leq3.5$. For nonzero widths we also use the relaxed $\kappa,\sigma,C_0,\alpha$ bounds and four starts including the point fit, followed by three basis enlargements. Some parameters reach their bounds. The nonzero widths can admit $\kappa>2/\pi$ because the potential is finite at the origin. Simply removing the regulator from such a fit would produce an unstable static Hamiltonian.

\paragraph{Independent basis.}
Use even combinations of Gaussians centered along the heavy axis, with centers at the two sources, the midpoint and additional locations on and beyond the segment. For primitive exponents $a_i,a_j$, write $C=a_i a_j/(a_i+a_j)$ and $u=C(z_i-z_j)^2$. The normalized overlap is $S_0e^{-u}$, where $S_0=[2\sqrt{a_i a_j}/(a_i+a_j)]^{3/2}$. In units of $S_0$ the kinetic matrix is
\begin{align}
 T(u)&=e^{-u}T(0)+\frac{2\sqrt C}{\sqrt\pi}
 \int_0^\infty \frac{dv\,e^{-m^2v^2/(4C)}}{v^2(1+v^2)^{3/2}}\nonumber\\
 &\qquad\times\left[e^{-u}-e^{-u/(1+v^2)}\right],\\
 T(0)&=\frac{m^2 e^z K_1(z)}{2\sqrt{\pi C}}-m,\qquad z=\frac{m^2}{8C}.
\end{align}
These follow from the heat kernel of $\mathbf p^2$. We integrate the remainder in $\log v$ and check against a radial Fourier integral. The normalized probe matrix divided by overlap is $e^{-t/[4(a_i+a_j)]}$ times $j_0(Q\bar z)$, $\cos(Q\bar z)$ or unity for the angular average, parallel or transverse direction, with $\bar z=(a_i z_i+a_j z_j)/(a_i+a_j)$.

At coincidence we extend geometric widths down to $10^{-36}$ fm for the point checks. Truncating at $10^{-3}$ fm would change the SR reference from 0.8384 to 0.8249. We scale by the diagonal of $H+(1~\gev)S$ and solve for the largest eigenvalue of $S$ against this positive matrix. This avoids having to resolve the smallest eigenvalue on the scale set by the highest energies in $H$. Varying six two-center bases changes the point SR and SR3 crossings by less than $2\times10^{-6}$ fm. In the nonrelativistic P control the enlarged basis gives 0.371301 fm, consistent with the independent prolate solution. We restrict axial comparisons to $d\geq0.10$ fm in this basis, since the small difference of directional transforms is more sensitive to angular convergence.

\subsection{Comparing both geometries with square-root kinetics}\label{app:srgeom}
For each of the three positive widths in Table~\ref{tab:srstatic}, repeat the SR fit with the minimal tree. Use the same four starting vectors and bounds as for the pair force. We also refit both geometries including $V_A$ and the baryon shift of Eq.~(\ref{eq:offset}). For this extension we vary $|\lambda_A|\leq0.010~\gev^2$ in Eq.~(\ref{eq:three}) and start from the regulated SR pair solution and both nonrelativistic $\ga$ solutions with $B_0$. Each initialization uses the chosen fixed width. Both geometries use exactly the same 44 levels. All twelve fits reach the lower bound $\gamma=0.010~\gev$. Without $V_A,B_0$ both fits at $w=0.10$ fm reach $m_n=0.18~\gev$ as well.

\begin{table*}[!tb]
\caption{Geometry test for a light quark with square-root kinetics at $t=0.50~\gev^2$. In every pair of columns the half perimeter comes first. The two blocks use G and $\ga$ with $B_0$, respectively. The width and $5\%$ separation are in fm, the mass rms error in MeV and the asymmetries at $d=0.20$ fm in percent. Only the last four columns include the spinor overlap of Sec.~\ref{sec:spinorpins}.}
\label{tab:srgeom}
\begin{ruledtabular}
\small
\setlength{\tabcolsep}{4pt}
\begin{tabular}{lrrrrrrrrrrrrr}
 & & \multicolumn{2}{c}{rms} & \multicolumn{2}{c}{$\df$} & \multicolumn{2}{c}{$A(0.20)$} & \multicolumn{2}{c}{$R_A$} & \multicolumn{2}{c}{$A(0.20)$, spinor} & \multicolumn{2}{c}{$R_A$, spinor}\\
Fit & $w$ & $\Delta$ & $Y$ & $\Delta$ & $Y$ & $\Delta$ & $Y$ & $\Delta$ & $Y$ & $\Delta$ & $Y$ & $\Delta$ & $Y$ \\ \hline
G & 0.025 & 25.80 & 30.40 & 0.1017 & 0.0927 & 2.112 & 3.616 & 3.973 & 3.403 & 2.330 & 3.836 & 3.976 & 3.440\\
 & 0.050 & 26.46 & 30.16 & 0.1283 & 0.1206 & 2.123 & 3.332 & 4.104 & 3.615 & 2.339 & 3.541 & 4.112 & 3.655\\
 & 0.100 & 28.03 & 29.92 & 0.1627 & 0.1577 & 2.038 & 2.683 & 4.446 & 4.110 & 2.232 & 2.867 & 4.461 & 4.149\\
\hline
$\ga+B_0$ & 0.025 & 20.74 & 20.74 & 0.1317 & 0.1350 & 1.961 & 3.694 & 3.922 & 3.187 & 2.155 & 3.922 & 3.921 & 3.210\\
 & 0.050 & 21.95 & 22.04 & 0.1568 & 0.1618 & 1.958 & 3.504 & 4.026 & 3.314 & 2.151 & 3.720 & 4.028 & 3.340\\
 & 0.100 & 24.58 & 24.75 & 0.1915 & 0.1975 & 1.872 & 3.033 & 4.292 & 3.597 & 2.048 & 3.220 & 4.299 & 3.627\\
\end{tabular}
\end{ruledtabular}
\end{table*}

The change in $\df$ even reverses sign between the two blocks of Table~\ref{tab:srgeom}. In each row the string gives a larger directional asymmetry and a smaller doubling factor, for either current. But $R_A$ is sensitive to $w$. With G at 0.10 fm both doubling factors exceed four, and $L$ for $Y$ goes from $+0.0139$ to $-0.0074~\fm^{-1}$ between the two baselines. In the second block the 44-state errors agree within 0.18 MeV at each width, yet the excluded $\X$ and $\Om$ masses are too high by 62--76 and 71--80 MeV. Thus the similar errors of the two geometries in that block coexist with a poor description of the spectrum.

We discretize the light radial Laplacian in each even partial wave with the finite elements of Appendix~\ref{app:dvr}. On reduced radial waves the positive operator is $K_\ell=-\partial_y^2+\ell(\ell+1)/y^2$. We apply $\sqrt{m^2+K_\ell}-m$ by spectral decomposition, then add the angular potential matrix. The box defines a spectral square root, so it must grow as the resolution increases. We use radii 6, 9 and 12 fm, degrees 7, 9 and 11, and $\ell_{\max}=16,28,40$, respectively. Across all twelve fits the last two grids agree within $5\times10^{-7}$ in $R_A$ for both currents. For the scalar density we repeat the calculation with shifted Gaussians in infinite space, integrating the excess string length over the primitive products. The differences are below $4\times10^{-9}$ in $A$ and $10^{-7}$ in $R_A$. Scanning from 0 to 0.225 fm in 0.005 fm steps gives a monotone loss and brackets each reported crossing. The shifted basis also reproduces $\Delta=0.05$ at these separations to within $2\times10^{-9}$. These numerical checks apply at positive $w$.
\section{Published profiles and current insertions}\label{app:public}
\subsection{A wave function at nonzero separation}
At $d=4a=0.336(4)$ fm Ref.~\cite{Najjar} displays three Coulomb-gauge wave functions in Fig.~5. The prescription cited there constructs linear combinations of trial functions with variational eigenvectors~\cite{Ehmann}. This distinction matters even for a comparison of shapes. We extracted the corner coordinates of all 256 four-sided cells in each panel of the arXiv PDF. Combining corners shared by adjacent cells gives $17^2$ vertices per state. For integer indices $-8\le i,j\le8$ the horizontal coordinate is a linear function of the two indices plus a constant. The vertical coordinate is the sum of a tilted plane and the height. Averaging over both reflections removes the two slopes. Taking the difference under $i\leftrightarrow j$ then removes the constant offset. In each panel the maximum absolute difference is half a plotting increment. The cell colors are exactly invariant under both reflections and interchange.

We next tested whether the smearing kernels alone could reproduce the plotted heights. On a periodic $16^3$ grid define the free smearing kernels
\begin{equation}
 W_s(\mathbf n)=\frac{1}{16^3}\sum_{\mathbf k}e^{i\mathbf k\cdot\mathbf n}
 \left(\frac{1+2\omega\sum_i\cos k_i}{1+6\omega}\right)^s ,
 \label{eq:smearing}
\end{equation}
where $k_i=2\pi j_i/16$ for $0\le j_i<16$. A search over a common $\omega$ and three integer iteration counts gives a solution at $\omega=0.30$ and $s=4,36,100$. We hold these choices fixed and fit each panel separately. We vary the three coefficients of $\sum_s b_s W_s(i,j,0)$ and the three coefficients of the tilted plane to minimize the largest absolute residual. We normalize heights using the vertical ticks. Table~\ref{tab:vertices} shows one reconstruction. All 867 vertices agree within rounding, using one common set of kernels. Fitting only the two coordinate axes after fixing that set predicts the remaining heights within 1.10 plotting increments. The kernels were selected using all three panels, so this last check tests the coefficients only.

\begin{table}[!htbp]
\caption{Reconstruction of Fig.~5 of Ref.~\cite{Najjar}. The last column is the maximum discrepancy divided by the spacing of successive allowed PDF coordinates. One spacing in plotted amplitude is $8.59\times10^{-5}$ in the first panel and $2.39\times10^{-4}$ in the other two.}
\label{tab:vertices}
\begin{ruledtabular}
\begin{tabular}{lrrrr}
State &$b_4$&$b_{36}$&$b_{100}$&Max.\\\hline
Ground &1.2868&14.3870&28.3254&0.493\\
First &5.3159&7.8983&$-36.6906$&0.491\\
Second &6.2524&$-44.8935$&52.0970&0.496
\end{tabular}
\end{ruledtabular}
\end{table}

The squared norms of these three-dimensional extensions differ from unity by less than 0.001. For the first, the rms radius is $4.28a$ using all shortest images, or $4.13a$ on omitting sites with a component at the half-period. The latter is close to the $4.1a$ quoted in Ref.~\cite{Najjar}. A single slice cannot determine the authors' radial cutoff or a unique three-dimensional profile. In particular, every kernel in Eq.~(\ref{eq:smearing}) is invariant under interchange of axes. This symmetry holds even if the variational coefficients depend strongly on the geometry. The precision of the reconstruction therefore sets no bound on the anisotropy of a current insertion.

\subsection{An induced charge around two sources}
Ref.~\cite{Hubner} measured a spatially resolved quark-number insertion with two static sources. The observable is a thermal strange loop correlated with two traced Polyakov lines. The color average, the flavor contraction and the thermal trace differ from Eq.~(\ref{eq:pinlat}). See also the integrated screening observable of Ref.~\cite{Doring}. Denote the plotted correlator by $H=T_{\rm th}^{-3}\langle n_q^s C_{QQ}\rangle$, with $C_{QQ}$ the product of the two traced Polyakov lines. There is no division by $\langle C_{QQ}\rangle$. Use coordinates in lattice units about the midpoint, $x$ along the pair. At $T_{\rm th}/T_c=0.905$ on $16^3\times4$, we recover $H(1.5,0)=0.00553$ and $-0.00865$ at $s=d/a=1$ and 5 from Fig.~6. The error bars read from the figure have half-widths 0.00113 and 0.00123. Both points are one spacing from the nearest pin. They are outside and inside the segment, respectively.

\begin{table}[!htbp]
\caption{Sensitivity to a published point-source profile. Only $F_B(0.50~\gev^2)$ is matched. Columns in each pair give half-perimeter and junction results in that order, using $\pa$ with $B_0$. The last four columns are model outputs.}
\label{tab:shapeanchor}
\begin{ruledtabular}
\begin{tabular}{ccrrrr}
$\kappa_{\rm val}$&$F_B$&\multicolumn{2}{c}{$d_{5\%}$ (fm)}&\multicolumn{2}{c}{$100A(0.20~\fm)$}\\\hline
0.1357&0.5813&0.361&0.406&1.32&4.76\\
0.1367&0.5644&0.364&0.410&1.31&4.91\\
0.1374&0.5521&0.367&0.414&1.30&5.03\\
0.1382&0.5268&0.372&0.422&1.29&5.28
\end{tabular}
\end{ruledtabular}
\end{table}

\subsection{Fixing a radial input at coincidence}\label{app:radiusdata}
The vector densities of Ref.~\cite{Becirevic} provide a control at $d=0$. We use the ground-state HYP-$2^2$ data of Appendix B with the scale convention of that paper, $r_0=0.467$ fm, and the four $r_0/a$ values in Ref.~\cite{CPscale}. The choice of $r_0$ is specific to that comparison. Summing on $[-12,11]^3$ up to $\mathbf n^2\le144$ includes 7150 sites. We reproduce all four tabulated bare charges and four second moments to rounding. For multiplicities $g_n$, site densities $f_n$ and $r_n=a\sqrt n$, define
\begin{equation}
 F_B(t)=\frac{\sum_n g_n f_n j_0(\sqrt{t}\,r_n)}
                   {\sum_n g_n f_n}.
\end{equation}
Here $\sqrt t$ and $r_n$ are in reciprocal units. At $\kappa_{\rm val}=0.1374$ ($m_{\rm PS}=0.761(4)$ GeV) this gives $F_B=0.5521$ at $t=0.50~\gev^2$. Propagating the individual errors by summing absolute derivatives times errors gives a linearized upper bound of 0.0094 on the statistical standard deviation for any correlations. The scale error from $r_0/a$ contributes 0.0020 separately. These estimates omit cutoff, fit and tail systematics.

For this diagnostic only, change the light kinetic mass in the pinned problem until its $d=0$ transform equals $F_B$ at this one momentum. Sample the model density on exactly the same shells before normalizing. Hold the fitted forces fixed. With the resulting mass, evaluate both the numerator and the denominator of Eq.~(\ref{eq:staticR}) in the infinite-volume model. This introduces a probe mass for a different ensemble and leaves the 44-state fits unchanged. At $\kappa_{\rm val}=0.1374$ the resulting masses in the $\pa+B_0$ pair and junction calculations are 0.426 and 0.425 GeV and both infinite-volume reference transforms round to 0.5504. At $t=0.25,0.75,1.00~\gev^2$ both sampled shapes give 0.739, 0.418, 0.320 compared with 0.735, 0.423, 0.331 from the table. All these momenta use the same underlying radial measurements.

Table~\ref{tab:shapeanchor} shows that the two responses remain distinct after this adjustment. Cutting both sums at $10a$ instead of $12a$ at $\kappa_{\rm val}=0.1374$ gives $F_B=0.5676$ and distances 0.365 and 0.412 fm. With the $\ga+B_0$ forces and the full window they are 0.367 and 0.415 fm. Matching one scalar matrix element supplies no information about the dependence of the force on $d$.

\subsection{A check using three static sources}\label{app:connected}
The light density and the potential between three static quarks involve different external states. A flavor-independent spatial force predicts both. We ask what the static energies alone can tell us about the geometry of that force. For this test we set the overall scale by the static meson tension on the lattice. The effective tensions obtained from the 44 masses are specific to the constituent Hamiltonians. We do not use the lattice contrast to select those fits.

In lattice units let $T_{ijk}$ be the ground-state energy for sources at $i\hat x,j\hat y,k\hat z$. For $0<l<h$ define
\begin{equation}
 \mathcal N_{lh}=T_{hhh}-3T_{lhh}+3T_{llh}-T_{lll}.
 \label{eq:null3}
\end{equation}
After cubic averaging, this expression takes one first difference in each of the three source positions. A term involving only two sources cancels when we take the difference in the third position. This cancels any additive constant and any sum of pair functions, even a lattice Coulomb potential. Before averaging we can use the full eight-term formula. This test uses only three-source energies and requires no separate measurement of the meson potential for subtraction~\cite{YKoma}.

All angles here are acute. For $Y$ the length in units of the lattice spacing at $(l,l,h)$ is $(\sqrt3\, l+\sqrt{l^2+2h^2})/\sqrt2$. Consequently
\begin{align}
 \frac{\mathcal N_{lh}^{Y}}{\sigma a^2}
 &=\frac{h-l}{\sqrt2}\left(\frac{3(h+l)}{b_1+b_2}-\sqrt3\right)<0,
 \nonumber\\
 b_1^2&=l^2+2h^2,\qquad b_2^2=h^2+2l^2 .
\end{align}
The inequality follows by adding the vectors $(l,\sqrt2 h)$ and $(h,\sqrt2 l)$. The two norms sum to more than the norm of the sum. The sign holds for a positive tension with any accompanying pair terms. A nonzero result need not come from a minimal tree. Genuine three-body terms occur at next-to-next-to-leading order in the perturbative static potential~\cite{YNNLO}. Flux fluctuations can generate geometry-dependent inverse-length corrections~\cite{YString}.

We form Eq.~(\ref{eq:null3}) from the ground-state columns of Tables II--IV of Ref.~\cite{YTaka04}. These are quenched calculations on $16^3\times32$ lattices with 200 and 149 configurations at $\beta=5.8,6.0$. The common windows are $(l,h)=(1,2),(1,4),(2,4),(3,4)$. We chose $(1,4)$ because it has the largest absolute tree coefficient, $0.48818$. This choice uses geometry alone. For the centered force this coefficient falls to $0.03628$, even though the two forces have identical linear angular responses at fixed couplings.

\begin{table}[!tb]
\caption{Dimensionless three-static-source contrast $\mathcal N_{14}$. The next two rows propagate the marginal errors on the four energies assuming independence or maximizing the standard deviation over correlations. The last rows use the off-axis meson tensions with lattice Coulomb term in Table 2 of Ref.~\cite{YTaka}.}
\label{tab:null3}
\begin{ruledtabular}
\begin{tabular}{lrr}
 & $\beta=5.8$ & $\beta=6.0$\\\hline
$\mathcal N_{14}$ from Ref.~\cite{YTaka04}&$-0.01310$&$-0.00010$\\
Independent &0.00792&0.00532\\
Maximum &0.01360&0.00900\\
$\sigma a^2$&0.1018(11)&0.0497(5)\\
Pair&0&0\\
$Y$&$-0.04970$&$-0.02426$\\
$Y_{\rm c}$&$-0.00369$&$-0.00180$\\
\end{tabular}
\end{ruledtabular}
\end{table}

The two central values in Table~\ref{tab:null3} lie closer to zero than to the unswitched tree at the meson tension. For coefficients $w_i$ and marginal errors $u_i$, the standard deviation is bounded above by $\sum_i |w_i|u_i$ by the triangle inequality. Neither error prescription includes cutoff or scale uncertainties. The rounding of the four energies alone permits shifts up to $0.0004$ in $\mathcal N_{14}$. The shortest side is only $\sqrt2 a$, with $a\simeq0.15,0.10$ fm on the two lattices. The same indices therefore sample different physical sizes. For example, at $\beta=6.0$ the longer window $(2,6)$ gives $+0.0055$ with an upper bound of $0.0217$ on the statistical error, against $-0.0237$ for the tree. The comparison cannot establish a significant effect in the continuum limit or determine $A(d)$. A correlated calculation at fixed physical lengths could test whether pair terms add up to the full potential before we compare densities at nonzero $d$.
\section{Reproducing the fixed-source measurement}\label{app:gauge}
\subsection{Gauge fields and propagators}
Use the Wilson plaquette action and periodic gauge links. A cycle consists of a Cabibbo--Marinari sweep with a heat bath in each of three embedded SU(2) subgroups~\cite{Cabibbo,Kennedy}, followed by two microcanonical sweeps. For a given subgroup let $X$ be the link times the adjoint of the staple sum, and $s$ the norm of $(X^*_{11}+X_{22},X^*_{21}-X_{12})$ in that block. The real part $z$ of the aligned SU(2) element has density proportional to $\sqrt{1-z^2}\exp(\beta s z/3)$. Subgroup reflections use the square of the aligning rotation. We restore unitarity after the three subgroup updates. In each group of four streams two start from unit links and two from products of random subgroup rotations. We discard 100 cycles and measure every fifth cycle except in the later window of Appendix~\ref{app:finer}. The public configurations undergo no updates. As an external check, on $8^4$ at $\beta=5.70$ we obtain a mean plaquette of $0.54912(17)$ from four streams of 500 cycles after equilibration (blocks of 50 cycles), compared with $0.549123(56)$ in Ref.~\cite{Lucini}. The largest change in this average over a pair of reflection sweeps is below $6\times10^{-14}$ on any of these configurations.

Table~\ref{tab:sets} summarizes the ensembles with a propagating probe. The three-distance run is described in Appendix~\ref{app:finer}. The original and time-scan ensembles have $N_t=16$ and $\beta=5.70$. The $16^3$ and $18^3$ volumes have $N_t=24$ with $\beta=6.05$ and 5.95980319, respectively. The stream length counts measured fields after the initial discard. The last row lists the two analysis windows separately. Each stream has its own random seed. For the finer spacing we use the interpolation for $\ln(a/r_0)$ in Ref.~\cite{Necco}. With the same scale convention as at $\beta=5.70$ this gives $a=0.08558$ fm. The quoted matches of physical lengths refer to these central scales.

Use antiperiodic time and periodic space for the unimproved Wilson valence propagator,
\begin{align}
 M_{xy}={}&\delta_{xy}-\kappa_{\rm v}\sum_\mu\big[
 (1-\gamma_\mu)U_\mu(x)\delta_{x+\hat\mu,y}\nonumber\\
 &\hspace{13mm}+(1+\gamma_\mu)U^\dagger_\mu(x-\hat\mu)
 \delta_{x-\hat\mu,y}\big].
\end{align}
Links entering $M$ are thin. At both ends transport the static quarks along straight spatial paths. For the face diagonal average both shortest paths. Project the midpoint quark onto the upper two components in a basis with $\gamma_4={\rm diag}(1,1,-1,-1)$. Apply eight iterations of Eq.~(\ref{eq:smearing}) with covariant displacements, $\omega=0.18$ and the actual box size, unless indicated otherwise. Both the spatial paths and these displacements use four spatial APE iterations with weight $1/2$ on the average of the four staples. In every projection use the unitary polar factor and remove one third of its principal determinant phase. This convention also applies to the nested hypercubic links. It differs from the approximate projection of Ref.~\cite{Della}. The thin and smeared temporal links specify different static actions at nonzero $a$.

If $L_+,L_-$ are the static transporters between junctions, the color matrix contracted element by element with the light line is
\begin{equation}
 B_{ij}=\tfrac12\epsilon_{ikl}\epsilon_{jmn}
             (L_+)_{km}(L_-)_{ln}.
\end{equation}
\begin{table}[!t]
\caption{New quenched measurements. $n$ is the number of spatial sites on each axis and $s$ the number of smearing steps. The axial test uses M, X and Z. Both plane tests use their primed counterparts. The full match adds U$'$ to the primed triplet. The two time scans, finer primed run and near-target run use the four primed actions. The last two rows use M$'$, HYP1 and HYP2. Remaining rows use thin, HYP1 and HYP2. Rows with the same parameters use separate streams.}
\label{tab:sets}
\begin{ruledtabular}
\begin{tabular}{lrrrr}
Purpose & Streams $\times$ length & $n$ & $\kappa_{\rm v}$ & $s$\\\hline
Exploration &$4\times160$ & 8 & 0.150 & 8\\
Validation &$4\times200$ & 8 & 0.150 & 8\\
Repeat &$8\times80$ & 8 & 0.150 & 8\\
Axial test &$4\times160$ & 8 & 0.150 & 8\\
Plane test &$4\times240$ & 8 & 0.150 & 8\\
Plane repeat &$4\times100$ & 8 & 0.150 & 8\\
Full match &$4\times100$ & 8 & 0.150 & 8\\
Larger box &$4\times120$ &10 & 0.150 & 8\\
Source &$4\times80$ &8 & 0.150 &16\\
Valence mass &$4\times100$ &8 & 0.160 &8\\
Spacing &$4\times30$ &16 & 0.150 &32\\
Spacing repeat &$4\times20$ &16 & 0.150 &32\\
Time scan &$4\times240$ &8&0.150&8\\
Time repeat &$4\times480$ &8&0.150&8\\
Finer, primed &$4\times40$ &16&0.150&32\\
Near target &$4\times30$ &18&0.150&24\\
Cube signs &$4\times20$ &18&0.150&24\\
Three distances &$4\times(8+4)$ &36&0.1473&96
\end{tabular}
\end{ruledtabular}
\end{table}

Take the real part and the mean over the two source spins. Use one random spatial origin per field and a random offset $t_0$. On the original coarse lattices the source times are $t_0+(0,2,4)a$ and sink times $t_0+(5,7,9)a$ modulo the period. The numbers of pairs at $T/a=1,3,5,7,9$ are $1,2,3,2,1$. On the $16^3$ lattice use one source at $t_0$ and sinks at $t_0+(6,10)a$. The spacing repeat has only the first sink. Include the valence boundary sign for origins that wrap. Invert the even--odd preconditioned matrix on six projected sources at each end by stabilized biconjugate gradients. Use $\gamma_5$ hermiticity and the opposite spin projection for the sink solves. We check the relative residual in the full equation with target $10^{-10}$, grouping the six columns at each end except on the $36^3$ lattice where we group four columns by source color.

In the new $8^3$ time scan use $t_0+(0,1,2)a$ and $t_0+(5,6,7)a$ instead, producing $1,2,3,2,1$ pairs at $T/a=3,4,5,6,7$. In the $18^3$ study use one source at $t_0$ and sinks at $t_0+(5,9)a$. The separate sign check uses only the first sink. All pairs at a given $T$ enter the field average. All actions within an ensemble share these origins. Wuppertal iteration counts are 8, 32 and 24 for the time, fine and target runs.

Writing $G=M^{-1}$, insert $GJG$ with the conserved current~\cite{Gerardin}
\begin{align}
 J_4(x+\hat4/2)=\kappa_{\rm v}\big[&
 \bar q_{x+\hat4}(1+\gamma_4)U_4^\dagger(x)q_x\nonumber\\
 &-\bar q_x(1-\gamma_4)U_4(x)q_{x+\hat4}\big].
 \label{eq:currentlink}
\end{align}
For odd $T/a$ the link spans the temporal midpoint. For even $T/a$ we average the two links that meet there. For the local comparison we average $\bar q\gamma_4 q$ at both ends and divide by its own spatial sum. At even separations the three local time slices then carry weights $1/4,1/2,1/4$. The overall renormalization cancels. Current improvement terms can survive. The integrated Ward identity on a periodic gauge field is
\begin{equation}
 \sum_{\by}\big[G_{3\rm pt}(\by,\tau_{\rm in})-G_{3\rm pt}(\by,\tau_{\rm out})\big]=G_{2\rm pt} .
\end{equation}
We test it before color contraction using the matrix norm, with the outside link starting two time slices before the source. We normalize by the inside sum. At $5a$ and $d=2a$ on the validation sample the ratios of the outside to inside sums are $0.000054(33)$ and $0.000034(31)$ for HYP1 and HYP2. At nonzero momenta paths that wind around the time direction can still contribute. In particular $T/a=9$ on $N_t=16$ is a diagnostic only. We also check $B=L^*$ at coincidence. At coincidence the axial difference vanishes by construction when we average over the three axes.

\subsection{Independent controls}
At $\kappa_{\rm v}=0.109$ on a free $8^3\times16$ lattice, explicit momentum inversion including half-integer temporal modes agrees for the two-point function, the two integrated insertions, the two axial harmonics and the first three ray values to $2.1\times10^{-10}$ in units of $G_{2\rm pt}$. Local gauge rotations of a nontrivial field change the unnormalized projected correlators by less than $10^{-13}$. On a separate $4^3\times8$ random field an independent sparse Wilson inversion uses another gamma basis, no even--odd decomposition and a current across the temporal boundary. For the thin action, HYP1 and HYP2 with pins along $z$, all 64 conserved-current site values agree to $3.2\times10^{-11}$ in relative maximum norm. For $U_4\to e^{i\theta w}U_4$ on the valence links alone, $G_{3\rm pt}[w]=i\partial_\theta G_{2\rm pt}(\theta)|_0$ before taking the real part. The weight $\cos Qz-(\cos Qx+\cos Qy)/2$ gives the unnormalized numerator of $-D_1$. Extrapolating centered differences with phase steps 0.01 and 0.005 gives relative differences below $1.6\times10^{-10}$ for nine tests, including a random weight. We also check even $T/a=6,10$ with one midpoint link crossing the temporal boundary at $6a$ on a random $6^3\times24$ lattice. The relative errors in the full conserved and local maps compared to sparse inversion are below $10^{-9}$ and $2.4\times10^{-9}$, respectively. These comparisons test the measurement at fixed links.

\subsection{Public gauge fields}
From Ref.~\cite{Knuettel} we use the four example fields distributed with Ref.~\cite{Pfahler}, see also Ref.~\cite{PfahlerProc}. They come from a quenched $8^3\times16$ Wilson ensemble at $\beta=6.00$. We read the complex link arrays in $(\mu,x,y,z,t)$ order, check the group constraints and verify each plaquette independently before measuring. We use $\kappa_{\rm v}=0.150$ and eight spatial and temporal origins per field, with the same source and time pairs at each origin. Table~\ref{tab:publicfields} gives ratios of the accumulated correlators on each field. The four were selected by topological charge. Origin averaging cannot turn them into an unbiased ensemble. The physical volume and momentum also differ from those of the main runs.

\begin{table}[!t]
\caption{Direct measurements on four public gauge fields. The labels are the configuration numbers, with the corresponding file indices in parentheses. Entries are percentages for the conserved current at $d=2a$, $T=5a$, $Qa=\pi/4$. Each column pair gives HYP1 and HYP2. No average over fields is implied.}
\label{tab:publicfields}
\begin{ruledtabular}
\begin{tabular}{lcrrrr}
Field & Plaquette &\multicolumn{2}{c}{$100 A$}&\multicolumn{2}{c}{$100 K$}\\\hline
1200 (0)&0.592286&2.74&1.66&0.48&0.60\\
2200 (1)&0.596737&3.74&0.52&0.99&0.17\\
2350 (2)&0.590064&4.19&0.35&1.41&0.25\\
4724 (3)&0.593044&3.59&1.27&0.99&0.66
\end{tabular}
\end{ruledtabular}
\end{table}

\subsection{Volume dependence of the sign prediction}\label{app:signproof}
The signs in Eq.~(\ref{eq:Bh}) for HYP1, HYP2, X and Z hold for all $N\ge8$ at fixed $d/a=2$. This result applies only to the tree-level kernel. To prove it, set $u=(c_x+c_y+c_z)/3$. The summand after symmetrization is $(c_z-c_x)^2 h/[12(1-u)]$ and is set to zero at the origin. Replace $1/(1-u)$ by $\sum_{k=0}^{23}u^k$. The new summand has trigonometric degree at most 26 in each component. Its discrete mean therefore equals the infinite-volume integral whenever $N\ge27$. Since $|h|\le1$ and $(c_z-c_x)^2\le 6(1-u)$, the error of this replacement is at most
\begin{equation}
 \tfrac12\ave{u^{24}}=
 \frac{24!}{2\cdot 6^{24}}\sum_{i+j+k=12}
 \frac{1}{(i!j!k!)^2}<0.002721 .
\end{equation}
The identity counts terms with zero total displacement. The four polynomial means in order are $0.02076$, $-0.01030$, $0.01028$, $-0.01325$. For $8\le N\le26$ direct summation gives the same signs and $|B_h|>0.0101$. Increasing the volume alone cannot resolve this ambiguity in the first shell.

For the plane-matched family we asked how large the two opposite-sign responses could be on $8^3$. We derived this bound after choosing the actions in Eq.~(\ref{eq:planes}). The allowed $w$ form a probability simplex. With $\epsilon\ge0$ the two weight vectors must be
\begin{align}
 w_+&=\epsilon(1,0,3,0)+(1-4\epsilon)r,\nonumber\\
 w_-&=\epsilon(0,3,0,1)+(1-4\epsilon)r ,
\end{align}
with $r$ in the same simplex and $0\le\epsilon\le1/4$. Let $b_j$ denote the value of $B$ for unit weight on shell $j$. In order of increasing $j$ these are 0.092701, 0.009368, $-0.013147$, $-0.007261$. Set $u=b_0+3b_2$, $v=3b_1+b_3$ and $m=b_2=\min_j b_j$. Then
\begin{align}
 \min(B_+,-B_-)&\le\epsilon(u-v)/2,\nonumber\\
 \min(B_+,-B_-)&\le-\epsilon v-(1-4\epsilon)m .
\end{align}
The first bound uses half the difference, and the second maximizes $-B_-$. The lines intersect at $\epsilon=-2m/(u+v-8m)=0.146663$. With $r$ concentrated on shell 2 both bounds are saturated. This gives the global maximum 0.002377. The fixed choice 0.15 attains 90 percent of it. The bound concerns one tree propagator and places no bound on the valence response.

\subsection{Control with a third static line}\label{app:triplet}
Use four new streams of 80 fields at $\beta=5.70$ on $8^3\times16$, with the same update schedule. Pick 128 space-time origins with replacement on each field. Both pins are one link from the midpoint. A third line with thin temporal links is at distance $ja$ from the midpoint. Join all lines to that midpoint at both ends by straight spatial arms with the same four APE steps. Contract with $\epsilon\epsilon/6$, take the real part and average over six axial or twelve transverse choices including signs and orientations. We check the free value, gauge invariance and, when two thin paths coincide, reduction to a normalized two-line trace. For a smeared and a thin line, spatial coincidence does not imply equality of the paths in color space.

In the singlet the color factor for each pair is $-2/3$. The interaction of the two pins is common to both choices of the third line. For the remaining two pairs the large-time one-gluon contribution to the difference of transverse and axial energies in lattice units is $2(2/3)g_0^2 B_h(j)$. This fixes the sign and normalization in
\begin{equation}
 B_{\rm eff}(j,n)=\frac{L_j(n)}{4g_0^2/3},\qquad g_0^2=6/\beta .
\end{equation}
We form the ratios after averaging over fields. The leading coefficient at finite $n$ need not equal $B_h(j)$. Time endpoints and the early propagation of the flux contribute. Only the cancellation in Eq.~(\ref{eq:weaknull}) is independent of these effects at this order. We do not extract a potential from the short intervals in Table~\ref{tab:triplet}.

\begin{table*}[!t]
\caption{Three-static control. All entries have been multiplied by $10^3$. The tree column gives the asymptotic one-gluon coefficient $B_h(j)$. Numbered columns give $B_{\rm eff}(j,n)$ over intervals $n\to n+1$ in lattice units. The two radii use identical fields and origins. The last row in each group gives Eq.~(\ref{eq:nullhyp}). We recomputed the $j=1$ loops on the same fields to include U$'$ and checked the original nine results. We omit estimates with nonpositive loop means in any jackknife sample or signal to error ratio at most three for any input loop.}
\label{tab:triplet}
\begin{ruledtabular}
\begin{tabular}{rlrrrrrr}
$j$&Action&Tree&1&2&3&4&5\\\hline
1&thin&$92.70$&$205.1(18)$&$201.0(55)$&$197.1(137)$&$228.4(416)$&$135.1(1059)$\\
1&HYP1&$20.86$&$64.3(4)$&$62.3(9)$&$64.6(16)$&$65.2(27)$&$60.0(69)$\\
1&HYP2&$-10.20$&$-30.1(3)$&$-30.4(8)$&$-33.6(18)$&$-32.4(29)$&$-24.9(61)$\\
1&M&$0.09$&$-3.8(3)$&$-5.0(7)$&$-7.2(15)$&$-5.6(27)$&$-2.3(51)$\\
1&X&$10.38$&$23.0(3)$&$21.0(7)$&$19.7(13)$&$21.6(26)$&$20.2(50)$\\
1&Z&$-13.15$&$-24.5(4)$&$-25.1(10)$&$-26.3(18)$&$-25.1(33)$&$-16.2(66)$\\
1&M$'$&$0.30$&$14.1(3)$&$13.1(8)$&$13.9(15)$&$14.0(22)$&$15.9(58)$\\
1&X$'$&$2.73$&$16.5(3)$&$14.9(9)$&$15.7(14)$&$15.2(27)$&$18.4(61)$\\
1&Z$'$&$-2.13$&$14.5(3)$&$14.1(9)$&$14.7(17)$&$15.0(23)$&$15.0(61)$\\
1&U$'$&$0.30$&$15.7(3)$&$14.6(9)$&$15.5(15)$&$15.4(23)$&$17.5(59)$\\
1&$\mathrm X-\mathrm Z$&$23.52$&$47.5(4)$&$46.1(7)$&$45.9(13)$&$46.7(20)$&$36.4(47)$\\
1&$\mathrm X'-\mathrm Z'$&$4.86$&$2.0(3)$&$0.8(5)$&$1.0(8)$&$0.3(19)$&$3.4(41)$\\
1&$\mathrm U'-\mathrm M'$&$0.00$&$1.60(3)$&$1.51(7)$&$1.6(1)$&$1.4(3)$&$1.6(7)$\\
1&$\mathcal H$&$0.00$&$2.75(8)$&$2.8(2)$&$2.6(3)$&$2.2(6)$&$1.5(17)$\\
\hline
2&X$'$&$7.64$&$49.4(6)$&$46.8(19)$&$54.6(39)$&$46.3(88)$&$22.2(174)$\\
2&Z$'$&$11.84$&$62.5(7)$&$59.8(16)$&$69.4(35)$&$56.2(76)$&$49.2(175)$\\
2&M$'$&$9.74$&$56.1(6)$&$53.6(17)$&$61.6(36)$&$52.7(75)$&$37.8(165)$\\
2&$\mathrm X'-\mathrm Z'$&$-4.20$&$-13.1(4)$&$-13.0(10)$&$-14.8(24)$&$-9.9(58)$&$-27.0(105)$\\
2&$\mathcal H$&$0.00$&$-0.2(1)$&$-0.5(4)$&$0.9(10)$&$-2.8(21)$&$-4.2(41)$\\
\end{tabular}
\end{ruledtabular}
\end{table*}

\paragraph{One-gluon control at the measured times.}\label{app:finitetree}
Work in lattice units with periodic momenta $k_\mu$ on
$V_4=N^3N_t$ sites. Put $p_\mu=2\sin(k_\mu/2)$,
$q^2=\sum_{i=1}^3 p_i^2$, and $p^2=q^2+p_4^2$.
Use the full temporal row $h=(h_{4\mu})$ in the convention
of Eq.~(\ref{eq:hrow}). To compute it recursively, start
with unit rows $e_\mu$ at the innermost input. For an update
of direction $\mu$ with coefficient $\alpha_\ell$, add to
$(1-\alpha_\ell)e_\mu$ the mean over allowed staple
directions $\nu$ of
\begin{equation}
 \alpha_\ell\bigl[\cos k_\nu\,V_\mu^{(\nu)}
          +\tfrac12 p_\mu p_\nu V_\nu^{(\mu)}\bigr].
\end{equation}
Each $V$ is the next inner row with the indicated additional
direction excluded. The two terms come from the displaced
parallel link and the two sides of the staple. The result
agrees with the momentum-space vertex of Ref.~\cite{LS}.

For the spatial arms the four APE iterations give
$A=P+(1-q^2/8)^4(I-P)$, where $P_{il}=p_i p_l/q^2$
in the spatial subspace. Use $A=I$ for $q=0$ and append
$A_{i4}=0$. For a path displaced by $\pm r$ along $i$,
the linearized current averaged over the two signs is
$S_n J_i(r,h)$, up to a common orientation sign, with
\begin{align}
 S_n &=\sum_{\ell=0}^{n-1}e^{ik_4(\ell+1/2)},\nonumber\\
 J_i(r,h)&=\cos(r k_i)h
   +p_4 A_i\sum_{\ell=0}^{r-1}\sin[(\ell+1/2)k_i] .
 \label{eq:finitepath}
\end{align}
Here $A_i$ denotes a row. The second term includes both
ends since $1-e^{ink_4}=-i p_4 S_n$. Write
$J=J_z(1,h)$ and $\delta J=J_z(j,e_4)-J_x(j,e_4)$.
The identity $p\cdot J_i(r,h)=p_4$ gives $p\cdot\delta J=0$.
The two-pin terms cancel in the orientation difference,
as do the self terms of the thin probe by cubic symmetry.
With the Wilson propagator in Feynman gauge, omitting
the constant mode, the tree value of $B_{\rm eff}$ is
\begin{equation}
 B^{(0)}(j,n)=\frac{1}{V_4}\sum_{k\ne0}
 \frac{|S_{n+1}|^2-|S_n|^2}{p^2}\,J\cdot\delta J .
 \label{eq:finiteB}
\end{equation}
The zero-frequency spatial kernel recovers Eq.~(\ref{eq:Bh})
at $j=1$. Equation~(\ref{eq:finiteB}) is affine in the
temporal row and obeys the midpoint cancellation at each $n$.

On $8^3\times16$ the pairs of values of $10^3B^{(0)}(1,n)$
at $n=2,3$ are $(2.779,2.746)$ for X$'$, $(-2.083,-2.116)$
for Z$'$ and $(0.348,0.315)$ for M$'$. At $j=2$ the
X$'$ minus Z$'$ difference is $-4.204$ in the same units
for both intervals. The predicted negative first-site sign
for Z$'$ thus survives the finite-time calculation. This
check applies to the three static lines alone.

\paragraph{Signs at finite time.}
For the matched difference $\delta'$ the signs can be proved
for even $N\ge4$ and integers $n\ge1$ with $2n+1\le N_t$.
Set $x=c_x$, $y=c_y$, $z=c_z$, $s=x+z$ and
$W=\epsilon(1-x)(1-y)(1-z)(z-x)^2/q^2$.
The modes with $q=0$ have $\delta J=0$. Set $W=0$ there.
For $q>0$ put $\cosh E=1+q^2/2$, $b=N_t/2$ and
\begin{equation}
 R=\frac{\sinh[(b-n-1/2)E]}{\sinh(bE)\cosh(E/2)},
 \qquad u=(1-q^2/8)^4 R .
\end{equation}
Indeed $|S_{n+1}|^2-|S_n|^2=\sum_{t=-n}^n e^{itk_4}$.
The frequency average of its product with $p_4^2/p^2$ equals
$2(G_n-G_{n+1})=R$, using the periodic propagator
$G_t=\cosh[(b-t)E]/[2\sinh E\sinh(bE)]$
for $0\le t\le N_t$. Substituting Eq.~(\ref{eq:hrow}),
using $p_i\delta'h_{4i}=-p_4\delta'h_{44}/3$ for each $i$
and interchanging $x,z$ in half the spatial sum gives
\begin{align}
 \delta' B^{(0)}(1,n)&=\tfrac12\ave{W(1-u)}>0,\nonumber\\
 \delta' B^{(0)}(2,n)&=\ave{W[s(1-u)-q^2u/6]}<0 .
 \label{eq:finitesigns}
\end{align}
Here $0\le u<1$. For the second sign, $R$ is nonincreasing
in $E$ since $t\coth t$ increases for $t>0$. Pair each
$s>0$ with $-s$ by the shift in Eq.~(\ref{eq:plane2}).
The positive member has smaller $q^2$. Its APE factor
is also at least as large, since $1-q^2/8=(1+y+s)/4$
and $1+y+s\ge |1+y-s|$, even if the partner has $q^2>8$.
Hence $u(s)\ge u(-s)$. The paired sum of $Ws$ was already
nonpositive in Eq.~(\ref{eq:plane2}), strictly so on some
pairs. Multiplying by $1-u$ preserves this sign, and the
remaining term is nonpositive. We verified both reduced sums
against Eq.~(\ref{eq:finiteB}) on $8^3\times16$ at $n=1$
through 5 within $2\times10^{-13}$.

\paragraph{Field amplitude test.}
We also checked Eq.~(\ref{eq:weaknull}) on a space- and time-dependent field on $6^3\times12$. Take the special-unitary projection of $1+eA_\mu(x)$ for traceless anti-Hermitian matrices drawn independently on all links, with $\kappa_{\rm v}=0.109$ and the same spatial smearing. Average each observable over amplitudes $e$ and $-e$ to remove odd terms. Between $e=0.02$ and 0.01, the powers $\log_2 |O(2e)/O(e)|$ for the endpoint difference $\delta'$ and the midpoint combination $\mathcal H$ are 2.001 and 4.000 for $C_1$ at $5a$, and 2.000 and 3.999 for $L_1(2)$. For the U$'$ minus M$'$ comparison the corresponding powers are 3.999 and 3.999 for the current and log ratio, respectively. This deterministic check uses the production inversion, link projection and color contraction. It tests the cancellation independently of any comparison of signs on the gauge ensembles.

\subsection{Finite-time Hamiltonian controls}\label{app:hproj}
In Eq.~(\ref{eq:finiteT}) we use the same finite-width spin-independent potentials as in the corresponding pinned problem. On the periodic box we use shortest images relative to the midpoint. In the refined calculation, preserve the unsquared source amplitudes on the original sites, represent them as point sources on the refined mesh, and apply the exponential before squaring. We use a Chebyshev expansion with scaled modified Bessel coefficients and check the coefficient sum to $3\times10^{-13}$. On the coarse mesh the kinetic energy is the sum of $k_i^2/(2m)$ with $k_i=2\sin(p_i h/2)/h$ for mesh spacing $h$. The fourth-order calculation replaces $k_i^2$ by $k_i^2(1+h^2 k_i^2/12)$.

As a volume control, expand the source and Hamiltonian in spherical Bessel modes in a Dirichlet sphere. Include real even waves with azimuthal indices $0,4,8,\ldots$ because the source is cubic. Increasing the radius from 4 to 5 fm, momentum cutoff from 10 to 14 GeV and maximum angular momentum from 16 to 20 changes $D_1$ and $K$ by less than $4\times10^{-6}$ at $T=5a$ for the $\pa,\ga$ comparisons at $d=2a$ on the first $8^3$ momentum. The ground-state crossing agrees with the independent pinned solution to the quoted precision. For the finite-time crossings we follow the branch from zero and refine the first five-percent loss with continuous pin positions. The largest change at the higher resolution is below $0.0001$ fm.

We also repeat the finite-time test with $16^3$ sites at $a=0.08558$ fm, the pins at $\pm2a$, 32 source iterations, and $T=10a$. The $K$ values for the $\pa+B_0$ pair and junction models are 0.01801 and 0.04448. The spherical losses at $t=0.50~\gev^2$ are 2.98 and 2.52 percent, compared with 2.86 and 2.40 percent after refining this mesh to $64^3$. The coefficient of $D_2$ at the first harmonic is held fixed across meshes.

For Eq.~(\ref{eq:errscore}) we assign equal weight to the two actions in each test and use three independent groups of blocks. Delete one block at a time from the reference ensemble, the larger box or the broader-source ensemble. In the reference group propagate the common change in each $F_0$ to both predictions with a centered derivative using its ten-field statistical error as the step. The difference between the mean of the two displaced predictions and the central prediction is below $10^{-5}$ for $D_{\rm av}, D_1, K$. In each test group change the measured correlators together. Add the three jackknife variances. This accounts for statistical correlations between the actions and between predictions sharing one calibration. It assigns no probability to the potential models or to Eq.~(\ref{eq:foldV}).

In the original test $D_{\rm in}$ is 0.00298 and 0.00396 for the $\pa+B_0$ pair and junction forces at $5a$ on the $8^3$ mesh. These are only 40 and 35 percent of $D_1-K$. Sensitivity to the mesh is larger in some observables. At $t=0.50~\gev^2$ and $d=2a$ the two spherical losses of 5.54 and 5.42 percent on this grid decrease to 2.86 and 2.40 percent on refinement at fixed $T$ and volume. Agreement of a coarse-grid loss with a five-percent criterion could be accidental.

\subsection{Reflection comparison for a pinned scalar probe}\label{app:reflect}
Write $p=d|z|$ at fixed light radius $r=|\by|$, so the heavy--light lengths are $b_\pm=(r^2+d^2/4\pm p)^{1/2}$. Each term of the pair potential is concave as a function of squared distance. For the attractive part this follows from
\begin{equation}
 -\frac{\operatorname{erf}(b/w)}b
 =-\frac2{\sqrt\pi}\int_0^{1/w}e^{-u^2 b^2}\,du .
\end{equation}
The sum decreases with $p$ by concavity. For $Y$ the interior formula following Eq.~(\ref{eq:tree}) decreases with $p$, as do the two boundary formulas $b_++b_-$ and $d+b_-$. The branches join continuously. Also $\ell_H^{-2}=d^{-2}+b_+^{-2}+b_-^{-2}$ increases. Hence $W(\ell_H)$ decreases for any nondecreasing switch in $\ell_H$. In the derivative of $(1-W)Y_\Delta+WY$ with $0\leq W\leq1$, the additional term $W'(p)(Y-Y_\Delta)$ is nonpositive by the triangle inequality. This applies also with the constant strength in Eq.~(\ref{eq:onset}) absorbed in $W$.

We can also check the centered control in Eq.~(\ref{eq:center}). With primes denoting $p$ derivatives and $v=b_+ b_-/(b_++b_-)^2\leq1/4$, the bound $d\leq b_++b_-$ gives
\begin{equation}
 \frac{-Y_\Delta'}{-\ell_H'}\geq
 \frac{(1-v)^3}{2(1-2v)}\geq\frac{27}{64}.
\end{equation}
At $p=0$ we use the limiting value of the ratio. On the interior branch $(-Y')/(-Y_\Delta')=\sqrt3(b_++b_-)/(Y\sin\phi)$ with $\phi$ the angle at the probe. This is at least $\sqrt3$. On either boundary branch the ratio is at least two. For $W=e^{-s^2/\ell_H^2}$ the derivative of the subtracted term $-c_H W\ell_H$ adds at most $2c_H(-\ell_H')/\sqrt e$, smaller than $-Y_\Delta'$. This covers the stated centered switch including $s=0$.

For the kinetic factor use reflection of the heat kernel~\cite{Reflection}. On a periodic cube we evaluate the potential at the image nearest the midpoint. Reflection symmetry gives reflecting boundary conditions on the outer faces of the positive octant. Subtracting the function with its two coordinates exchanged gives a difference that stays zero on $z=x$. The same argument holds for the nearest-neighbor spatial Laplacian because a single step cannot cross this plane without landing on it. A spectral square root of this kinetic operator preserves the comparison as a positive superposition of heat kernels~\cite{Subordination}. The product limit with a bounded core gives Eq.~(\ref{eq:order}) for $\rho_T\propto(e^{-\tau h}\Phi_i)(e^{-(T-\tau)h}\Phi_f)$, with two nonnegative cubically symmetric amplitudes. One may truncate an attractive Coulomb singularity from below and take a semibounded limit for integrated inequalities. We exclude unstable point Hamiltonians. The argument does not establish a sign for higher-order finite-difference stencils or spinor current kernels.

More generally any nonnegative weight invariant under coordinate permutations can multiply the density in Eq.~(\ref{eq:cubetest}). The difference of the two coordinate tails at each threshold $j$,
\begin{equation}
 P_j=\sum_{\by}\rho_T(\by)
 \big[\mathbf1_{|z|\geq ja}-\mathbf1_{|x|\geq ja}\big],
\end{equation}
is nonnegative. A nondecreasing function $b_i$ of the absolute integer coordinate gives $\langle b_{|z|/a}-b_{|x|/a}\rangle=\sum_{j=1}^{N/2}(b_j-b_{j-1})P_j$. This proves the sign for $K_+$ by using $b_j=g_+(\cos Qja)$ at the fundamental momentum. The argument does not require a sign at higher Fourier modes. We verified the site inequalities and both forms of the sums on the original nearest-neighbor model grids. For the boundary quadrature check a site on $k$ faces of the inner cube has weight $2^{-k}$, with unit weight at interior sites.
\subsection{Properties of the two-momentum weight}\label{app:window}
Equation~(5) of Ref.~\cite{BlumWindow} gives a related one-dimensional subtraction. With $\hat p=2\sin(p/2)$, $b(p,j)=(\cos pj-1)/\hat p^2+j^2/2$, one has $g(\cos pj)=\hat p^2[b(2p,j)-b(p,j)]$ at $p=Qa$. To separate the central cube from reweighting outside it, write the normalized site density in the order $(z,x,y)$ and average over reflections and the interchange of the transverse axes. At $d=2a$ the exact interior contribution is

\begin{align}
 D_{\rm in}=(1-u_0)\big[&
 2(\rho_{100}-\rho_{010})\nonumber\\
 &+4(\rho_{110}-\rho_{011})\big].
 \label{eq:Din}
\end{align}

The center and eight corners have zero weight in $D_1$. At fixed physical $d$ after refinement, choose $u_0=\cos(Qd/2)$ and set $g_+(u)=\max\{0,g(u)\}$. Then

\begin{equation}
 |K_+-K|\leq\frac{(1-u_0)^2}{4(1+u_0)}\sum_{\by}|\rho(\by)|.
 \label{eq:kplus}
\end{equation}
Here $K_+$ uses $g_+$ for each of the three directions. At the first momentum $|y_i|\le d/2$ implies $u_i\ge u_0$. The bound follows because $g_+-g$ lies between zero and the prefactor in Eq.~(\ref{eq:kplus}), so the difference of its longitudinal and mean transverse values has at most that magnitude. No positivity of the measured density is required. On the original lattice $K_+=K$. On a finer lattice the correction needs spatial information in addition to the two harmonics.

\subsection{Static vertices and local signs}\label{sec:vertex}
The linearized temporal vertex gives a diagnostic for the first term in Eq.~(\ref{eq:Din}). For one hypercubic smearing~\cite{HYP,HHK,LS,DHK,Grimbach} with coefficients $(\alpha,\beta_h,\gamma_h)$ from outer to inner, define
\begin{align}
 \omega_0&=1-\alpha,&\omega_1&=\alpha(1-\beta_h),\nonumber\\
 \omega_2&=\alpha\beta_h(1-\gamma_h),&\omega_3&=\alpha\beta_h\gamma_h .
\end{align}
At zero frequency the two spatial sides of each staple cancel to first order. Each nesting step selects one new direction with either sign. Thus $\omega_j$ is the total weight at squared displacement $j$ in lattice units. With $c_i=\cos k_i$ the temporal coupling is
\begin{equation}
 h(\mathbf k)=\omega_0+\frac{\omega_1}{3}\sum_i c_i+
 \frac{\omega_2}{3}\sum_{i<j}c_ic_j+\omega_3c_xc_yc_z .
 \label{eq:HYPvertex}
\end{equation}
On an axis it depends only on $\sum_j j \omega_j$, through $1-(1-\cos k)\sum_j j \omega_j/3$. A check with a small localized temporal field gives the predicted site weights within $7\times10^{-12}$.

For a thin probe, the positive kernel multiplying the attractive Coulomb interaction has the following difference between the sites $(1,0,0)$ and $(0,1,0)$ in the $(z,x,y)$ convention,
\begin{equation}
 B_h=\frac{1}{N^3}\sum_{\mathbf k\ne0}
 \frac{(c_z-c_x)c_z\,h(\mathbf k)}
 {4\sum_i\sin^2(k_i/2)} .
 \label{eq:Bh}
\end{equation}
Here $k_i=2\pi n_i/N$. The extra $c_z$ averages the two displaced sources. Only one end of the exchange is smeared. With $N=8$ the thin action gives $B_h=0.09270$. For the two standard parameter sets~\cite{Della} HYP1 $(0.75,0.6,0.3)$ and HYP2 $(1,1,0.5)$ we obtain $0.02086$ and $-0.01020$. At $N=64$ these become $0.02079$ and $-0.01028$. This sign change can occur in the regulator even at fixed lattice spacing and arbitrarily large volume (Appendix~\ref{app:signproof}).

A sharper test uses X $(0.8,1,0.5)$ and Z $(1,1,0)$. Both have $h(k,0,0)=1-2(1-\cos k)/3$ at \emph{every} axial momentum. Symmetrizing Eq.~(\ref{eq:Bh}) replaces $(c_z-c_x)c_z$ by $(c_z-c_x)^2/2$. Thus $B_h$ includes the self-site value of the Coulomb kernel, but the difference $B_{\rm X}-B_{\rm Z}$ samples only off-axis modes. A negative $B_h$ requires negative values of the vertex. For example at $\mathbf k=(\pi,\pi/2,0)$ the two vertices are $1/15$ and $-1/3$. After summation Eq.~(\ref{eq:Bh}) gives $+0.01038$ and $-0.01315$ on $8^3$. We selected these two actions using this calculation before measuring their valence distributions. We also use M $(0.9,1,0.5)$, for which $B_h=0.000087$. The calculation concerns a weak-field exchange with a static test charge. Whether its sign predicts that of the measured $\rho_{100}-\rho_{010}$ for a propagating quark is a separate question.

\subsection{Matching every coordinate plane}\label{sec:planes}
Even matching the vertex at \emph{every} momentum with one or more zero components leaves some freedom. A difference of two polynomials in Eq.~(\ref{eq:HYPvertex}) that vanishes when any $c_i=1$ is divisible by all three $1-c_i$. Since each variable appears at most linearly, this gives Eq.~(\ref{eq:planes}).

With $\epsilon=0.15$ choose
\begin{align}
 \omega_{\rm X'}&=(0.15,0,0.85,0),\nonumber\\
 \omega_{\rm Z'}&=(0,0.45,0.40,0.15).
\end{align}
They have coefficients $(17/20,1,0)$ and $(1,11/20,3/11)$, respectively. Use also the mean of their weights, realized by M$'$ with coefficients $(37/40,28/37,3/28)$.

The symmetrized Eq.~(\ref{eq:Bh}) now implies $B_{\rm X'}-B_{\rm Z'}>0$ on any $N^3$ with $N\ge4$. Each term is nonnegative and some modes have all $c_i<1$ with $c_z\ne c_x$. On $8^3$ the two predictions are $+0.002731$ and $-0.002132$. Their difference is only about one fifth that of X and Z. As explained in Appendix~\ref{app:signproof}, the smaller of these absolute values is close to the largest opposite-sign margin possible under plane matching.

After the X and Z measurements we chose this second pair for a more restrictive test. The primary question is whether $C_{\rm X'}>C_{\rm Z'}$, with $C=\rho_{100}-\rho_{010}$. We also test the sign of each response separately. On each coordinate plane the one-field couplings agree at every frequency. Write $s_\mu=\sin(k_\mu/2)$ and denote the coupling of a temporal link to the gauge field component $\mu$ by $h_{4\mu}$ in the link-midpoint convention. From the hypercubic vertex~\cite{LS}, for distinct spatial $i,l,m$,
\begin{align}
 h_{44}^{\rm X'}-h_{44}^{\rm Z'}&=8\epsilon s_1^2s_2^2s_3^2,\nonumber\\
 h_{4i}^{\rm X'}-h_{4i}^{\rm Z'}&=-\tfrac83\epsilon s_4 s_i s_l^2s_m^2 .
 \label{eq:hrow}
\end{align}
Thus the whole row agrees if any spatial component of momentum vanishes. The same argument for X and Z gives equality on spatial axes. Nonlinear terms are unconstrained.

\paragraph{An opposite ordering one site farther out.}
For pins at $\pm a$ replace $c_z-c_x$ in Eq.~(\ref{eq:Bh}) by $\cos(jk_z)-\cos(jk_x)$ and denote the result by $B_h(j)$. Write $\delta' B_j=B_{\rm X'}(j)-B_{\rm Z'}(j)$. Summing over $0\le j<N$ projects the first cosine onto $k_z=0$ and the second onto $k_x=0$. Thus
\begin{equation}
 \sum_{j=0}^{N-1}\delta' B_j=0 .
 \label{eq:planenull}
\end{equation}
There must be compensation away from the pin. In fact $\delta' B_2<0$ for every even $N\ge4$. To see this let $x=c_x$, $z=c_z$, $s=x+z$, $v=1-c_y$ and average over the Brillouin zone. Symmetrization under $x\leftrightarrow z$ gives
\begin{equation}
 \delta' B_2=\frac{\epsilon}{2}
 \left\langle\frac{(z-x)^2 v s(1+xz-s)}{2+v-s}\right\rangle .
\end{equation}
For even $N$ a shift by $\pi$ in two components maps $(x,z)$ into $(-x,-z)$. Averaging the two forms yields
\begin{equation}
 \delta' B_2=-\frac{\epsilon}{2}
 \left\langle\frac{(z-x)^2 v s^2(1+v-xz)}{(2+v)^2-s^2}\right\rangle .
 \label{eq:plane2}
\end{equation}
Terms with vanishing denominator are zero by the original sum. All others in the average are nonnegative and some are strictly positive. On $8^3$, $\delta' B_1=0.004863$ and $\delta' B_2=-0.004204$. The second site compensates 86 percent of the first. These identities concern the exchange kernel. A density obtained by propagation in the field need not have a zero line sum. We investigated this compensation after examining the first plane-matched data.

\subsection{Changing the third probe}

The second difference in Eq.~(\ref{eq:nullhyp}) cancels the one-gluon contribution to the normalized site contrast $C_j=\rho_{j00}-\rho_{0j0}$ at \emph{each} time. The first shell has $C_1=C$. For the second test let $W_{\parallel,j}(n)$ and $W_{\perp,j}(n)$ be singlet loops of duration $na$ with a third, thin static line at $ja$ along or transverse to the pair axis (Appendix~\ref{app:triplet}). Define
\begin{align}
 R_j(n)&=W_{\parallel,j}(n)/W_{\perp,j}(n),\nonumber\\
 L_j(n)&=\log[R_j(n+1)/R_j(n)] .
 \label{eq:loopdef}
\end{align}

\paragraph{Matching every four-momentum.}
One can also construct two actions with \emph{identical} one-field couplings at all four-momenta. At each temporal link take
\begin{equation}
 V_{\rm U'}=\mathcal P_{\rm SU(3)}
  \left[(V_{\rm X'}+V_{\rm Z'})/2\right],
 \label{eq:up}
\end{equation}
with the same polar projection as in the nested construction. This transforms as a link between the original endpoints. Its derivative at unit links is the average of the two derivatives, hence exactly that of M$'$. This gives a paired control without a residual mismatch away from the coordinate planes. The identity
\begin{align}
 {\cal H}[O]={}&O_{\rm X'}+O_{\rm Z'}-2O_{\rm U'}\nonumber\\
               &+2(O_{\rm U'}-O_{\rm M'})
 \label{eq:splitcurve}
\end{align}
separates the effect of changing how we construct the link (second line) from the terms that remain when we average at the final link (first line). The first line still contains the final projection and the nonlinear dependence of the observable on paths.

\subsection{Paired time differences and ratio checks}\label{app:time}
Let $N=T/a$ in this paragraph and let $C(N,j)$ use the link centered at $(j+1/2)a$ relative to the source. Normalize the current by the ensemble-averaged total on that same link. Define
\begin{equation}
 S_C(N)=\sum_{j=1}^{N-2}C(N,j),\quad
 s_C(l,h)=\frac{S_C(h)-S_C(l)}{h-l}.
 \label{eq:summation}
\end{equation}
The first and last links are omitted. For a time-independent ratio the sum equals $(N-2)C$ and the slope equals $C$. Linearity permits $\mathcal H$ before or after the sum. All terms, including their charge denominators, enter each jackknife replicate together. Each background contributes once at each $N$ after averaging all associated source times. Thus changing numbers of origins affect precision. They do not supply independent backgrounds. The procedure checks the time dependence of a normalized three-point ratio with possible winding contributions. It is insufficient to determine a spectral gap.

At the finer spacing we use the unaltered matched-separation coefficient of $D_2$. For the near-target run the first allowed momentum is $2\pi/(18a)$. At $t=0.50~\gev^2$ we additionally evaluate $\cos(\sqrt t\, y_i)$ on shortest images. This last operation is a moment on the torus. It does not interpolate between periodic Fourier modes.

For a ratio of sample means $X/Y$ we check the denominator by inverting the two-sided test on $X-rY$. With covariance $V$ of the means, retain $r$ satisfying
\begin{align}
 (X-rY)^2\leq t_{\rm crit}^2
       (V_{XX}-2rV_{XY}+r^2 V_{YY}).
\end{align}
We use the Student quantile for the number of blocks minus one degrees of freedom. The nominal 95\% set can be unbounded. This is a diagnostic based on approximate independent normal blocks, particularly limited with four streams. We do not use a finite symmetric ratio error to infer a preference when its denominator is unresolved.

\subsection{A check on the angular projection}
For a probe of fixed magnitude, permute the three components of $\mathbf Q\propto(2,1,0)$ relative to the fixed pair axis. The three polar cosines are $(2,1,0)/\sqrt5$. The weights $(1,-4,3)$ annihilate $P_0$ and $P_2$ exactly and give $21/10$ on $P_4$. They retain ranks six and above. In the reference $Y$ model at $0.20$ fm and $t=0.50~\gev^2$ the weighted sum divided by $21/10$ is $4.13\times10^{-5}$ compared with a direct rank-four coefficient of $4.46\times10^{-5}$. At $0.10$ fm both are negative. A similar real-space stencil uses the permutations of $(2,1,0)a$ on a common shell. Cubic artifacts and higher multipoles limit either stencil. A Fourier orbit of this type at $t=0.50~\gev^2$ requires a spatial extent of 3.92 fm for the lowest such mode. Even the pure rank-four Fourier coefficient uses a spherical Bessel weight in a pinned state. Equation~(\ref{eq:fourlaw}) uses a $y^2$ weight in a conditional density of the moving state.

\subsection{A check on the projection of the averaged link}
For the link U$'$ in Eq.~(\ref{eq:up}), direct expansion for two special-unitary matrices gives
\begin{equation}
 \det[(U_{\rm X'}+U_{\rm Z'})/2]
 =\tfrac14[1+\operatorname{Re}\operatorname{tr}
        (U_{\rm X'}^\dagger U_{\rm Z'})] .
\end{equation}
A negative real determinant would put the SU(3) projection on the principal cube-root cut. We replayed the measured paths on the four-action ensembles and the static control, reproducing the plaquettes and the random origins. Among 1\,809\,404 distinct temporal links counted separately on each of 3880 fields, the minimum determinant was 0.0312. This checks the branch on the transporters actually used. The identity alone does not ensure positivity.

\subsection{Time correlations and stream checks}
For the repeat, grouping 5, 10, 20, 40, 60, 80, 120, 240 or 480 consecutive measurements gives standard errors between 0.0034 and 0.0043 on $100s_{C_{\rm diff}}(4,6)$. Whole-stream deletion gives 0.0042. The corresponding range for $100s_{\mathcal H[C]}(4,6)$ is 0.0107 to 0.0212. As a check we independently form the sums of ratios directly from the stored axial and transverse insertions. For a ratio of means $r=\bar X/\bar Y$ the linearized field variable is $(X-rY)/\bar Y$. Combining these variables with the coefficients of the slope gives lag-one correlations of $-0.021$ and $-0.020$ in the repeat, excluding pairs across streams.

On pooling all 2880 backgrounds with equal weight per field, the same two slopes multiplied by 100 are $0.0157(35)$ and $0.0268(98)$ for blocks of ten. These pooled values include the data that motivated the repeat. The equal-vertex slope is positive on all eight streams individually. As a check on the separable transition approximation of Appendix~\ref{app:onset}, $100[s_{C_{\rm diff}}(3,5)-C_{\rm diff}(6)]$ is $0.0033(22)$ and $-0.0009(16)$ on the original time scan and repeat, respectively. The check does not determine the excitation spectrum.

\subsection{Matched lengths and point-source transfer}\label{app:target}
For the four primed actions, we compare $d=2a$ on the original $8^3\times16$ lattice with $d=4a$ on a $16^3\times24$ lattice at $\beta=6.05$. The interpolation of Ref.~\cite{Necco} gives $a=0.08558$ fm on the finer lattice with a precision of about $0.5\%$. The spatial box lengths, lowest momenta and propagation times agree within this precision. At the same hopping parameter the pseudoscalar effective masses at half the temporal period are 1.233(2) and 1.209(6) GeV, respectively. Both the temporal extent and the physical size of a smeared static link change.

We compare M$'$ on the original 960 fields from the time scan and on 160 fields at the finer spacing. At $d\simeq0.342$ fm and $T\simeq0.513$ fm, $100D_1$ rises from $1.511(59)$ to $2.85(46)$ and $100K$ from $0.741(34)$ to $1.34(30)$. At radius $d/2$ the relative excess along the pair axis, $2(\rho_\parallel-\rho_\perp)/(\rho_\parallel+\rho_\perp)$, rises from $5.44(47)\%$ to $(29.8\pm4.6)\%$. Switching from M$'$ to U$'$ changes this excess by $0.350(45)$ percentage points on the original lattice and $0.21(28)$ on the finer lattice. The latter value leaves the sign of the change uncertain.

At the same separation and $T\simeq0.856$ fm, $100D_1$ for M$'$ is $1.88(11)$ on the original lattice and $5.08\pm1.52$ on the finer lattice. The corresponding $100K$ values are $0.97(8)$ and $3.25\pm1.26$. On the finer lattice $100K_+$ is $1.32(30)$ at $6a$ and $3.23\pm1.26$ at $10a$.

The two $18^3$ samples use independent fields. Both include M$'$ at $5a$. We average the raw correlators over all fields with equal weight before taking ratios and use blocks of ten fields within each stream. At the lowest axial momentum, $100D_1=0.436(66)$ and $1.524(194)$ at $d=0.20,0.40$ fm, respectively. The corresponding $100K$ values are $0.141(35)$ and $0.416(97)$. We find $100[4A(0.20)-A(0.40)]=0.27(27)$. On the separate 80 fields of the sign test, assigning half weight per boundary face gives $100D_{\rm in}=-0.0080(10)$ and $+0.122(15)$ for HYP2. The signs agree with Eq.~(\ref{eq:signvalidation}).

For the first 120 fields, the Fieller sets for $100A$ at 0.20 and 0.40 fm are $[0.46,0.95]$ and $[1.48,2.91]$ at $5a$, and $[0.50,2.45]$ and $[-2.19,9.84]$ at $9a$. We pair the charges measured on each field. To compare the gap between the two fixed predictions with the statistical noise, we work directly with the unnormalized sums $Y_\perp,Y_\parallel$ in Eq.~(\ref{eq:pinlat}). This avoids dividing by the noisy transverse sum. Using the spectrum fits, set $\bar A=(A_\Delta+A_Y)/2$. Divide $|A_Y-A_\Delta||Y_\perp|/2$ by the standard error of $(1-\bar A)Y_\perp-Y_\parallel$. At $5a$ this gives 5.66 and 3.35 at the two separations. At $9a$ the values fall to 2.97 and 0.93. These numbers account for measurement noise only. They omit the differences between the model and lattice descriptions of the state and current.

For the point match in Table~\ref{tab:target} we use only the first 120 fields. We compute the $d=0$ transform at $5a$ for kinetic masses from 0.53 to 0.66 GeV in steps of 0.005 GeV, then interpolate to the measured value. We repeat the fit in each jackknife sample. The fitted masses are $0.5902(81)$ and $0.5887(81)$ GeV for the half perimeter and junction, respectively. Both predict $F_0(9a)\simeq0.7111$. The measured value is $0.7218(28)$, and the paired error on each residual is 0.0038.

To check the spatial discretization of the Hamiltonian, we halve and then quarter the mesh spacing. We keep the source fixed in physical units and use fourth-order differences. On the finest mesh, the two predictions for $100A$ at 0.20 fm and the shorter time are 0.745 and 1.538. The two finest meshes agree to 0.003 percentage points for all eight matched entries. Both models use the same free smearing profile and omit current improvement and gauge transport.
\subsection{Measurement and calibration at three distances}\label{app:finer}
\paragraph{Scale and mass.}
We invert the interpolation of Ref.~\cite{Necco} with $r_0=0.50$ fm to obtain $\beta=6.419949$ at nominal $a=0.05$ fm. The precision of the interpolation is of order one percent. To target $m_{\rm PS}\simeq1.25$ GeV we use a local estimate $(am_{\rm PS})^2=B x+C x^2$, $x=1/\kappa_{\rm v}-1/\kappa_c$. At $\beta=6.4$ we take $\kappa_c=0.15058$ and use the two Wilson points $(\kappa_{\rm v},am_{\rm PS})=(0.1488,0.235),(0.1425,0.601)$~\cite{AlltonW64,AbadaW64}. They give $B=0.625$ and $C=0.889$. Scaling $B$ in proportion to $a$ and interpolating $\kappa_c$ linearly to 0.1498049 at $\beta=6.47$~\cite{CPPACSQuenched} gives 0.14732 for the hopping parameter. We round to 0.1473 and check the resulting effective mass on the measured fields.

\paragraph{Independent streams and numerical checks.}
We sweep in order of direction and site parity with an independent random number generator on each time slice. We set the sample size after timing one inversion and before studying the three asymmetries. The four streams contribute cycles $105,110,\ldots,140$. A cubic interpolation of the $64^4$ plaquettes in Table~V of Ref.~\cite{KitazawaYM} at $\beta=6.3,6.4,6.5,6.6$ gives 0.63221 for comparison. The free one-axis rms width of the source amplitude is $a\sqrt{2s\omega/(1+6\omega)}=0.204$ fm on both grids. The four spatial APE steps and the static links have smaller physical support on the new grid. At $T=10a$ each field uses one random origin, all three axes and the two current links at $4.5a$ and $5.5a$. We keep the two full endpoint spin projections and all colors. For the inversion we correct single-precision solutions using residuals in double precision. On three smaller test fields including one at the production coupling and hopping parameter, the relative difference from the original double-precision solver on the retained slices is below $8.5\times10^{-10}$. Reconstructing the static paths from a subset of smeared links agrees with full-volume smearing to $2\times10^{-15}$ in matrix norm. Independent sums over folded spatial maps reproduce the direct Fourier projections.

\paragraph{Finite-time matching.}
We propagate the free source with Eq.~(\ref{eq:finiteT}) at each insertion time. Identical endpoints give equal products on the two central links. For each trial of $(r_{1/2},z)$ at $\nu=2$ we repeat the 44-mass fit of Appendix~\ref{app:onset}. Five evaluations, using a secant update of the two-dimensional Jacobian, give $r_{1/2}=0.11995186$ fm and $z=0.79261056$ for $\mathrm{II}_T$. The mass rms error is 6.041 MeV. The 44 predictions differ from I by 0.168 MeV rms and at most 0.415 MeV. With unrounded parameters the two longer $A$ values agree to $2.6\times10^{-10}$. A separate full-volume propagation reproduces the reduced calculation to $3\times10^{-14}$ in the transforms. Holding the parameters fixed on a $72^3$ mesh with fourth-order kinetic differences and preserving the original source sites and times leaves discrepancies below $1.7\times10^{-6}$ at the two longer distances. The gap at 0.10 fm becomes 0.002174. With fixed parameters on the $36^3$ mesh it changes from 0.001094 at $T=0.30$ fm to 0.004842 at $0.90$ fm. These time variations refer to scalar propagation alone.

\paragraph{Paired sensitivity.}
For each distance $i$ write $\bar A_i$ for the midpoint of the two predictions, $\Delta_i$ for their signed difference, and use the unnormalized ensemble means of Appendix~\ref{app:target}. Define
\begin{align}
 R_i&=(1-\bar A_i)Y_{\perp i}-Y_{\parallel i},&
 g_i&=\tfrac12\Delta_iY_{\perp i},\nonumber\\
 C_{ij}&={\rm Cov}(R_i,R_j),&
 Z^2&=g^T C^{-1}g .
 \label{eq:pairedprecision}
\end{align}
The diagonal test is $Z_i=|g_i|/\sqrt{C_{ii}}$. For the short distance $s$ and the longer pair $l$, completing the square gives
\begin{align}
 Z^2-Z_l^2&=\frac{(g_s-b g_l)^2}{C_{ss}-b C_{ls}},&
 b&=C_{sl}C_{ll}^{-1}.
 \label{eq:gain}
\end{align}
The denominator is the variance left after a linear fit of the short-distance sum to the two longer ones. When $g_l=0$, the long data can still reduce this variance. The reduction assumes fixed absolute predictions. If the long means must themselves be estimated freely, they cannot serve as known controls. We compute $C$ by deleting common blocks. With only 16 primary blocks the inverse is noisy, so we also reduce the off-diagonal entries and check the regression on omitted streams. These scores measure the separation of specified alternatives at the observed noise level. They are neither fit probabilities nor significances for a force.

\paragraph{Checking the bound.}
For any three numbers the sum of their three pairwise absolute differences equals twice their range. Summing over sites and using transverse symmetry gives $\mathcal B=\tfrac12\sum_{\by}|q(\by)-q(R\by)|$ with the reflection of Eq.~(\ref{eq:order}). In the octant representation let $f=q(z,x,y)-q(x,z,y)$ include reflection multiplicities. The difference between the upper bound and the result for $w_{\rm sgn}$ is exactly $2\sum_{z>x}\max(0,-f)$. In the $36^3$ calculation all 3249 comparisons at 0.10 fm are positive, with a minimum $1.166\times10^{-12}$. Full-volume propagation with an independently constructed potential and sparse exponential agrees in each folded probability to $1.7\times10^{-16}$ and gives identical signs. At 0.20 and 0.40 fm there are 2849 and 409 negative pairs. At 0.10 fm on the refined $72^3$ grid all 24642 pairs remain positive. The ratio to the sum of the two longer bounds changes from 7.34 to 7.42. For the first harmonic, summing only over $\max_i|y_i|\leq0.20$ fm accounts for $1.97\%$ of the short-distance $D_1$ gap, falling to $1.46\%$ on the refined mesh. The median half-width of the contributing cubes is 0.50 fm on both meshes in this box.

The signal difference from $w_{\rm sgn}$ at 0.10 fm is 4.23 times the sum of the two longer bounds for the original I and II at $T=0.50$ fm. Using the 20 paired flavor omissions of Appendix~\ref{app:onset} on the first spectrum basis gives 4.00--4.43. Omitting $bb$ reverses two signs but preserves $99.79\%$ of the upper bound. With the complete spectrum fits, changing only the probe kinetic masses to reproduce $F_0=0.7542(49)$ on the 32 fields gives ratios of 2.44 for I and II and 3.60 for I and $\mathrm{II}_T$. This retrospective point calibration changes the two longer predictions. It illustrates the dependence of the bound on the description of the state.

\paragraph{Errors at the three distances.}
In order of increasing $d$ the pairwise correlations of the measured $A$ are $0.385,-0.047,-0.273$ for the pairs $(1,2),(1,3),(2,3)$. The nominal Fieller test in Table~\ref{tab:finer} retains values $a_*$ with $|(1-a_*)Y_\perp-Y_\parallel|$ below 2.131 times its paired standard error. At 0.40 fm the transverse sum is only 2.107 standard errors from zero. For two-field blocks the allowed set for $100A$ is $\mathbb R\setminus(9.57,131.44)$. It extends to arbitrarily large positive and negative values. For four-field and whole-stream deletions the corresponding sets are the full real line. A change of sign of the fitted central value at this distance would be uninformative.

For the rematch, deleting blocks of one, two, four and eight fields gives $Z_s=0.329,0.322,0.387,0.361$. With two-field blocks we fit the regression coefficients and intercept on three streams and predict the short residual on the fourth, cycling through all streams. The rms residual relative to using just the training mean is 0.984. The reduction from using the longer measurements is small on held-out data. For an unknown overall normalization the templates instead predict $A(0.10)-r A(0.20)=0$ with $r=0.328,0.183$. The two residuals are $0.00089(328)$ and $0.00245(313)$. The paired $4A(0.10)-A(0.20)$ is $0.0069(126)$. None of these tests distinguishes the two shapes.

\paragraph{Dependence on the start.}
In the first window the average plaquette is 0.632198(12). The pseudoscalar effective mass at half the temporal extent is 1.237(24) GeV with two-field blocks and 1.237(52) GeV on deleting whole streams. Separating the two cold from the two hot starts gives 1.167 and 1.353 GeV, respectively, and $100A(0.10)=0.930$ and 0.026. At time $16a$ the effective masses are 1.208 and 1.351 GeV. The dependence thus extends to shorter times. The value averaged over all fields is insufficient evidence for a matched valence mass.

We fixed a second window of cycles $240,260,280,300$ on each of the same streams, using fresh origins and otherwise identical measurements. With two-field blocks the plaquette is 0.632207(27) and the half-period effective mass is 1.253(10) GeV, with cold and hot estimates of 1.245 and 1.263 GeV. The two-field errors are descriptive given the small number of blocks. Across both windows the largest relative solver residual is below $6.5\times10^{-11}$ and the Ward identity discrepancy is below $4.6\times10^{-11}$. These checks test the inversion and current normalization. Agreement of a local plaquette does not establish that slow modes have equilibrated.

The hot--cold mass difference fell from 0.186 to 0.019 GeV, using the unrounded estimates. The later estimates of $100A$ at the three separations are $-0.499\pm0.582$, $-0.65\pm1.42$ and $3.11\pm3.00$. At 0.10 fm the nominal 95\% Fieller set is $[-2.11,0.78]$ in percent. Both windows include zero and both model values. Subtracting the later $100A(0.10)$ from the earlier $+0.441\pm0.339$ gives $0.94\pm0.68$. We delete the same stream in both windows to allow for their correlation. Only four such deletions are possible.

In the later window, the scores for I and $\mathrm{II}_T$ are 0.195 at 0.10 fm and 0.232 for all three distances. The paired M$'$ minus HYP2 difference in $10^6D_{\rm in}$ at 0.10 fm remains positive at $7.16\pm2.76$, with error 4.04 on deleting whole streams. The runs are too short to establish an autocorrelation time for the slow modes. A measurement of the equilibrium asymmetry would need longer independent runs and a check that the results no longer depend on the starting fields.
\section{Action, source and volume checks}\label{app:controls}

\subsection{Correlated comparisons on the original ensembles}

We first used 40 configurations to assess cost and noise. They are excluded from all ensembles below. We considered the weight in Eq.~(\ref{eq:K}) after inspecting early data from a series of 640 fields. We then fixed the comparison at $T=5a$, generated an independent set of 800 fields in four streams and retained the full spatial profiles. The same light propagators enter the two static actions. We take ratios after averaging the correlators over origins, cubic axes and fields. The denominator of an individual ratio can change sign. For HYP1 the charge sum is negative on 29 of these 800 fields at $5a$. Unless otherwise indicated, statistical errors are from a paired delete-one-block jackknife with ten successive measured fields per block.

\begin{table}[tb]
\caption{Independent 800-field test, $d=2a$ and $Qa=\pi/4$. All entries are in percent. The upper rows use the conserved Wilson insertion. The last two rows use the average of the local temporal current on the two central slices. $D_{\rm out}=D_1-D_{\rm in}$.}
\label{tab:heldout}
\begin{ruledtabular}
\begin{tabular}{clrrrr}
$T/a$&Action&$A$&$D_1$&$D_{\rm out}$&$K$\\\hline
3&HYP1&2.97(7)&2.00(5)&1.32(4)&0.78(3)\\
 &HYP2&0.89(5)&0.58(4)&0.92(4)&0.61(2)\\
5&HYP1&4.77(22)&3.01(14)&2.21(13)&1.43(10)\\
 &HYP2&1.65(15)&1.00(9)&1.38(8)&0.98(7)\\
7&HYP1&6.38(75)&3.82(46)&2.98(43)&2.05(37)\\
 &HYP2&2.27(48)&1.29(27)&1.65(27)&1.21(23)\\\hline
5&HYP1 local&4.52(20)&2.30(11)&1.96(10)&1.42(8)\\
 &HYP2 local&1.74(14)&0.85(7)&1.02(7)&0.85(6)
\end{tabular}
\end{ruledtabular}
\end{table}

\begin{figure*}[t]
\includegraphics[width=\textwidth]{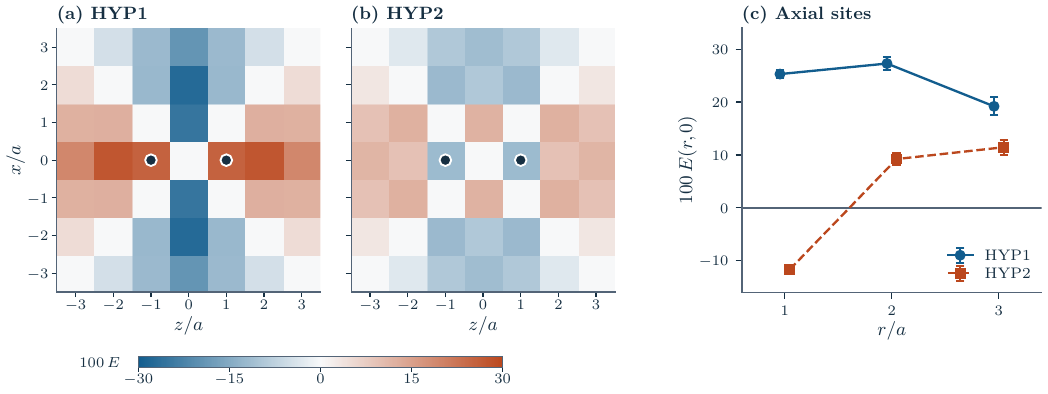}
\caption{Axial excess on the independent 800-field sample at $T=5a$, $d=2a$. At $y=0$ define $E(z,x)=2[\rho(z,x,0)-\rho(x,z,0)]/[\rho(z,x,0)+\rho(x,z,0)]$. Positive values indicate larger density in the displayed direction than after interchange of $z$ and $x$. Markers in (a) and (b) denote the pins. Reflections are averaged, and the half-period planes are omitted from the display. Panel (c) gives the axial comparison with paired statistical errors. The sign at the pin can differ from the sign farther out.}
\label{fig:qqmaps}
\end{figure*}
Table~\ref{tab:heldout} and Fig.~\ref{fig:qqmaps} show two effects. First, the global response is positive for both actions even when we exclude the central cube. Locally, $100(\rho_{100}-\rho_{010})$ is $+0.850(29)$ for HYP1 and $-0.335(18)$ for HYP2 at $T=5a$. At twice this radius the longitudinal density is larger in both cases. The nearest sites alone can therefore give a misleading picture of the overall shape. For comparison, a superposition $\rho(z,x,y)=c+h(z-1,x,y)+h(z+1,x,y)$ with cubic-even $h$ and constant $c$ gives $A=1-\cos(\pi/4)=0.293$, far above both measured values. Permutation symmetry would also give $\rho_{000}+\rho_{020}-2\rho_{110}=0$. We measure $0.03354(69)$ and $0.02420(69)$. Even a charge concentrated entirely at the midpoint would give $A=0$ and violate the translated-profile relation. These finite-time tests with a midpoint interpolator reject this particular superposition. They do not identify a screening mechanism or distinguish the two forces.

Second, let $\delta$ denote HYP1 minus HYP2 on the same configurations. At $5a$ the 640-field series gives $100\,\delta D_1=1.736(154)$ and $100\,\delta K=0.293(111)$. In the independent sample they are $2.005(136)$ and $0.449(94)$. Thus $\delta K/\delta D_1=0.224(33)$. Removing only the interior sites leaves $100\,\delta D_{\rm out}=0.829(123)$. Changing the weights outside the cube accounts for the rest of the reduction. For the local current the retained fraction is $0.398(29)$. The effect depends on the current as well as on the static lines.

The smaller of the two differences varies appreciably among the four validation streams. Varying the block length from 1 to 40 gives errors between 0.089 and 0.104 percentage points on $100\,\delta K$. Deleting a whole stream at a time gives 0.190, and increases the error on the retained fraction to 0.069. For the reduction $100\,\delta(D_1-K)=1.555(57)$, deleting one stream at a time gives an error of 0.044. Using the whole-stream covariance in a Fieller interval with three degrees of freedom gives $[-0.123,0.384]$ for $\delta K/\delta D_1$ at nominal 95\%. With only four streams this is a sensitivity check. The interval includes both signs of the residual. The reduction itself is better determined. The thin action gives $100D_1=3.26(26)$ at $3a$ and $6.07\pm1.60$ at $5a$. Its transverse denominator at $7a$ is too noisy for a useful ratio. The comparison between HYP1 and HYP2 is a sensitivity test for this pair of actions. It supplies no bound on all cutoff effects.

Because of this scatter we repeated the measurement on eight new streams of 80 fields each. We obtain $100\,\delta D_1=1.799(169)$, $100\,\delta D_{\rm out}=0.619(154)$ and $100\,\delta K=0.318(119)$. The retained fraction is $0.177(50)$. With whole streams the errors on the fraction and $100\,\delta(D_1-K)$ are 0.065 and 0.061, respectively, and the Fieller interval is $[-0.031,0.302]$. The two independent tests agree about the large reduction. Neither requires the remaining difference to vanish.

\subsection{A sign test with matched axial vertices}\label{sec:sign}
The weak-field calculation in Eq.~(\ref{eq:Bh}) suggested a test with no fit to angular data. We measured X, Z and M on a further independent set of 640 fields, with the same valence propagators for all three actions. At $5a$ define $C=\rho_{100}-\rho_{010}$. For the two actions with identical linearized axial vertices we find
\begin{align}
 100 C_{\rm X}&=+0.245(27),&
 100 C_{\rm Z}&=-0.184(29),\nonumber\\
 100(C_{\rm X}-C_{\rm Z})&=0.430(22).&&
 \label{eq:matchedsign}
\end{align}
The signs agree with the predictions. We varied only the static action and kept the bare valence parameters, paths, times and gauge fields fixed. With the local current the corresponding values are $+0.083(9)$ and $-0.060(10)$. The difference for the conserved current stays positive at $3a$ and $7a$, $100(C_{\rm X}-C_{\rm Z})=0.449(15)$ and $0.307(42)$. M gives $100 C_{\rm M}=-0.039(25)$ at $5a$. The near-zero value of $B_{\rm M}$ is a useful control, although it does not predict a zero of the interacting density.

Both X and Z give a longitudinal excess outside the central cube. Their $100 D_{\rm out}$ values are $1.69(12)$ and $1.62(12)$ at $5a$ with a paired difference of $0.075(83)$. Even the full $100 A$ values, $2.96(21)$ and $2.63(21)$, have the same sign. The paired X minus Z differences are $100(D_1^{\rm X}-D_1^{\rm Z})=0.199(87)$ and $100(K^{\rm X}-K^{\rm Z})=0.112(64)$. With the whole-stream covariance the Fieller interval for their ratio is unbounded. The reduction seen for HYP1 and HYP2 cannot be inferred for X and Z. An axial test of the static vertex alone would miss the difference in Eq.~(\ref{eq:matchedsign}). The sign of one local density difference is therefore unsafe as evidence for a particular geometry of confinement.

\subsection{Testing the static sign pattern}\label{sec:planeobs}
We measured the plane-matched actions on 960 new fields. The primary check at $T=5a$ gave
\begin{align}
 100 C_{\rm X'}&=+0.2102(235),&
 100 C_{\rm Z'}&=+0.2191(212),\nonumber\\
 100\,\delta' C&=-0.0090(154),&
 100 C_{\rm M'}&=+0.2035(204).
 \label{eq:planec}
\end{align}
Here and below $\delta'$ means X$'$ minus Z$'$. Both signs are positive. For Z$'$ the static kernel predicts the opposite sign. We find no evidence at this time for the positive ordering of the two actions suggested by Eq.~(\ref{eq:planes}). The whole-stream error on the difference is 0.0190. At $3a$ and $7a$ we obtain $-0.0192(87)$ and $-0.0197(313)$. At $5a$, $100\,\delta' D_1=-0.107(74)$ and $100\,\delta' K=-0.027(52)$. For the local insertion $100\,\delta' C=-0.0118(54)$. The data do not establish a reversed ordering of the first-shell response.

\paragraph{Changing the probe.}
After the first-shell check we measured the singlet loops of Eq.~(\ref{eq:loopdef}) on 320 separate gauge fields. Write $B_{\rm eff}=3 L_j(n)/(4g_0^2)$. Its large-time coefficient at tree level is $B_h(j)$. At the first radius and $n=2$ the values of $10^3 B_{\rm eff}$ for X and Z are $+21.02(70)$ and $-25.06(100)$. For X$'$ and Z$'$ they are $+14.85(92)$ and $+14.07(86)$. Including both spatial arms and the finite temporal extent gives $10^3 B^{(0)}=-2.083$ and $-2.116$ for Z$'$ at $n=2,3$ [Eq.~(\ref{eq:finiteB})]. Even with a static probe the measured sign disagrees with the negative tree-level prediction. The two primary intervals give
\begin{align}
 10^3{\cal H}[B_{\rm eff}(1,2)]&=2.78(19),\nonumber\\
 10^3{\cal H}[B_{\rm eff}(1,3)]&=2.62(29).
 \label{eq:staticcurve}
\end{align}
The intervals share $W(3)$. The whole-stream errors are 0.19 and 0.24. At the next radius $10^3\,\delta' B_{\rm eff}$ is $-12.98(99)$ and $-14.79(235)$, respectively. Both have the sign in Eq.~(\ref{eq:plane2}). For these paths the one-gluon ordering at each radius holds even at finite time for even $N\ge4$ and $1\le n\le(N_t-1)/2$ [Eq.~(\ref{eq:finitesigns})]. Using the finite-time one-gluon kernel therefore cannot explain the second difference. The static control itself resolves contributions beyond one-gluon exchange. The loop and the density measure different operators, so we do not convert one into the other.

\paragraph{Moving one site outward.}
At $T=5a$ the same 960 fields give $100\,\delta' C_2=-0.0293(62)$, with a whole-stream error of 0.0071. Both actions give positive $C_2$. Their ordering agrees with Eq.~(\ref{eq:plane2}). The sum over the eight sites of the axis, $100\sum_j\delta' C_j$, is $-0.083(40)$ with a whole-stream error of 0.051. We cannot transfer the cancellation in Eq.~(\ref{eq:planenull}) directly to the charge. This examination of the second radius was exploratory.

\begin{figure*}[tb]
\includegraphics[width=\textwidth]{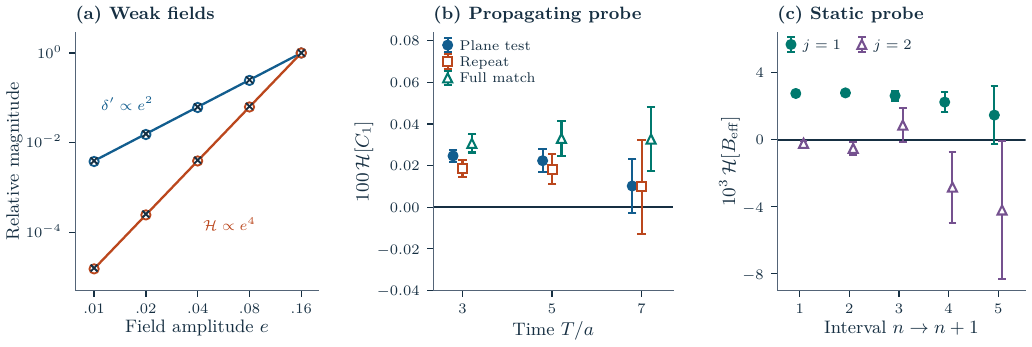}
\caption{Testing a zero of the quadratic response. (a) Absolute changes relative to their own magnitudes at $e=0.16$ for the endpoint difference $\delta'$ and the second difference $\mathcal H$. Circles use $C_1$ at $5a$, crosses the static log ratio $L_1(2)$. Both signs of the weak field are averaged. The curves show the indicated powers. (b) Second difference for the conserved insertion in the 960-field test, 400-field repeat, and separate 400-field measurement with U$'$ included. (c) Corresponding static-loop test at the pin ($j=1$) and one site farther out ($j=2$). In (b) and (c) the one-gluon prediction is zero at every time. The units of the two tests differ.}
\label{fig:qqnull}
\end{figure*}

On four further streams of 100 fields each, we chose $100\,\delta' C_2$ at $5a$ as the primary comparison before generating the fields. We obtain $-0.0254(85)$ with a whole-stream error of 0.0139. The local current gives $-0.0119(33)$. At the pin the new conserved result is $100\,\delta' C_1=-0.0375(177)$ with a whole-stream error of 0.0282. The second difference at the pin is $100\,{\cal H}[C_1]=0.0183(72)$ with a whole-stream error of 0.0074. Figure~\ref{fig:qqnull} shows these samples together with the further test below. The directional effect one step beyond the pin has the expected sign in both, while a linear response at the pin misses a reproducible curvature.

\subsection{Identical one-gluon vertices at all momenta}\label{sec:fullvertex}
The plane test leaves the three-dimensional product in Eq.~(\ref{eq:planes}) unconstrained. To remove even that ambiguity we now compare U$'$ with M$'$ [Eq.~(\ref{eq:up})]. This comparison was motivated by the first 960 fields and the original static loops. For U$'$ we reused the same 320 gauge fields and origins. At the pin we obtain
\begin{align}
 10^3(B_{\rm eff}^{\rm U'}-B_{\rm eff}^{\rm M'})
 &=1.511(70) \quad (n=2),\nonumber\\
 &=1.62(13) \quad (n=3).
 \label{eq:fullstatic}
\end{align}
The whole-stream errors are 0.082 and 0.033. At $n=2$ the two contributions to $10^3{\cal H}[B_{\rm eff}]$ in Eq.~(\ref{eq:splitcurve}) are $-0.237(96)$ and $+3.02(14)$. Changing how we construct the link accounts for most of the observed curvature. For this pair of actions no change of momentum weights in a one-gluon exchange can produce the difference in Eq.~(\ref{eq:fullstatic}).

We then made a separate four-action measurement on 400 new fields with $C_1^{\rm U'}-C_1^{\rm M'}$ at $5a$ as the primary contrast. For the conserved current we find
\begin{align}
 100 C_1^{\rm M'}&=0.2449(279),&
 100 C_1^{\rm U'}&=0.2609(284),\nonumber\\
 100(C_1^{\rm U'}-C_1^{\rm M'})&=0.0161(30).
 \label{eq:fullcurrent}
\end{align}
The strong correlation between measurements on the same fields is essential. The individual stream differences in the units of the last line range from 0.0066 to 0.0255. The whole-stream error on the last line is 0.0044. Relative to M$'$ the change is $(6.56\pm1.36)\%$ with a whole-stream error of 2.34 percentage points. The local-current change is $(5.63\pm1.13)\%$. Both percentages measure the relative change in the local \emph{contrast}. At $3a$ and $7a$ the absolute changes in $100C_1$ are $0.0170(19)$ and $0.0159(72)$.

On this sample $100\mathcal H[C_1]=0.0331(85)$. Its sign is positive separately on all twelve streams in Fig.~\ref{fig:qqnull}(b) at $5a$. This is a descriptive check made after the measurements. Its two terms in Eq.~(\ref{eq:splitcurve}) are $0.0010(50)$ and $0.0321(60)$. As in the static control, changing the link construction accounts for most of the central value. For U$'$ minus M$'$ the difference in $100 C_2$ is $-0.0005(13)$, while the differences in $100D_1$ and $100K$ are $0.0034(158)$ and $-0.0004(117)$. Thus we resolve this effect locally at the pin. The Fourier measurements do not establish a corresponding overall change. These comparisons isolate a limitation of matching the one-gluon response at this cutoff. The data do not establish a nonzero effect in the continuum limit.

A model comparison illustrates the effect of finite source time. Propagate the free spatial smearing amplitude $\Phi$ of the midpoint source under each pinned Hamiltonian,
\begin{equation}
 \psi_{d,T}=\frac{e^{-h_d T/2}\Phi}{\|e^{-h_d T/2}\Phi\|}.
 \label{eq:finiteT}
\end{equation}
This nonrelativistic example shows how finite time affects the extraction of the ground state. It omits the actual valence mass, gauge transport and Wilson current. In a large cavity with the eight-step source defined at $a=0.1711$ fm, $d_{5\%}$ for the $\pa$ pair and junction fits with $B_0$ is $0.489$ and $0.560$ fm at $5a$, $0.434$ and $0.494$ fm at $7a$, and $0.375$ and $0.423$ fm in the ground state. The bias is comparable to or larger than the difference between the forces. We therefore extract no ground-state resolution distance from the gauge fields.

\subsection{Response to changing the force}
Consider the two representative $\pa$ fits with $B_0$. For a given observable let $\Delta$ denote the junction result minus the half-perimeter result in Eq.~(\ref{eq:finiteT}). This is a comparison of Hamiltonians. The distinct symbol $\delta$ above compares static actions in the gauge measurement. On the $8^3$ grid with a nearest-neighbor kinetic operator at $T=5a$ we obtain
\begin{align}
 100(D_1^{\rm pair},D_1^Y)&=(2.953,5.936),\nonumber\\
 100(K^{\rm pair},K^Y)&=(2.200,4.807).
 \label{eq:retmodel}
\end{align}

Thus $\Delta K/\Delta D_1=0.874$. The result is 0.873 for $\ga$ with $B_0$. Using four or sixteen source iterations in the $\pa$ calculation gives 0.860 and 0.895. Refining the Hamiltonian grid eightfold in each dimension at fixed volume, source shape and physical weights gives 0.918 for the eight-step source. In a large cavity we obtain 0.871. The precise zero over the central cube applies only at the sites of the original mesh.

On the original lattice we match the $d=0$, $T=5a$ transform separately to 0.6466 (HYP1) and 0.6090 (HYP2). The fitted kinetic masses for the pair and junction are 0.616 and 0.604 GeV for HYP1, and 0.575 and 0.565 GeV for HYP2. This fit gives poor predictions for the \emph{absolute} responses at nonzero separation. For example, the HYP1 match predicts $100 A=9.25$ and 13.58 at $5a$ and $d=2a$, compared with $4.77(22)$. For HYP2 the values are 9.12 and 13.80, compared with $1.65(15)$. The fit also misses the coincident transform at other source--sink times. For the junction model the $5a$ match overshoots the $3a$ value by about 0.026 and undershoots the $7a$ value by about 0.018. Matching a single radial moment leaves the valence action undetermined. A physical comparison requires control over quark masses, the current, the ground-state limit and the continuum limit at fixed $d$ and $Q$.

\subsection{Transferring a point-source calibration}\label{app:transferdata}
A reference match can test whether a force transfers between measurement conditions. Match the kinetic mass to the $d=0$ transform in the original box separately for each force and action. Freeze it, increase the spatial size or broaden the source, and compare the mean shift $F(Q|0)-(F_\parallel+2F_\perp)/3$ and $D_1$ at the same momentum within each box. The kinetic mass is a calibration parameter in this comparison.

\begin{figure*}[t]
\centering
\includegraphics[width=\textwidth]{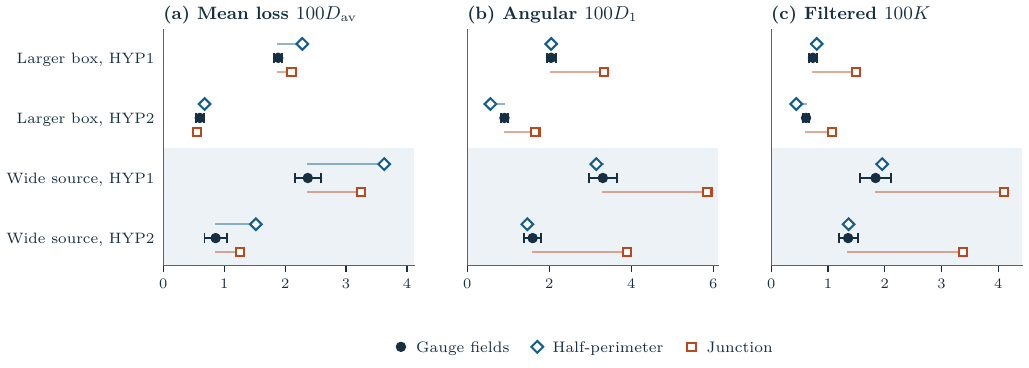}
\caption{Changing the volume or source with the original point-source calibration held fixed. The two standard actions HYP1 and HYP2 give four comparisons per panel. The shift of the mean and $D_1$ use the same Fourier orbit. The third panel uses two harmonics. Segments indicate residuals for the model with the displacement average of Eq.~(\ref{eq:foldV}).}
\label{fig:qqholdout}
\end{figure*}

We test a spatial average motivated by Eq.~(\ref{eq:HYPvertex}).
Consider a restricted modification of the coarse Hamiltonian. For a function $v_d$ of the valence position at fixed pins define
\begin{align}
 \mathcal S_h v_d(\by)&=\sum_{\mathbf j\in\{-1,0,1\}^3}
 \frac{\omega_{\mathbf j^2}}{n_{\mathbf j^2}}v_d(\by-a\mathbf j),\nonumber\\
 (n_0,n_1,n_2,n_3)&=(1,6,12,8).
 \label{eq:foldV}
\end{align}
The displacement weights have Fourier transform $h$. Use the shortest image of $\by$ about the midpoint before the displacement. We either apply $\mathcal S_h$ to the Coulomb term alone or apply it to the full potential, including the linear term. For a junction the latter translates the valence coordinate relative to the whole pair. It preserves the original separation and the reduction to one source at $d=0$. For both terms this displacement rule is a model assumption. In particular, evaluating distances after choosing the midpoint image need not give the periodic convolution of a sampled potential. It tests how much of the apparent distinction between forces could be produced by changing their representation on the lattice.

Before measuring the plane-matched fields we evaluated this prescription for the $\pa+B_0$ half-perimeter force at a fixed kinetic mass of $0.90~\gev$. At $5a$ averaging only the Coulomb part gives $100(C_{\rm X'},C_{\rm Z'})=(0.238,0.126)$, and averaging both gives $(0.114,0.014)$. These finite-width calculations give two positive signs. Both overpredict the difference in Eq.~(\ref{eq:planec}).

After seeing the X and Z data, we tested the same force for these actions. For each action and prescription we again matched the kinetic mass to its $d=0$ transform at $5a$. At $d=2a$, Eq.~(\ref{eq:foldV}) acting on the Coulomb term alone gives $100(C_{\rm X}-C_{\rm Z})=0.445$. Acting on both terms gives 0.490. A common kinetic mass fixed with M instead gives 0.448 and 0.492. These values can be compared with $0.430(22)$ in Eq.~(\ref{eq:matchedsign}). Yet at $z=2a$ the two prescriptions with separate matches give $100(E_{\rm X}-E_{\rm Z})=5.70$ and 6.46, compared with $1.47(99)$ measured on the gauge fields. A successful test at the pin need not extend even one site beyond it. The first shell is also much less sensitive to boundary conventions. For instance, taking shortest images relative to the displaced pins individually changes $100 C_{\rm X}$ from 0.250 to 0.258 with the full average, while $100K_{\rm X}$ changes from 1.28 to 2.21.

We next changed the source or volume without refitting the mass. We fixed three prescriptions for the $\pa+B_0$ pair and junction models before inspecting the larger-volume measurement and before generating data with the broader source. They are the unmodified potential and the two choices in Eq.~(\ref{eq:foldV}). For each force, action and prescription we determine the probe mass from the coincident first-orbit transform in the validation sample alone. On $10^3$ the momentum changes to $2\pi/(10a)$ and the eight smearing iterations are unchanged. In a second test on $8^3$ we double the number of iterations at both ends. In both tests we keep $T=5a$.

\paragraph{Opposite rankings on the same momentum orbit.}
We also asked what we could infer from the mean alone. On the first orbit let $\bar F_d=(F_\parallel+2F_\perp)/3$ and define
\begin{equation}
 D_{\rm av}=F_0-\bar F_d .
\end{equation}
Here $F_0$ is the coincident transform in the \emph{test} box with the \emph{test} source. Then $F_0-F_\parallel=D_{\rm av}+2D_1/3$ and $F_0-F_\perp=D_{\rm av}-D_1/3$. The decomposition separates the cubic scalar from a traceless component. Their sampling errors can be correlated. No second momentum, extra current, division by a small deformation or interpolation is needed to construct them.

Figure~\ref{fig:qqholdout} shows the result for the full average in Eq.~(\ref{eq:foldV}). The junction calculation is closer in $D_{\rm av}$ in all four comparisons, while the half-perimeter calculation is closer in $D_1$ and $K$ in all four. These comparisons use central values. The rows with HYP1 and HYP2 are correlated, and some individual differences are small. For example, the HYP2 mean loss on $10^3$ is $0.599(66)\%$ compared with $0.678\%$ and $0.557\%$ in the two models.

To quantify the pattern, define a descriptive difference of squared errors on the four tests,
\begin{equation}
 G_O=\frac{1}{4}\sum_{i=1}^4
 [(O_i^Y-O_i)^2-(O_i^{\rm pair}-O_i)^2].
 \label{eq:errscore}
\end{equation}
We constructed this summary and the comparison of $D_{\rm av}$ after seeing the results, using the previously fixed predictions. The square of the measured value cancels from each difference. A positive sign indicates a smaller rms discrepancy for the pair model. With Eq.~(\ref{eq:foldV}) acting on both terms, the results in squared percentage points are
\begin{align}
 10^4 G_{D_{\rm av}}&=-0.300(59),\nonumber\\
 10^4 G_{D_1}&=+3.48(60),&
 10^4 G_K&=+2.49(40).
 \label{eq:errs}
\end{align}
Whole-stream errors are 0.054, 0.96 and 0.60. The rms discrepancies in $100K$ are 0.11 and 1.58. Switching off the displacement average gives $-3.47$, $+17.02$, $+7.72$ in the same order as Eq.~(\ref{eq:errs}). Keeping it on the Coulomb term alone gives $-0.78$, $+7.31$, $+4.23$. The signs stay the same. The four tests contribute unequally. The two broader-source measurements supply about $92\%$ of $G_K$ in Eq.~(\ref{eq:errs}). Restricting the mean in Eq.~(\ref{eq:errscore}) to the two larger-box measurements alone still gives $-0.057(16)$, $+1.06(18)$ and $+0.380(57)$, respectively, in the same units.

The reference subtraction is essential to this interpretation. In the full-average calculation $10^4 G_{\bar F_d}=0.01(13)$ for the absolute three-axis mean. The relative loss $1-\bar F_d/F_0$ instead gives $-0.90(19)$. With the same $t=0.50~\gev^2$ shortest-image weights across boxes we obtain $-0.353(64)$ for the spherical loss and $+2.29(36)$ for the angular difference. The comparison therefore concerns how the light distribution changes on separating the sources. The calibration misses the reference transform in the other box, so these results cannot tell us which potential describes QCD. They do show why the scalar change alone can be misleading about the angular response.

\subsection{Changing the probe and the cutoff}\label{sec:cutoff}
\begin{table*}[tb]
\caption{Controls at $d\simeq0.342$ fm and the lowest axial momentum in each box. The time is $5a$ on the original mesh. The last two pairs of rows use the finer spacing. $Z_{\rm min}$ is the smallest signal-to-error ratio among $C_2$, the inside charge sum and the transverse cosine sum. The remaining columns are percentages with ten-field block errors. $E_1$ and $E_2$ are the local relative excess in Fig.~\ref{fig:qqmaps} at radii $d/2$ and $d$, respectively. A ratio is omitted if its denominator is less than three standard errors above zero. $D_{\rm out}$ excludes all sites with $\max_i|y_i|\le d/2$. $K_+$ uses Eq.~(\ref{eq:kplus}).}
\label{tab:qqcontrols}
\begin{ruledtabular}
\begin{tabular}{llrrrrrrrr}
Test & Action & $Z_{\rm min}$ & $100E_1$ & $100E_2$ & $100A$ & $100D_1$& $100D_{\rm out}$ & $100K$ & $100K_+$\\\hline
Reference & HYP1 & 39.0 & $25.29(81)$ & $27.3(13)$ & $4.77(22)$ & $3.01(14)$ & $2.21(13)$ & $1.43(10)$ & $1.43(10)$\\
 & HYP2 & 52.0 & $-11.72(64)$ & $9.2(11)$ & $1.65(15)$ & $1.00(9)$ & $1.38(8)$ & $0.98(7)$ & $0.98(7)$\\
Larger box & HYP1 & 33.8 & $25.7(11)$ & $26.8(16)$ & $2.79(15)$ & $2.04(11)$ & $1.52(10)$ & $0.73(7)$ & $0.73(7)$\\
 & HYP2 & 45.5 & $-10.32(71)$ & $9.8(12)$ & $1.27(11)$ & $0.91(8)$ & $1.13(7)$ & $0.613(45)$ & $0.613(45)$\\
Broader source & HYP1 & 29.0 & $25.8(11)$ & $27.0(22)$ & $5.93(59)$ & $3.31(33)$ & $2.71(32)$ & $1.84(28)$ & $1.84(28)$\\
 & HYP2 & 31.3 & $-10.6(11)$ & $10.4(17)$ & $2.96(38)$ & $1.59(21)$ & $1.87(20)$ & $1.35(17)$ & $1.35(17)$\\
Lighter probe & HYP1 & 27.1 & $24.4(12)$ & $23.5(22)$ & $4.45(39)$ & $2.38(21)$ & $1.76(20)$ & $1.17(17)$ & $1.17(17)$\\
 & HYP2 & 40.9 & $-11.7(11)$ & $8.1(17)$ & $1.92(32)$ & $0.98(17)$ & $1.29(16)$ & $0.95(13)$ & $0.95(13)$\\
Finer, $6a$ & HYP1 & 15.3 & $42.3(73)$ & $22.5(96)$ & $3.8(11)$ & $2.42(71)$ & $1.93(64)$ & $1.00(46)$ & $0.99(46)$\\
 & HYP2 & 16.6 & $15.3(41)$ & $12.9(57)$ & $3.40(54)$ & $2.12(34)$ & $1.81(31)$ & $0.98(21)$ & $0.97(21)$\\
Finer, $10a$ & HYP1 & 7.5 & $33.1(83)$ & $32.5(126)$ & $4.7(43)$ & $2.6(25)$ & $2.3(25)$ & $1.9(21)$ & $1.9(21)$\\
 & HYP2 & 7.8 & $10.2(93)$ & $31.7(150)$ & $0.3(33)$ & $0.2(18)$ & $0.0(17)$ & $-0.1(13)$ & $-0.1(13)$\\
\end{tabular}
\end{ruledtabular}
\end{table*}

Table~\ref{tab:qqcontrols} puts the changes to the box and source alongside two tests of the cutoff interpretation. With the wider source the fraction $\delta K/\delta D_1$ is $0.282(97)$, with a whole-stream error of 0.149. In the next pair of rows we change only the valence hopping parameter to 0.160 on new fields. The half-period effective pseudoscalar mass becomes $0.690(4)$ in lattice units or $0.796(5)$ GeV with the nominal scale. This approaches the mass scale of Ref.~\cite{Najjar} without matching its sea content or its observables. The HYP1 and HYP2 site differences still have opposite signs and $100\,\delta D_1=1.40(22)$ becomes $100\,\delta K=0.22(18)$. At $t=0.50~\gev^2$ the spherical losses are $2.76(20)\%$ and $0.88(20)\%$. Neither comparison supports interpreting a small spherical loss as evidence for local isotropy.

\begin{figure*}[tb]
\includegraphics[width=\textwidth]{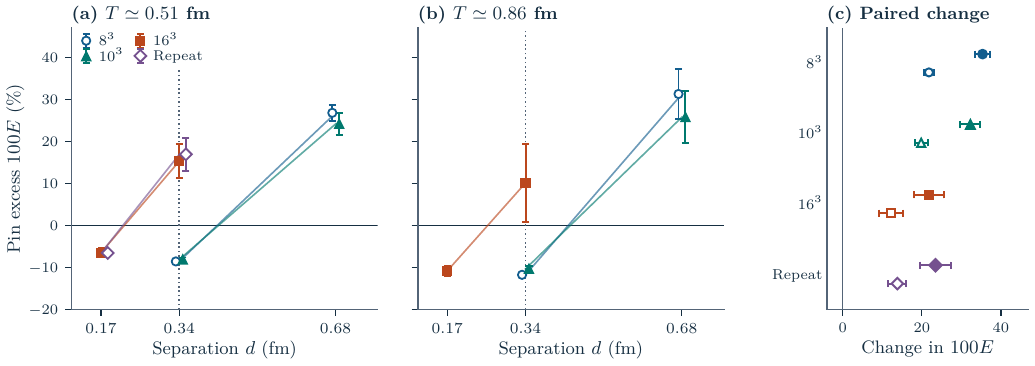}
\caption{Local sign at two spacings. For HYP2 let $E_{ij}$ be the relative excess of the axial site over the transverse one at radius $ja$ with the pins at $\pm ia$. (a),(b) $100E_{ii}$ for $i=1,2$. We shift the markers slightly along the horizontal axis for clarity. Lines connect measurements on the same ensemble and do not interpolate the force. At the vertical dotted line the source separation is two coarse or four fine spacings. (c) Paired changes at the shorter time in percentage points. Filled markers follow the pin, $100(E_{22}-E_{11})$. Open markers keep the observation site fixed, $100(E_{21}-E_{11})$. The $8^3$ point at $4a$ has half-period separation. The $10^3$ point avoids that boundary. The repeat uses independent fine configurations.}
\label{fig:qqscale}
\end{figure*}

The finer ensemble of Table~\ref{tab:qqcontrols} permits a comparison at nearly matched lengths. On $16^3\times24$ with $\beta=6.05$ the lattice spacing is half that of our $8^3$ run to within $0.03\%$ in the scale interpolation. Use $d=4a$ and increase the number of source iterations from 8 to 32. This keeps the free smearing variance nearly fixed. The two spatial lengths are about 1.37 fm and both $Q^2$ round to $0.820~\gev^2$. Times $6a$ and $10a$ now correspond to the coarse $3a$ and $5a$. The same hopping parameter gives an effective pseudoscalar mass at the half period of $0.521(3)$ in fine units, about 1.20 GeV. The proximity to the coarse mass is useful but does not implement a line of constant physics. The temporal extent decreases from 2.74 to 2.05 fm.

\paragraph{Comparing physical and lattice separations.}
Denote by $E_{ij}$ the relative excess $E(ja,0)$ in Fig.~\ref{fig:qqmaps} at $d=2ia$. The tree coefficient for this comparison is obtained from Eq.~(\ref{eq:Bh}) by replacing the numerator with
\begin{equation}
 [\cos(jk_z)-\cos(jk_x)]\cos(ik_z)h(\mathbf k).
\end{equation}
For HYP2 and $N=16$ the coefficient at the pin changes from $-0.01027$ at $i=1$ to $+0.00688$ at $i=2$. Its sign is sensitive to $d/a$.

In an exploratory comparison of the two separations the measured HYP2 excess at $d\simeq0.342$ fm and $T\simeq0.513$ fm changes from $-8.54(38)\%$ on $8^3$ to $(+15.34\pm4.08)\%$ on $16^3$. On the finer lattice at the same time, returning to two lattice spacings gives $(-6.45\pm1.10)\%$ at the pin, now at $d\simeq0.171$ fm. Figure~\ref{fig:qqscale} compares the two separations on each lattice. On $16^3$, changing from two to four spacings gives
\begin{align}
 100(E_{22}-E_{11})&=21.79\pm3.72,\nonumber\\
 100(E_{21}-E_{11})&=12.28\pm3.07.
 \label{eq:shift}
\end{align}
Thus the change does not come solely from following the measurement site with the pin. For the first difference the whole-stream error is 4.98 and the local-current result is $13.47\pm1.76$. At $T\simeq0.856$ fm the fine $100E_{22}$ is $10.15\pm9.34$ for the conserved current. We cannot establish its sign at that time.

After the exploratory comparison we fixed the first HYP2 difference in Eq.~(\ref{eq:shift}) as the primary test on 80 new fine fields at $6a$. We find $100 E_{11}=-6.51(41)$ and $100 E_{22}=16.95\pm3.90$. The paired change is $23.46\pm3.80$ with a whole-stream error of 3.14. At the fixed site the change is $13.83\pm2.27$ with a whole-stream error of 2.71. Following the pin with the local current gives $13.82\pm2.46$. For HYP1 both conserved excesses are positive, with a change of $16.53\pm9.82$. This repeat supports the short-time HYP2 sign change as a function of separation in lattice units on the finer grid. It adds no information at the longer time.
\section{Moving-state ratios and currents}\label{app:operator}

\begin{align}
 \RR_{\rm raw}&=\frac{F_{B,1/2}}{F_{H,0}(M)},&
 \RR_{\rm spin}&=\frac{\bar F_B}{\bar F_H(M)},\nonumber\\
 \RR_{2M}&=\frac{\bar F_B}{\bar F_H(2M)},&
 \Rt&=\frac{\bar F_B}{\bar F_H(m_\star)} .
 \label{eq:ratios}
\end{align}
The argument in each denominator is the antiquark mass at fixed $t$. The reference at $2M$ has exactly the baryon recoil factor and reduced mass for the light coordinate.

\begin{equation}
 \RR(t)=1-\frac{\Delta r_q^2}{6(\hbar c)^2}t+O(t^2),\qquad
 \Delta r_q^2=r_{q,B}^2-r_{q,H}^2 .
 \label{eq:slope}
\end{equation}
We use the full transforms to find the first $5\%$ crossing. We leave the entry open if there is no crossing below $2~\gev^2$. Equations~(\ref{eq:F}) are Fourier transforms of rest-frame densities. Their identification with physical electric monopoles is an impulse approximation whose sensitivity we examine in Sec.~\ref{sec:current}.

\subsection{Spin and recoil}
For the point Coulomb $\mathsf P$ example the light mean-square radii of $\X$ and the pseudoscalar reference are 0.33484 and $0.25695~\fm^2$. After taking spin averages and tuning the reference mass they become 0.37388 and $0.34535~\fm^2$. Tuning changes the recoil and the relative wave function. At fixed $t=0.50~\gev^2$ the four unshifted, point Coulomb density models give $\Rt=0.939$--0.955 for $ccn$ and $\Rt>0.970$ for $bbn$.

\subsection{Changing the current}

We average $\ave{\mathbf p_n^2}$ with the spin weights of Eq.~(\ref{eq:spin}) before taking the square root. For the fit in Table~\ref{tab:par}, column $\mathsf P$, $m_n=0.32485~\gev$ gives $\xi_n=1.40$ in the baryon and 1.45 in the meson of Eq.~(\ref{eq:match}). These numbers use our refit. We use the published range in Sec.~\ref{sec:current} only for comparison.

Why can a nonrelativistic fit still give accurate masses? As noted in Sec.~2.3.4, footnote 6 of Ref.~\cite{PPNP}, Ref.~\cite{JaczkoDurand} expands the one-particle energy about a typical squared momentum $p_0^2$. Writing $\mu_0=\sqrt{m^2+p_0^2}$, Eq.~(6) therein gives
\begin{equation}
 \sqrt{m^2+p^2}=\mu_0+\frac{p^2-p_0^2}{2\mu_0}
 +O\!\left(\frac{(p^2-p_0^2)^2}{\mu_0^3}\right).
\end{equation}
The first two terms have the form of a constant plus $p^2/(2\mu_0)$. The accuracy of this expansion depends on the spread of $p^2$ about $p_0^2$. The meson example explains how fitting a mass and an offset can reproduce average energies. It neither fixes our fitted $m_n$ to $\mu_0$ nor bounds errors in a baryon density. We therefore change the current at fixed wave functions, then change the kinetic energy and refit.

\subsection{Light-spinor overlap}
In the Breit frame keep the Galilean spectator prescription of Eq.~(\ref{eq:F}) and insert the spin-scalar part of $u^\dagger(\mathbf k_+)u(\mathbf k_-)$ for free light spinors of unit norm. With $\mathbf k_\pm=\mathbf k\pm\mathbf Q/2$ and $E_\pm=\sqrt{m^2+\mathbf k_\pm^2}$ the kernel is
\begin{equation}
 K_D=\frac{(E_++m)(E_-+m)+\mathbf k^2-t/4}
 {2\sqrt{E_+E_-(E_++m)(E_-+m)}} .
\end{equation}
The relative momenta in the wave functions shift by $\pm a_{B,H}\mathbf Q/2$. In the unpolarized trace the spin-vector term vanishes. The increment of $r_q^2$ at zero momentum in natural units is
\begin{equation}
 \delta r_D^2=\ave{\frac{m^2}{4E^4}+\frac1{E(E+m)}},
 \qquad E=\sqrt{m^2+\mathbf k^2}.
\end{equation}
For $ccn$ in P the baryon and reference increments are 0.11787 and $0.11436~\fm^2$. Their difference is just $0.00351~\fm^2$, but it lowers $\tf$ from 0.410 to $0.369~\gev^2$. In $\pa$ the crossing moves from 0.552 to $0.498~\gev^2$. This insertion isolates the free-spinor overlap. It omits interaction-dependent boosts, external state factors, and exchange currents.

\subsection{Sensitivity of the pinned signal}\label{sec:spinorpins}
An isotropic constituent form factor multiplying both transforms would cancel from $A$. A momentum-dependent kernel need not cancel. For fixed sources there is no recoil shift. Acting on the same real orbital $\phi_d$, define $E=\sqrt{m^2-\nabla_y^2}$ and
\begin{equation}
 u_\phi=\sqrt{\frac{E+m}{2E}}\phi_d,\qquad
 v_\phi=\frac{1}{\sqrt{2E(E+m)}}\phi_d .
\end{equation}
The spin-averaged charge density from the free positive-energy spinor is $u_\phi^2+|\nabla v_\phi|^2$. For a probe $O$ satisfying $\nabla^2O=-tO$, integration by parts gives its transform
\begin{equation}
 F_D[O]=\int d^3y\,O
 \left[u_\phi^2+v_\phi(-\nabla^2-t/2)v_\phi\right].
\end{equation}
The expression in brackets depends on $t$. We use it only under the integral. Both forms give unit charge, and agree to $10^{-10}$ in the sampled transforms. At fixed orbital the formal expansion through order $1/m^2$ multiplies both transforms by $1-t/(8m^2)$. We evaluate the unexpanded kernel since light momenta need not be small compared to $m$.

The four primary pair fits now give $A(0.20)=1.37$--$1.57\%$, and the four $Y$ fits give $2.43$--$4.49\%$. Their doubling factors lie in $3.91$--$3.95$ and $2.63$--$3.68$, respectively. In $\pa$ with $B_0$ the two asymmetries change from $1.28$ and $5.33\%$ to $1.35$ and $5.49\%$. The switched $\pa$ example at $s=0.20$ fm without $B_0$ gives $2.53\%$ and $R_A=3.938$. This test changes the current at fixed state. It does not include interactions in the charge operator.

\subsection{Valence light-front calculation}
We also express the same canonical wave functions in light-front coordinates and evaluate the unit light-flavor plus current at $q^+=0$~\cite{Cardarelli,Choi}. In a related calculation of pseudoscalar form factors, Ref.~\cite{BaekFF} found that the mass-fit wave functions underestimated the pion and charged-kaon radii. Here we compare a diagonal helicity trace with a canonical Breit-frame trace. For a covariant current the latter projects the electric monopole with the appropriate external normalization~\cite{Carlson,Lorce}. A valence current can violate rotational covariance. Appendix~\ref{app:front} gives the transformation and a test using two spin axes.

For P at $t=0.5~\gev^2$ the helicity trace gives a matched ratio of 0.912 and the Breit projection gives 0.920. For $\pa$ the results are 0.929 and 0.937. The ordering between pair and central fits survives these changes, while the value of $t$ at which each ratio falls below 0.95 changes appreciably. Consequently the interval between the two density-model crossings cannot be used as an uncertainty band for an electric monopole.

\begin{table}[!htbp]
\caption{First 5\% crossings for $ccn$ in $\gev^2$. NR is the density calculation. Spinor denotes the free-spinor insertion. The two light-front traces use helicity (LF) or canonical Breit spins. The final column gives the crossings of the lower and upper envelopes of four alternative axis choices. Dashes denote an unevaluated kernel.}
\label{tab:currents}
\begin{ruledtabular}
\begin{tabular}{lrrrrr}
Fit & NR & Spinor & LF & Breit & Axis range\\\hline
P & 0.410 & 0.369 & 0.269 & 0.293 & 0.266--0.328\\
G & 0.413 & 0.371 & 0.271 & 0.296 & 0.268--0.331\\
$\pa$ & 0.552 & 0.498 & 0.343 & 0.385 & 0.340--0.444\\
$\ga$ & 0.550 & 0.497 & 0.343 & 0.385 & 0.341--0.444\\
P, $p=1$ & 0.495 & -- & 0.320 & 0.355 & 0.317--0.404\\
G, $p=1$ & 0.497 & -- & 0.321 & 0.356 & 0.318--0.406\\
\end{tabular}
\end{ruledtabular}
\end{table}

Table~\ref{tab:currents} uses monotone piecewise cubic interpolation on the sampled light-front curves. The largest standard error of the mean of the eight scrambles in the canonical charm ratios is below 0.00015. The finer calculation changes the P and $\pa$ ratios by less than 0.00020 through $1~\gev^2$. At $0.4~\gev^2$ the four axis choices span 0.9420--0.9545 for $\pa$, encompassing the 5\% criterion. The prescription dependence is much larger than the integration noise.

\subsection{Refitting the kinetic energy}
We also replace each $m_i+\mathbf p_i^2/(2m_i)$ in the rest frame by $\sqrt{m_i^2+\mathbf p_i^2}$ and refit the 44 masses with the finite Gaussian hyperfine interaction. We consider a pair model and a constrained three-body extension as in Eq.~(\ref{eq:abc}). Their mass rms errors are 25.43 and 22.02 MeV, and they overestimate $\Om$ by 42.47 and 36.76 MeV, respectively. In the same mass-center density convention their matched $ccn$ crossings are 0.169 and $0.194~\gev^2$. This convention for the center is an auxiliary diagnostic with square-root kinetics. The deterioration of the spectrum and absence of a consistently boosted current preclude treating these as equally calibrated predictions.

We also repeat the independent geometry fits at three positive Coulomb widths, with and without a central force and $B_0$ (Appendix~\ref{app:srgeom}). At every common width the string increases $A(0.20)$ and reduces $R_A$ for both the point density and the spinor kernel. At $w=0.10$ fm the simplest two fits give $R_A=4.446$ and 4.110. A division at four would miss this difference.

\subsection{Lattice tests with moving hadrons}\label{sec:lattice}
\paragraph{Flavor projection.}
A lattice calculation can bypass the inference of a model separation. Work at a common spacelike invariant $t$, use the electric monopoles $G_E,G_C,G_{E0}$ for spins $1/2,1,3/2$, and take the difference of charge states using the physical normalization $G(0)=Q_H$ in units of $e$. In particular the four charges in the following differences are $2,1,1,0$. In isospin-symmetric QCD this gives
\begin{align}
 F_{QQq}(t)&=G_E^{\X^{++}}(t)-G_E^{\X^{+}}(t),\nonumber\\
 F_P(t)&=F^{D^+}(t)-F^{D^0}(t).
 \label{eq:isospin}
\end{align}
Here $F_{QQq}$ denotes the light form factor of the spin-$1/2$ baryon and $F_P(t)$ denotes the pseudoscalar observable. Both differences are unity at $t=0$. The charm contributions and disconnected isoscalar terms cancel. Charge conjugation relates the meson difference to the unit light contribution in $\bar c q$. The same construction gives $F_{QQq}^*$ and $V$ for the spin partners and can be used at the tuned heavy mass. For $s$ an isovector subtraction is unavailable, so the connected current must be specified separately. The static construction in Sec.~\ref{sec:gauge} avoids the mass tuning and spin-partner ratios.

\paragraph{Digitized form factors.}
The available calculations of $D,D^*$ and doubly charmed baryons~\cite{CanD,CanB,CanS,Bahtiyar} do not supply all four mass-matched channels with a common covariance matrix. Even on related PACS-CS ensembles the charm hopping parameters in Refs.~\cite{CanD,CanB} are 0.1224 and 0.1246. The first analysis uses a monopole inferred from the first nonzero momentum for the meson radius. The second uses a multipoint dipole for the baryon. The light $d$ radius squared in the Tsukuba calculation of Ref.~\cite{Bahtiyar} is $0.443(37)~\fm^2$, appreciably larger than our P light-quark mean-square radius of $0.335~\fm^2$ in $\X$. A comparison requires matched analysis choices as well as a matched current.

As a sensitivity check we digitized the vector figures of Refs.~\cite{CanD,CanB} at $m_\pi\simeq700$ MeV. We obtain $F_P=0.851(11)$ and $V=0.827(17)$ at $t\simeq0.181~\gev^2$ and $g=G_E^{\X^{++}}/2=0.9126(69)$ at $0.182~\gev^2$. For connected contributions $F_{QQq}=3g-2F_c$ with $F_c$ normalized for one charm quark. Reconstructing $F_c$ with the published dipole radius $0.071(5)~\fm^2$ and using the two common spatial momentum shells $|\mathbf n|^2=1,4$ gives a useful instability check. We fit each channel at its own $t$ values with inverse marginal variance weights, propagating the fitted charm radius as one common input. The mean-square radius difference $-6(\hbar c)^2[F_{QQq}^\prime(0)-(3F_P^\prime(0)+V^\prime(0))/4]$ is $+0.0407~\fm^2$ for normalized dipoles and $-0.0114~\fm^2$ for normalized quadratics in $t$. The two-point quadratic interpolation has no residual degrees of freedom. The propagated standard errors under an independence assumption are 0.0315 and $0.0408~\fm^2$. The reversed weights in this proxy cancel a leading hyperfine response in a point-source expansion (Appendix~\ref{app:pair}). They do not implement the spin trace in Eq.~(\ref{eq:spin}). These reconstructions rely on a fitted charm contribution. They do not measure the physical $\Rt$ or establish a crossing.

For the precision estimate define $\mathcal T=\bar F_B-0.95\bar F_H=\sum_i c_iF_i$ for the matched spin averages. Equal independent fractional errors $s$ give $\sigma_{\mathcal T}=s\sqrt{\sum_i(c_iF_i)^2}$. On a $0.001~\gev^2$ grid maximize the smallest $|\mathcal T|/\sigma_{\mathcal T}$ among the four fits where the two force families give opposite signs. The four ratios there are 0.9425, 0.9428, 0.9573 and 0.9572. With arbitrary correlations the bound $\sigma_{\mathcal T}\leq s\sum_i|c_iF_i|$ tightens the three-standard-error target to $0.125\%$.

\subsection{Light-front implementation and rotations}\label{app:front}
Take the incoming and outgoing transverse hadron momenta to be $\mp\mathbf Q/2$ with $\mathbf Q=Q\hat x$ and light-front normal $\hat z$. Each rest momentum $\mathbf k_i$ gives $E_i=\sqrt{m_i^2+\mathbf k_i^2}$, $M_0=\sum_i E_i$, and $x_i=(E_i+k_{iz})/M_0$. Use
\begin{align}
 \mathbf k'_{i\perp}&=\mathbf k_{i\perp}+(\delta_{iq}-x_i)\mathbf Q,\nonumber\\
 M_0'^2&=\sum_i (m_i^2+\mathbf k_{i\perp}'{}^2)/x_i,\nonumber\\
 k'_{iz}&=\tfrac12\left[x_i M'_0-
 (m_i^2+\mathbf k_{i\perp}'{}^2)/(x_i M'_0)\right].
\end{align}
In the unprimed rest momentum measure the wave-function overlap is multiplied by the square root of $(M_0/M'_0)\prod_i(E_i'/E_i)$. The light-front helicity of the active quark is conserved at the point plus vertex. With $\mathbf k_i$ measured in the canonical rest frame, set
\begin{equation}
 U_i=\frac{m_i+x_iM_0+i\bm\sigma\cdot(\hat z\times\mathbf k_{i\perp})}
 {\sqrt{(m_i+x_i M_0)^2+\mathbf k_{i\perp}^2}} .
\end{equation}
For the helicity trace the spin matrix is $\bigotimes_i U_i'{}^\dagger U_i$, contracted with the initial and final canonical spin couplings and divided by $2J+1$ after tracing.

For the Breit projection, let $U_H(P)$ be the same spin-$1/2$ rotation with $m_i\to M_H$, $x_iM_0\to E_H=\sqrt{M_H^2+t/4}$ and $\mathbf k_{i\perp}\to\mathbf P_\perp$. Each spin factor $A_i=U_i'{}^\dagger U_i$ is replaced by $U_H(P')^\dagger A_i U_H(P)$. This works for both $QQ$ spin couplings since the simultaneous rotation reduces to the spin-$J$ representation on each coupled subspace. At these momenta $U_H(P')^\dagger=U_H(P)$. For $A_i=s+i\bm\sigma\cdot\mathbf v$ the components therefore transform as
\begin{align}
 s'&=c\,s-hv_y,\qquad v'_y=cv_y+hs,\nonumber\\
 v'_x&=v_x,\quad v'_z=v_z,\quad
 c=M_H/E_H,\ h=-Q/(2E_H).
\end{align}
The plus-current overlap is normalized by $2E_H$. For a canonical unpolarized trace the spatial current has zero trace in the covariant Breit frame. The remaining electric amplitude is normalized by $2M_H$ for the half-integer Sachs monopoles and by $2E_H$ for the meson charge form factors. Accordingly we multiply the baryon trace by $E_H/M_H$ using the mass of each spin state~\cite{Lorce,Carlson}.

For $J=1,3/2$ let $T_i$ be the mean of the extremal $+J,-J$ canonical diagonal amplitudes along axis $i$. The trace equals $(T_x+T_y+T_z)/3$ since the only even ranks are zero and two. For a covariant current the electric part is invariant under rotations about $\mathbf Q$, so $D_J=T_y-T_z=0$. In a truncated current we also evaluate $(T_x+2T_y)/3$ and $(T_x+2T_z)/3$. In the spin averages these replacements shift the baryon by $\pm 2D_{3/2}/9$ and the meson by $\pm D_1/4$. We quote the spread from independent choices of signs. This checks one angular condition and does not bound the effects of missing currents~\cite{Melo,Alexandrou}.

We evaluate meson overlaps by radial and angular Gaussian quadrature. The baryon calculation uses eight separately scrambled Sobol sequences of $2^{18}$ six-dimensional points. To reduce variance we subtract the corresponding nonrelativistic overlap on the same points and restore its analytic value. The radial maps are $k=k_0 u/(1-u)$ with $k_0=0.42$ GeV for charm relative motion, 0.68 GeV for bottom, and 0.30 GeV for $n$ motion. The main light-front calculation uses ten widths per rearrangement coordinate and the refinement uses thirteen and $2^{19}$ points. We check the rotation with an independent complex spin-space representation and covariant test vertices.

\subsection{Additional tests with light currents}\label{app:pair}
\paragraph{When the spin partner is unavailable.}
A pointlike source with common light response and one insertion of the kinetic and chromomagnetic operators motivates the following parametrization at fixed $t$~\cite{Fleming,Mehen,Braaten},
\begin{align}
 F_P&=F_\infty+K-3S,&V&=F_\infty+K+S,\nonumber\\
 F_{QQq}&=F_\infty+K/2-2S,&F_{QQq}^*&=F_\infty+K/2+S .
\end{align}
Here $K,S$ are functions of order $1/m_c$. This parametrization assumes common reduced responses and neglects additional current operators. Then $F_{QQq}-(3F_P+V)/4=-K/2$ and $\bar F_B=F_{QQq}+(V-F_P)/2$. The latter replacement is testable. In the full P calculation it gives $\Rt(0.5)=0.9254$ in place of 0.9391. In $\pa$ it gives 0.9375 in place of 0.9547. These errors are of order the difference between the Hamiltonians. A dedicated calculation should include $F_{QQq}^*$.

\end{document}